\documentclass[11pt]{article}

\usepackage[margin=1.15in]{geometry}
\usepackage[T1]{fontenc}
\usepackage{newpxtext}
\usepackage{amsmath,amsthm}
\usepackage[vvarbb]{newpxmath}
\usepackage{booktabs}
\usepackage{array}
\usepackage{float}
\usepackage{placeins}
\usepackage[labelfont=bf,font=small,skip=6pt]{caption}
\usepackage{microtype}
\usepackage{url}
\usepackage{xcolor}
\definecolor{linknavy}{HTML}{27509B}
\definecolor{plotnavy}{HTML}{1D4E89}
\definecolor{plotteal}{HTML}{1B7F79}
\definecolor{plotamber}{HTML}{D97706}
\definecolor{plotcrimson}{HTML}{B91C1C}
\definecolor{plotpurple}{HTML}{6D28D9}
\definecolor{plotslate}{HTML}{475569}
\usepackage{tikz}
\usepackage{pgfplots}
\pgfplotsset{compat=1.18}
\usepackage[round,sort]{natbib}
\usepackage[colorlinks,allcolors=linknavy]{hyperref}
\hypersetup{pdftitle={Information\textendash Exploration Trade-off Under Identification: Sharp Regret Constants and Probe-Variance Caps}, pdfauthor={Ilia Gradina}}

\newtheorem{theorem}{Theorem}
\newtheorem{proposition}[theorem]{Proposition}
\newtheorem{corollary}[theorem]{Corollary}
\newtheorem{lemma}{Lemma}
\theoremstyle{definition}
\newtheorem{remark}{Remark}
\newcounter{algbox}
\renewcommand{\thealgbox}{\arabic{algbox}}

\DeclareMathOperator{\tr}{tr}
\newcommand{\E}{\mathbb{E}}
\newcommand{\R}{\mathbb{R}}
\newcommand{\N}{\mathbb{N}}
\newcommand{\F}{\mathcal{F}}
\newcommand{\cc}{c_{\mathrm{causal}}}
\newcommand{\Vid}{V_{\mathrm{id}}}
\newcommand{\Gfill}{\mathcal{G}}
\newcommand{\CCR}{C_{\mathrm{CR}}}

\title{Information--Exploration Trade-off Under Identification:\\ Sharp Regret Constants
  and Probe-Variance Caps}

\author{Ilia Gradina\thanks{Independent researcher.
    \href{mailto:ilia.gradina@gmail.com}{ilia.gradina@gmail.com}; ORCID
    \href{https://orcid.org/0009-0008-0911-8765}{0009-0008-0911-8765}.}}

\date{10 December 2026}

\begin{document}
\maketitle

\begin{abstract}
  A controller that learns an unknown scalar causal effect while it acts on it may be able to
  identify the effect only through injected random probes. This happens, for example, when its
  planned actions are predictable from a history that also confounds the outcome. Every probe is
  then a control error. We study this trade-off in a repeated decision with quadratic excess cost.
  Over all adaptive policies, the local-minimax regret is asymptotically at least a constant
  times~$\sqrt{T}$, as the horizon $T$ and then the scaled neighbourhood radius grow.
  The constant is twice the product of the loss curvature, the sensitivity of the optimal action and
  the noise level, divided by the square root of the fraction of probe variance that survives the
  adjustment for confounding. Under Gaussian noise, explore-then-commit with a single fixed-magnitude probe attains it. When the probe variance is capped in each round, probing at the cap as early as
  possible and then stopping is exactly Bayes optimal at every horizon in the affine Gaussian model.
  The ordering argument behind this result is machine-checked in Rocq. In the same model a constant cap adds $O(\ln T)$ to the Bayes regret
  and a $1/\sqrt{t}$ variance taper costs an asymptotic factor~$\sqrt{2}$. Gaussian dither costs more than a fixed-magnitude probe of the same budget, and
  in several dimensions the per-round regret floor under confounding depends on how the lost information aligns with the control objective. Designs with the same $\sqrt{T}$ rate can therefore differ by constant
  factors, so the constant, not the rate, tells a practitioner how to explore. Simulations with
  controlled misspecification show where front-loading keeps its advantage, and a pre-registered
  heat-pump emulator test is inconclusive.
\end{abstract}

\section{Introduction}\label{sec:intro}

Adaptive control has long recognised that a controller which learns a model while it acts on that
model must balance learning against control. This is the dual-control problem of
\citet{feldbaum1963}, in which an action both steers the plant and probes it;
\citet{barshalom1974} call the second role the dual effect, and \citet{mesbah2018} surveys the
field. Modern regret analyses quantify the balance through rates. Online linear-quadratic
regulation has regret $\widetilde{O}(\sqrt{T})$ \citep{abbasiyadkori2011}, and
$\widetilde{\Theta}(\sqrt{T})$ \citep{simchowitz2020};
$\Omega(\sqrt{T})$ lower bounds hold at uninformative instances, by a two-point argument
\citep{cassel2020} and in local-minimax form through the van Trees inequality \citep{ziemann2021};
and dynamic pricing has $\Omega(\sqrt{T})$
worst-case rates \citep{broder2012,keskin2014}. In multi-armed bandits the leading constant of the
$\log n$ regret is known exactly \citep{lairobbins1985}. The results above leave open the sharp leading constant
for the residualised scalar observation experiment that this paper studies. The constant matters
in practice. Two designs with the same $\sqrt{T}$ rate can differ by a constant factor that no
horizon removes, and that factor decides the \emph{shape} of exploration: whether to front-load the
probes or to taper them, how long to probe when an actuator limits the probe, and whether to inject
Gaussian dither or a probe of fixed magnitude.

\paragraph{A motivating example.} A heating controller sets the power $u_{t}$ around a planned level
$\bar{u}_{t}$ in each of $T$ periods and learns an unknown scalar heating gain $\theta$ while it does
so. The planned level is predictable from past weather and past data. If the analyst adjusts for
this history to remove confounding, the adjustment also removes $\bar{u}_{t}$, and only the
unpredictable injected probe $e_{t} = u_{t} - \bar{u}_{t}$ identifies $\theta$. Suppose that the
controller invests a total probe energy $M = \sum_{t}\mathrm{Var}(e_{t} \mid \F_{t-1})$. The probes
cost about $AM$ in immediate control error, where $A$ is the curvature of the loss, and they reduce
the estimation cost of the remaining rounds to roughly $KT/(cM)$, where $K$ converts a squared
parameter error into control cost and $c$ is the Fisher information that one unit of probe energy
buys (Section~\ref{sec:setup} defines both). Balancing the two terms gives $M \asymp \sqrt{T}$ and a
total regret of order $\sqrt{T}$. The rate leaves four practical questions open: what the sharp
leading constant $\cc$ is; when it is optimal not to probe at all at a finite horizon; how
exploration should be scheduled when the probe variance of each round is capped; and what constant
factor a tapered probe or Gaussian dither loses.

\paragraph{Relation to experiment-design surrogates.} Part of the answer is visible in
experiment-design surrogates that assume an unbiased efficient estimator. For such surrogates the
optimum excites at the first instant or not at all \citep{colin2023,wang2024}, and in the scalar
uninformative limit its value equals $\cc\sqrt{T}$. This paper turns that principle into guarantees
for policies, without the efficient-estimator assumption, in a scalar repeated decision rather than
in a general state-evolving LQR problem. We prove (i)~a sharp local-minimax lower bound over all
adaptive policies in a double limit, together with a policy that attains it under Gaussian noise; (ii)~the exact
finite-horizon radius below which never probing is minimax; and (iii)~exact finite-horizon Bayes
optimality of front-loaded probing under per-round caps on the probe variance. The problem also has
a causal side. When $\theta$ is identified only after adjustment for confounders, the information
that a probe buys depends on how much identifying variance survives the adjustment. In several
dimensions it also depends on \emph{which} directions survive, relative to the control policy.

\paragraph{Why the planned action carries no information.} In adaptive LQR the planned action is
uninformative because of the plant: under linear state feedback the regressor
$(x_{t}, u_{t}) = (x_{t}, -Lx_{t})$ is collinear. Here the cause is identification under confounding
that depends on the history. In semiparametric regression and double machine learning
\citep{robinson1988,chernozhukov2018}, adjustment for confounders $X_{t}$ removes
$\E[u_{t} \mid X_{t}]$ from the action. When the confounding may depend on the whole history, the
adjustment set must contain the history $\F_{t-1}$. The adjustment then removes every predictable
action $\E[u_{t} \mid \F_{t-1}]$ and leaves only the innovation $e_{t} = u_{t} - \E[u_{t} \mid
\F_{t-1}]$, which is the injected probe. The geometry is the same collinearity, but it comes from the
adjustment set and not from a feedback gain.

\paragraph{Contributions.} Table~\ref{tab:roadmap} summarises the results. The three main
contributions are the following.
\begin{enumerate}
  \item \emph{Sharp regret constant, attainment and finite-horizon threshold
    (Sections~\ref{sec:floor} and~\ref{sec:attain}).} Over all adaptive policies, the local-minimax
    regret on the neighbourhood $|\theta - \theta_{0}| \le \Lambda T^{-1/4}$ is asymptotically at
    least $\cc\sqrt{T}$ in the limit $T \to \infty$ followed by $\Lambda \to \infty$. The same bound
    holds on every radius $h_{T} \to 0$ with $T^{1/4}h_{T} \to \infty$. The constant is
    $\cc = 2A|u^{*\prime}(\theta_{0})|\,\sigma/\sqrt{\eta}$ (Theorem~\ref{thm:floor}).
    Explore-then-commit (ETC) with one fixed-magnitude probe attains $\cc$ in the affine model
    (Proposition~\ref{prop:etc}). With a local projection of the estimate, ETC attains $\cc$ for
    every continuously differentiable oracle action with continuous curvature
    (Corollary~\ref{cor:nonlinear}). At a finite horizon, in the affine Gaussian model without
    baseline information, never probing is exactly minimax if and only if
    $\Lambda \le \Lambda_{0,T} = \Lambda_{0}(T/(T - 1))^{1/4}$, where
    $\Lambda_{0} = (A/(Kc))^{1/4}$ (Proposition~\ref{prop:finiteH}).
  \item \emph{The price of the exploration design (Section~\ref{sec:attain}).} A $1/\sqrt{t}$
    taper has fixed-prior Bayes regret $\sqrt{2}\,\cc\sqrt{T}$ asymptotically (Propositions~\ref{prop:taper} and~\ref{prop:bayesopt}). Gaussian
    dither of the same budget over $n > 2$ rounds multiplies the total regret asymptotically by
    $(n - 1)/(n - 2)$, or by $\sqrt{n/(n - 2)}$ when the budget is re-optimised. Over $n \le 2$
    rounds Gaussian dither loses the $\sqrt{T}$ rate under the least-squares plug-in, and with
    $n = 1$ its regret stays of order $T^{2/3}$ even under the exact Gaussian Bayes estimator
    (Proposition~\ref{prop:dither}).
  \item \emph{Exact finite-horizon optimisation under caps on the probe variance
    (Sections~\ref{sec:cap} and~\ref{sec:varying}).} Under deterministic per-round caps
    $v_{t} \le \kappa_{t}$, the minimum of the reduced objective~\eqref{eq:reduced} is the exact
    finite-horizon Bayes regret over all adaptive policies in the affine Gaussian model
    (Proposition~\ref{prop:bayesopt}). The greedy fill, which probes at the cap from the earliest
    round with a positive cap, attains this minimum. The argument holds for every non-increasing
    estimation term, needs no convexity, and its comparison at every fixed total mass is
    machine-checked in Rocq~9.3
    (Theorem~\ref{thm:greedy}). A constant cap $\kappa$ adds $(K/(2c\kappa))\ln T + O(1)$ to the fixed-prior Bayes regret (Theorem~\ref{thm:cap}); for capped ETC on a shrinking neighbourhood the
    addition is $O_{\Lambda,\kappa}(1)$ (Proposition~\ref{prop:bayes_vs_freq}). Under arbitrary caps
    $\kappa_{t} \ge 0$ the interior stopping condition contains no cap level, a total budget only
    truncates the probe mass, and idle rounds at the start shift the horizon. They move the
    threshold exactly to $\Lambda_{0,T,\tau} = \Lambda_{0}(T/(T - \tau))^{1/4}$, where $\tau$ is the
    first round with a positive cap (Theorem~\ref{thm:varying} and
    Corollary~\ref{cor:capthreshold}). Under a constant cap, the classical formula overstates the
    exact stopping mass by $K/(2Ac\kappa) + O(T^{-1/2})$ (Theorem~\ref{thm:overstate}).
\end{enumerate}
Section~\ref{sec:matrix} extends the per-round floor to several dimensions. A $k$-fold rank-one loss
of information along a direction $w$ multiplies the weighted trace
$\tr(W_{u}\Psi'G^{-1}\Psi'^{\top})$ by a factor in $[1, k]$, and the factor equals $1$ if and only if
$\Psi'G^{-1}w = 0$ (Theorem~\ref{thm:trace} and~\eqref{eq:alignment}). Section~\ref{sec:real} tests front-loading under
controlled misspecification with $10\,000$ paired replications. It also summarises a pre-registered
test with $168$ pairs on a heat-pump emulator, which is inconclusive at power $0.111$;
Appendix~\ref{app:boptest} gives the full protocol and diagnostics.

\paragraph{Organisation.} Section~\ref{sec:setup} defines the model. Section~\ref{sec:floor} proves
the floor and the finite-horizon threshold, and Section~\ref{sec:attain} proves attainment and
prices the other designs. Sections~\ref{sec:cap} and~\ref{sec:varying} solve the capped problem at
finite horizons. Section~\ref{sec:matrix} treats several dimensions, Section~\ref{sec:real} reports
the stress tests and the emulator test, and Sections~\ref{sec:scope}--\ref{sec:conclusion} give the
scope, related work and conclusions. Appendix~\ref{app:proofs} contains the proofs that are not in
the main text, Appendix~\ref{app:checks} the numerical and solver checks, and
Appendix~\ref{app:boptest} the emulator study.

\begin{table}[!ht]
  \centering
  \footnotesize
  \setlength{\tabcolsep}{4pt}
  \caption{Overview of main results across regimes, optimal designs, and exact constants.}
  \label{tab:roadmap}
  \begin{tabular}{@{}>{\raggedright\arraybackslash}p{3.4cm}>{\raggedright\arraybackslash}p{3.6cm}>{\raggedright\arraybackslash}p{4.9cm}>{\raggedright\arraybackslash}p{2.9cm}@{}}
    \toprule
    Regime / Question & Design & Exact Constant / Price & Result \\
    \midrule
    Local-minimax floor \& attainment & 1-round $\pm\sqrt{M^{*}}$ ETC (projected for $C^{1}$) & $\cc\sqrt{T}$, $\cc = 2A|g|\sigma/\sqrt{\eta}$ & Thm.~\ref{thm:floor}, Prop.~\ref{prop:etc}, Cor.~\ref{cor:nonlinear} \\
    Finite-$T$ threshold ($I_{0}=0$) & Never probing iff $\Lambda \le \Lambda_{0,T,\tau}$ & Exact minimax $K\Lambda^{2}\sqrt{T}$; shrunk ETC beats above & Prop.~\ref{prop:finiteH}, Cor.~\ref{cor:capthreshold} \\
    Exploration shape prices & $1/\sqrt{t}$ taper; $n$-round Gaussian dither & Bayes $\sqrt{2}$; $(n-1)/(n-2)$ ($n>2$); $n=1$ Bayes $\Theta(T^{2/3})$ & Props.~\ref{prop:taper},~\ref{prop:dither} \\
    Capped actuators ($v_{t}\le\kappa_{t}$) & Greedy fill $\Gfill(M^{*})$ & Exact Bayes $+\frac{K}{2c\kappa}\ln T + O(1)$; local ETC $O_{\Lambda,\kappa}(1)$ & Props.~\ref{prop:bayesopt},~\ref{prop:bayes_vs_freq}; Thms.~\ref{thm:greedy}--\ref{thm:cap} \\
    Varying caps \& stopping mass & Cap-level-free stopping; budget truncation & Mass gap $\frac{K}{2Ac\kappa} + O(T^{-1/2})$ & Thms.~\ref{thm:varying},~\ref{thm:overstate} \\
    Multivariate \& stress tests & Rank-one loss along $w$; paired block vs.\ taper & Floor factor $\in [1, k]$; survives AR(1)/NL/carryover; flips at drift & Thm.~\ref{thm:trace}, \eqref{eq:alignment}, \S\ref{sec:real}, App.~\ref{app:boptest} \\
    \bottomrule
  \end{tabular}
\end{table}

\FloatBarrier
\section{Setup}\label{sec:setup}

\paragraph{Rounds, actions and probes.} The controller acts in rounds $t = 1, \dots, T$, where
$T \ge 1$ is the horizon. Before round $t$ it has observed the history $\F_{t-1}$. The history
contains the past actions, the past outcomes, any observed covariates and, if one exists, a baseline
record $Z_{0}$ collected before round~$1$. A policy $\pi$ chooses the action $u_{t} \in \R$, possibly
at random, from a probability kernel that depends on $\F_{t-1}$ but not on the unknown parameter
$\theta \in \R$. We split the action into its predictable part and its probe,
\[
  u_{t} = \bar{u}_{t} + e_{t}, \qquad \bar{u}_{t} = \E[u_{t} \mid \F_{t-1}], \qquad
  \E[e_{t} \mid \F_{t-1}] = 0,
\]
and call $v_{t} = \mathrm{Var}(u_{t} \mid \F_{t-1}) = \E[e_{t}^{2} \mid \F_{t-1}]$ the \emph{probe
variance} of round $t$. It is the expected, or planned, probe energy of the round; the realised
probe energy is $e_{t}^{2}$. The planned energy invested before round $t$ is
$S_{t-1} = \sum_{s < t} v_{s}$, with $S_{0} = 0$, and the total planned energy is
$M = S_{T} = \sum_{t=1}^{T} v_{t}$. For an adaptive policy the $v_{t}$ are random variables.

\paragraph{Loss and regret.} In each round the controller pays a loss $\ell(u_{t}, \theta)$. The
\emph{oracle action} $u^{*}(\theta)$ minimises $\ell(\cdot, \theta)$, and the excess loss is
quadratic,
\begin{equation}\label{eq:excess}
  \ell(u, \theta) - \ell(u^{*}(\theta), \theta) = A\bigl(u - u^{*}(\theta)\bigr)^{2},
\end{equation}
with curvature $A > 0$. The analysis is local around a reference value $\theta_{0}$ of the
parameter, for example the controller's initial guess. The \emph{sensitivity} of the oracle action
is $g(\theta) = du^{*}(\theta)/d\theta$; we write $g = g(\theta_{0})$ and assume $g \neq 0$. The
constant $K = Ag^{2}$ converts a squared parameter error into excess loss: to first order, acting on
an estimate $\hat{\theta}$ costs $A(u^{*}(\hat{\theta}) - u^{*}(\theta))^{2} \approx
K(\hat{\theta} - \theta)^{2}$. The cumulative regret of $\pi$ over $T$ rounds is
\[
  R_{T}(\pi, \theta) = \sum_{t=1}^{T} \E_{\theta}\!\bigl[\ell(u_{t}, \theta) -
  \ell(u^{*}(\theta), \theta)\bigr].
\]
The controller observes its action $u_{t}$, the outcome $y_{t}$ defined below and any covariates,
but not the loss $\ell(u_{t}, \theta)$, which could itself reveal $\theta$.

Identity~\eqref{eq:excess} holds for every action in the one-step linear-quadratic (LQ) plant
$J(u, b) = (x + bu)^{2} + r\,u^{2}$ with state $x$, action penalty $r > 0$ and effect $b = \theta$.
There $u^{*}(b) = -bx/(b^{2} + r)$ and the curvature is $A(b) = b^{2} + r$
(Section~\ref{sec:action}). The lower bound without action constraints needs the excess to be
quadratic for every action. Under a bounded loss such as $Ad^{2}/(1 + d^{2})$ with
$d = u - u^{*}(\theta)$, one very large probe would identify $\theta$ at a bounded cost, and the
regret could be $O(1)$. For a smooth loss that is quadratic only near the oracle action, the lower
bound applies to the policies whose actions stay in that region.

\paragraph{The information that a probe buys.} Let $\sigma > 0$ be the standard deviation of the
outcome noise, and let $\eta \in (0, 1]$ be the fraction of the probe variance that reaches the
identifying signal; we call $\eta$ the \emph{information efficiency} of the probe. One unit of probe
variance then buys the Fisher information
\[
  c = \frac{\eta}{\sigma^{2}}
\]
about $\theta$. We use two levels of assumption on the outcome channel.
\begin{itemize}
  \item \emph{Level~A (expected Fisher-information rate).} The history has a density that satisfies
    the regularity condition~(R) of Section~\ref{sec:floor}. The covariates and the policy's
    randomisation have conditional laws that do not depend on $\theta$, so only the outcomes and the
    baseline record carry information about $\theta$. Given $\F_{t-1}$, the outcome of round $t$
    carries expected Fisher information $cv_{t}$, and the baseline record carries Fisher information
    at most $I_{0} \ge 0$. Level~A is all that the lower bound of Theorem~\ref{thm:floor} needs.
  \item \emph{Level~B (Gaussian probe channel).} The structural part of Level~A holds (the
    covariates, the policy's randomisation and the baseline record are as there), and the outcome
    follows the linear Gaussian probe model
    \begin{equation}\label{eq:channel}
      y_{t} = \theta\sqrt{\eta}\,e_{t} + \varepsilon_{t}, \qquad
      \varepsilon_{t} \stackrel{\mathrm{i.i.d.}}{\sim} N(0, \sigma^{2})
      \text{ independent of } (\F_{t-1}, x_{t}, e_{t}).
    \end{equation}
    Given $(\F_{t-1}, e_{t})$, round $t$ then carries the realised Fisher information
    $\eta e_{t}^{2}/\sigma^{2} = ce_{t}^{2}$, whose conditional expectation given $\F_{t-1}$ is
    $cv_{t}$; Level~B therefore implies Level~A. We use Level~B for exact attainment, exact posterior
    variances, the moments of Gaussian dither and the exact Bayes optimality of
    Proposition~\ref{prop:bayesopt}.
\end{itemize}
The number $I_{0} \ge 0$ has two readings. In frequentist statements it bounds the Fisher
information of the baseline record, and $I_{0} = 0$ when there is none. In Bayesian statements it is
the precision of a Gaussian prior $\theta \sim N(\theta_{0}, I_{0}^{-1})$, and then $I_{0} > 0$.

The efficiency $\eta$ models attenuation between the commanded probe and the identifying signal,
such as treatment dilution, partial compliance or measurement attenuation. The controller pays the
control error $Av_{t}$ on the commanded variance $v_{t}$ and receives the information
$\eta v_{t}/\sigma^{2}$. This convention matters. If a probe that is not executed also caused no
control error, cost and information would both scale with $\eta$, and the factor $1/\sqrt{\eta}$ in
the constant below would cancel. With clean randomisation $\eta = 1$.

\paragraph{Caps and budgets.} Sections~\ref{sec:cap} and~\ref{sec:varying} also limit the probe. A
\emph{probe-variance cap} is a deterministic number $\kappa_{t} \in [0, \infty]$ with
$v_{t} \le \kappa_{t}$ almost surely; it may come from actuator limits or from a safety limit on
experimentation. The cumulative capacity up to round $t$ is $C_{t} = \kappa_{1} + \dots +
\kappa_{t}$, with $C_{0} = 0$. A total budget is a number $\bar{M} \in (0, \infty]$ with
$M \le \bar{M}$.

\paragraph{Assumptions.} The statements refer to four assumptions.
\begin{description}\setlength{\itemsep}{2pt}\setlength{\parskip}{0pt}
  \item[A1 (Quadratic excess loss).] The excess loss obeys~\eqref{eq:excess} for every action with
    a constant $A > 0$ (or, where a statement says so, only for actions in a region around the
    oracle action), and $u^{*}$ is continuously differentiable near $\theta_{0}$ with
    $g = u^{*\prime}(\theta_{0}) \neq 0$.
  \item[A2 (Identifying channel).] Level~A holds; where a statement says so, Level~B holds.
  \item[A3 (Adaptive policies and caps).] Policies are adaptive: in each round the action is drawn
    from an $\F_{t-1}$-measurable kernel that does not depend on $\theta$, and the policy does not
    observe $\ell(u_{t}, \theta)$. In Sections~\ref{sec:cap} and~\ref{sec:varying} policies also
    satisfy the caps $v_{t} \le \kappa_{t}$. A probe-variance cap is not the same as a hard bound
    $u_{\min} \le u_{t} \le u_{\max}$ on the action, whose headroom depends on the state and on the
    current estimate.
  \item[A4 (Baseline information and prior).] Frequentist minimax results take $I_{0} = o(\sqrt{T})$
    (and $I_{0} = 0$ for the finite-horizon thresholds). The exact finite-horizon Bayes results of
    Sections~\ref{sec:cap} and~\ref{sec:varying} take an affine oracle action
    $u^{*}(\theta) = u^{*}(\theta_{0}) + g(\theta - \theta_{0})$, the Gaussian prior
    $\theta \sim N(\theta_{0}, I_{0}^{-1})$ with $I_{0} > 0$, and a known $\sigma^{2}$.
\end{description}

\paragraph{Why only the probe identifies: partialling out.} The partially linear structural outcome
model \citep{robinson1988,chernozhukov2018} makes the link to causal identification explicit:
\[
  Y_{t} = \theta u_{t} + f(X_{t}, \F_{t-1}) + \varepsilon_{t}, \qquad
  u_{t} = \bar{u}_{t}(\F_{t-1}) + e_{t}, \qquad
  \varepsilon_{t} \stackrel{\mathrm{i.i.d.}}{\sim} N(0, \sigma^{2}).
\]
Here $X_{t}$ collects contemporaneous confounders whose conditional law given the past does not
depend on $\theta$, so the covariates carry no separate information about $\theta$; $f$ is an
arbitrary nuisance function; and $\varepsilon_{t}$ is independent of $(X_{t}, \F_{t-1}, e_{t})$.
Suppose that an oracle supplies the residualised outcome $y_{t} := Y_{t} - m_{Y}(X_{t}, \F_{t-1})$,
where $m_{Y}(X_{t}, \F_{t-1}) = \E[Y_{t} \mid X_{t}, \F_{t-1}]$, together with
$m_{u}(X_{t}, \F_{t-1}) = \E[u_{t} \mid X_{t}, \F_{t-1}]$, without revealing the functional form of
$m_{Y}$, which depends on $\theta$ whenever $m_{u} \neq 0$. Subtracting the conditional expectations
removes both $f(X_{t}, \F_{t-1})$ and the predictable action $\bar{u}_{t}(\F_{t-1})$, and leaves
\[
  y_{t} = \theta\,\tilde{e}_{t} + \varepsilon_{t}, \qquad
  \tilde{e}_{t} := e_{t} - \E[e_{t} \mid X_{t}, \F_{t-1}].
\]
Two qualifications apply. First, if the probe $e_{t}$ is drawn independently of
$(X_{t}, \F_{t-1})$, then $\tilde{e}_{t} = e_{t}$ and $\eta = 1$. An efficiency $\eta < 1$ needs a
further mechanism, such as correlation between $e_{t}$ and $X_{t}$, partial compliance or downstream
dilution, that attenuates the identifying signal while the control error is still charged on
$v_{t}$. Second, when the fraction $\eta = \mathrm{Var}(\tilde{e}_{t} \mid \F_{t-1})/v_{t}$ survives,
the residualised experiment has the expected information rate $cv_{t}$ of Level~A, which suffices for
Theorem~\ref{thm:floor}, but not necessarily the Gaussian experiment of Level~B. Exact attainment and
exact Bayes optimality need~\eqref{eq:channel} or an equivalent structure of the realised
information. This reduction assumes oracle nuisances. When $m_{Y}$ and $m_{u}$ must be estimated
online, as in double machine learning, the estimation adds finite-sample bias and dependence across
rounds that we do not analyse. The lower bounds of Sections~\ref{sec:floor}--\ref{sec:matrix} are
therefore information floors in the residualised experiment with oracle nuisances, or in any channel
that satisfies Level~A. A lower bound for a semiparametric model with unknown nuisances would need a
separate comparison of statistical experiments (Section~\ref{scope:info}).

\paragraph{Two examples.} In dynamic pricing, $\theta$ is an unknown price elasticity, $\bar{u}_{t}$
is the planned price and $e_{t}$ is a deliberate price perturbation. In the heat-pump example of
Section~\ref{sec:real}, $\theta$ is a heating gain in kelvin per hour, $\bar{u}_{t}$ is the planned
modulation and $e_{t}$ is the injected probe. In both, a cap $\kappa_{t}$ limits how far the action
may move away from its plan in one round. Table~\ref{tab:notation} lists every recurring symbol with
the section where it is introduced.

\paragraph{The reduced objective.} Charge each round the probe cost $Av_{t}$ and the estimation
cost $K/(I_{0} + cS_{t-1})$, which is $K$ times the inverse of the information available before the
round. For a deterministic schedule $v = (v_{1}, \dots, v_{T})$ this gives
\begin{equation}\label{eq:reduced}
  F(v) = A\sum_{t=1}^{T} v_{t} + K\sum_{t=1}^{T}\frac{1}{I_{0} + cS_{t-1}}, \qquad K = Ag^{2},
  \qquad c = \frac{\eta}{\sigma^{2}}.
\end{equation}
Up to the factor $A$,~\eqref{eq:reduced} is the surrogate of \citet{wang2024} when the information
is linear in the probe variance and zero without probing. Proposition~\ref{prop:bayesopt} shows that
in the affine Gaussian model~\eqref{eq:channel} with prior $\theta \sim N(\theta_{0}, I_{0}^{-1})$
and caps $v_{t} \le \kappa_{t}$, the minimum of $F$ over the capped schedules is the exact
finite-horizon Bayes regret over all adaptive policies, and not only a surrogate.

\begin{table}[!ht]
  \centering
  \footnotesize
  \setlength{\tabcolsep}{4pt}
  \caption{Complete summary of notation, physical/statistical meaning, and section of introduction.}
  \label{tab:notation}
  \begin{tabular}{@{}>{\raggedright\arraybackslash}p{3.6cm}>{\raggedright\arraybackslash}p{9.8cm}>{\raggedright\arraybackslash}p{1.6cm}@{}}
    \toprule
    Symbol & Meaning and intuitive role & Section \\
    \midrule
    $\theta,\ b;\ \theta_{0},\ b_{0}$ & Unknown scalar causal effect ($b$ in 1D LQ plant); reference value & \S\ref{sec:setup}, \S\ref{sec:matrix} \\
    $\F_{t-1},\ u_{t},\ \bar{u}_{t},\ e_{t}$ & Past history; chosen action; predictable plan $\E[u_{t}\mid\F_{t-1}]$; zero-mean probe & \S\ref{sec:setup} \\
    $\ell(u,\theta),\ u^{*}(\theta),\ \beta_{t}$ & Per-round cost; oracle action; predictable control bias $\bar{u}_{t} - u^{*}(\theta)$ & \S\ref{sec:setup}--\S\ref{sec:floor} \\
    $A,\ g,\ K$ & Loss curvature (cost per unit action error$^{2}$); sensitivity $du^{*}/d\theta$; regret weight $Ag^{2}$ & \S\ref{sec:setup} \\
    $\sigma,\ \eta,\ c,\ I_{0}$ & Noise s.d.; surviving probe efficiency; Fisher rate $c = \eta/\sigma^{2}$; initial information & \S\ref{sec:setup} \\
    $v_{t},\ S_{t-1},\ M,\ \bar{M}$ & Probe variance $\mathrm{Var}(u_{t}\mid\F_{t-1})$; energy before round $t$; total energy; budget cap & \S\ref{sec:setup}--\S\ref{sec:varying} \\
    $\cc,\ \delta,\ \Lambda$ & Sharp constant $2A|g|\sigma/\sqrt{\eta}$; local half-width $\delta = \Lambda T^{-1/4}$; scaled radius $\Lambda$ & \S\ref{sec:floor} \\
    $\Lambda_{0},\ \Lambda_{0,T},\ \Lambda_{0,T,\tau}$ & Asymptotic threshold $(A/(Kc))^{1/4}$; finite-$T$ threshold (uncapped / first active round $\tau$) & \S\ref{sec:floor}, \S\ref{sec:varying} \\
    $\kappa_{t},\ C_{t},\ \tau,\ \Gfill(M),\ n^{*}$ & Variance cap; cumulative capacity $\sum_{s\le t}\kappa_{s}$; first active round; greedy fill; stopping round & \S\ref{sec:cap}--\S\ref{sec:varying} \\
    $S_{0},\ S_{c},\ S_{d};\ \rho_{T},\ B_{\kappa}$ & Classical, smooth, exact stopping masses; rounding shift $\in [0,1]$; $T^{-1/2}$ coefficient & \S\ref{sec:varying} \\
    $I_{\mathrm{cls}},\ I_{c},\ I_{d}$ & Terminal Fisher information $I_{0} + cS$ at classical, smooth, and exact masses & \S\ref{sec:varying} \\
    $B,\ W_{u},\ \Psi',\ G,\ W$ & Matrix effect; action curvature $B^{\top}QB+R$; Jacobian; info matrix; weight $\Psi'^{\top}W_{u}\Psi'$ & \S\ref{sec:matrix} \\
    $k,\ w,\ \alpha_{w}$ & Rank-one info-loss factor; confounded direction; isotropic alignment weight & \S\ref{sec:matrix} \\
    $\sigma_{\omega},\ m_{\mathrm{early}};\ \zeta,\ \theta_{\mathrm{ref}},\ D$ & Drift s.d.; early-noise multiplier; BOPTEST temperature, ref.\ gain; gap $R_{\mathrm{taper}} - R_{\mathrm{block}}$ & \S\ref{sec:real} \\
    \bottomrule
  \end{tabular}
\end{table}

\paragraph{The constant and the benchmark plant.} The sharp constant and the threshold radii of the
paper are
\[
  \cc = 2\sqrt{\frac{AK}{c}} = \frac{2A|g|\sigma}{\sqrt{\eta}}, \qquad
  \Lambda_{0} = \left(\frac{A}{Kc}\right)^{1/4}, \qquad
  \Lambda_{0,T} = \Lambda_{0}\left(\frac{T}{T - 1}\right)^{1/4}\ \ (T \ge 2).
\]
Tables~\ref{tab:schedules}, \ref{tab:etc} and~\ref{tab:cap}--\ref{tab:mass}, and the baseline of
Table~\ref{tab:misspec}, share one scalar benchmark plant from the one-step LQ family: $b_{0} = 1$,
$r = 0.5$, $x = 1$, $\sigma = 0.7$, $\eta = 0.6$ and $I_{0} = 1$. These values give $A = 3/2$,
$g = 2/9$, $K = 2/27$, $c = 60/49$, $\cc = 0.602464$ and $\Lambda_{0} = 2.016589$.
Section~\ref{sec:matrix} and Table~\ref{tab:matrix} use three other testbenches, which
Section~\ref{sec:matrix} and Section~\ref{scope:plant} specify.

\paragraph{One round against a schedule.} In a static problem with one round and $I_{0} = 0$, the
cost $Av + K/(cv)$ of a probe of variance $v$ is smallest at $v^{*} = \sqrt{K/(Ac)}$. The sequential
problem is different. A probe in round $t$ reduces the estimation error of every later round $s > t$
but not of its own round. The myopic probe is therefore zero, and the whole problem is to schedule
exploration across time.

\FloatBarrier
\section{The sequential floor over all policies}\label{sec:floor}

\subsection{An exact regret decomposition}

For a policy $\pi$, let $\beta_{t} = \E[u_{t} \mid \F_{t-1}] - u^{*}(\theta) = \bar{u}_{t} -
u^{*}(\theta)$ be the \emph{predictable control bias} of round $t$. Because $e_{t}$ has conditional
mean zero, $\E_{\theta}[(u_{t} - u^{*}(\theta))^{2} \mid \F_{t-1}] = v_{t} + \beta_{t}^{2}$. Taking
expectations and summing over the rounds gives, under~\eqref{eq:excess}, the exact identity
\begin{equation}\label{eq:identity}
  R_{T}(\pi, \theta) = A\sum_{t=1}^{T}\bigl(\E_{\theta}[v_{t}] + \E_{\theta}[\beta_{t}^{2}]\bigr).
\end{equation}
The bias $\beta_{t}$ is the error of $\bar{u}_{t}$, an $\F_{t-1}$-measurable estimate of the
functional $u^{*}(\theta)$. The identity holds for every adaptive policy. In particular the probe
variances may be random and may depend on the history, and every lower bound below takes the
infimum over all adaptive policies.

\subsection{The van Trees inequality for an adaptive design}

We bound $\E[\beta_{t}^{2}]$ with the van Trees inequality \citep{vantrees1968,gill1995}. It needs no
unbiasedness, and it applies to adaptive designs because the policy's randomisation does not depend
on $\theta$. We state the form that we use and prove it in Appendix~\ref{app:vantrees}, so that the
paper is self-contained.

Write $h_{t} = (h_{t-1}, x_{t}, u_{t}, y_{t})$ for the history after round $t$, with
$h_{0} = z_{0}$ the baseline record ($h_{0}$ is empty if there is none), and
$\F_{t} = \sigma(h_{t})$. Fix $\sigma$-finite measures $\mu_{0}$ for the baseline record and
$\mu_{y}$ for the outcomes. In round $t$ the covariates $x_{t}$ have a conditional law
$R_{t}(dx \mid h_{t-1})$ and the action has the policy's conditional law
$Q_{t}(du \mid h_{t-1}, x_{t})$; both are probability kernels that do not depend on $\theta$, and
they may be degenerate, as for a deterministic action or a fair-sign probe. The outcome has a
conditional density $f_{t,\theta}(y \mid h_{t-1}, x_{t}, u_{t})$ with respect to $\mu_{y}$, and
the baseline record has a density $p^{0}_{\theta}(z_{0})$ with respect to $\mu_{0}$. Let
$\mu_{t-1} = \mu_{0}(dz_{0}) \otimes R_{1}(dx_{1} \mid h_{0})\,Q_{1}(du_{1} \mid h_{0}, x_{1})\,
\mu_{y}(dy_{1}) \otimes \dots \otimes R_{t-1}\,Q_{t-1}\,\mu_{y}$ be the measure on histories built
from these kernels (Ionescu-Tulcea); it is $\sigma$-finite and does not depend on $\theta$. The
history $h_{t-1}$ has the density
\begin{equation}\label{eq:histdens}
  p_{\theta}(h_{t-1}) = p^{0}_{\theta}(z_{0})\prod_{s=1}^{t-1} f_{s,\theta}(y_{s} \mid h_{s-1},
  x_{s}, u_{s})
\end{equation}
with respect to $\mu_{t-1}$.
For a closed interval $\Theta$ we use the following regularity condition.
\begin{description}\setlength{\itemsep}{2pt}\setlength{\parskip}{0pt}
  \item[(R)] The densities $f_{s,\theta}(y \mid w)$ and $p^{0}_{\theta}(z)$ are jointly
    measurable in $(\theta, y, w)$ and $(\theta, z)$. For every round $s$ and every value $w$ of
    $(h_{s-1}, x_{s}, u_{s})$, the functions
    $\theta \mapsto f_{s,\theta}(y \mid w)$ and $\theta \mapsto p^{0}_{\theta}(z_{0})$ are positive
    and continuously differentiable on an open interval that contains $\Theta$, and their
    $\theta$-derivatives are dominated on $\Theta$ by functions of $y$ (respectively $z_{0}$) that are
    integrable for each $w$. The conditional Fisher informations
    \[
      i_{s}(\theta; w) = \int \frac{(\partial_{\theta}f_{s,\theta}(y \mid w))^{2}}{f_{s,\theta}(y
        \mid w)}\,\mu_{y}(dy), \qquad
      I^{0}(\theta) = \int \frac{(\partial_{\theta}p^{0}_{\theta}(z))^{2}}{p^{0}_{\theta}(z)}\,\mu_{0}(dz)
    \]
    are measurable in $(\theta, w)$, and $\E_{\theta}[i_{s}(\theta; h_{s-1}, x_{s}, u_{s})]$ and
    $I^{0}(\theta)$ are finite for $\theta \in \Theta$.
\end{description}
Under Level~A, for every $\theta$ in a neighbourhood of $\theta_{0}$ and every policy, the
regularity part of (R) holds,
$\E_{\theta}[i_{t}(\theta; h_{t-1}, x_{t}, u_{t}) \mid \F_{t-1}] = cv_{t}$ and
$I^{0}(\theta) \le I_{0}$; the finiteness part of (R) then holds whenever
$\E_{\theta}[S_{T}] < \infty$ on $\Theta$. The Gaussian channel~\eqref{eq:channel} satisfies the
regularity part of (R) on every compact interval: $i_{t} = ce_{t}^{2}$, and the derivative of the
Gaussian density is dominated by an integrable function uniformly over a compact set of $\theta$.

\begin{lemma}[Information of an adaptive history]\label{lem:additivity}
  Assume (R) on $\Theta$. For $\theta \in \Theta$ the score
  $L_{\theta}(h_{t-1}) = \partial_{\theta}\ln p_{\theta}(h_{t-1})$ of the history satisfies
  $\E_{\theta}[L_{\theta}] = 0$, and its Fisher information is
  \[
    J_{t-1}(\theta) := \E_{\theta}[L_{\theta}^{2}]
    = I^{0}(\theta) + \sum_{s=1}^{t-1}\E_{\theta}\bigl[i_{s}(\theta; h_{s-1}, x_{s}, u_{s})\bigr].
  \]
  Under Level~A, consequently, $J_{t-1}(\theta) \le I_{0} + c\,\E_{\theta}[S_{t-1}]$.
\end{lemma}

\begin{lemma}[van Trees inequality]\label{lem:vantrees}
  Let $\Theta = [\theta_{0} - \delta, \theta_{0} + \delta]$ and assume (R) on $\Theta$. Let
  $\lambda$ be a probability density on $\Theta$ that is absolutely continuous, positive on the
  interior of $\Theta$ and zero at both endpoints, and whose Fisher information
  $I(\lambda) = \int_{\Theta}\lambda'(\theta)^{2}/\lambda(\theta)\,d\theta$ is finite. Let $\psi$ be
  continuously differentiable on $\Theta$, and let $\hat{\psi}$ be a measurable function of the
  history $h_{t-1}$. Then
  \[
    \int_{\Theta}\E_{\theta}\bigl[(\hat{\psi} - \psi(\theta))^{2}\bigr]\lambda(\theta)\,d\theta
    \;\ge\; \frac{\bigl(\int_{\Theta}\psi'(\theta)\lambda(\theta)\,d\theta\bigr)^{2}}
      {\int_{\Theta}J_{t-1}(\theta)\lambda(\theta)\,d\theta + I(\lambda)} ,
  \]
  where the right-hand side is read as $0$ when $\int J_{t-1}\lambda = \infty$.
\end{lemma}

Lemma~\ref{lem:vantrees} is the one-dimensional inequality for a function of $\theta$
\citep[Section~2, eq.~(4)]{gill1995}, applied to the law of the whole history under the policy. The
cited sources treat a fixed experiment; what an adaptive design adds is the score decomposition of
Lemma~\ref{lem:additivity}, which is the chain rule for Fisher information used by
\citet[Appendix~C]{ziemann2021}. Appendix~\ref{app:vantrees} proves both lemmas under (R). The
inequality also holds under weaker conditions: \citet{gassiat2024} need no pointwise regularity of
the densities, only differentiability in quadratic mean (almost everywhere in the scalar case) and a
prior that vanishes at the boundary. We state Theorem~\ref{thm:floor} under (R), for which the paper
gives a complete proof.

\subsection{Why the local scale is \texorpdfstring{$T^{-1/4}$}{T\^{}(-1/4)}}

The local scale of the minimax problem is $T^{-1/4}$, not the parametric scale $T^{-1/2}$. When
exploration is costly, a good policy invests probe information of order $\sqrt{T}$ over $T$ rounds.
A smooth prior on a neighbourhood of radius $T^{-1/2}$ carries Fisher information $I_{\Pi}$ of order
$T$, which exceeds the data information and makes the van Trees bound vacuous. The prior of least
Fisher information on a neighbourhood of radius $\Lambda T^{-1/4}$ carries
$I_{\Pi} = \pi^{2}\sqrt{T}/\Lambda^{2}$. This is of the order of the data information, and it is
negligible against $\sqrt{T}$ when $\Lambda \to \infty$, or on any radius $h_{T} \to 0$ with
$T^{1/4}h_{T} \to \infty$.

\subsection{The floor in a double limit, and the threshold at a finite radius}

\begin{theorem}[Sequential local-minimax floor]\label{thm:floor}
  Assume A1 with a constant curvature $A > 0$, the channel of Level~A on a neighbourhood of
  $\theta_{0}$, and baseline information $I_{0} = I_{0}(T) = o(\sqrt{T})$ (in particular, any fixed
  $I_{0} \ge 0$). Then
  \[
    \liminf_{\Lambda\to\infty}\;\liminf_{T\to\infty}\; T^{-1/2}\,\inf_{\pi}\;
    \sup_{|\theta - \theta_{0}| \le \Lambda T^{-1/4}} R_{T}(\pi, \theta) \;\ge\; \cc
    = \frac{2A|g|\sigma}{\sqrt{\eta}} ,
  \]
  where the limit in $T$ is taken first. Moreover, for every sequence $h_{T} \to 0$ with
  $T^{1/4}h_{T} \to \infty$ (for instance $h_{T} = T^{-\alpha}$ with $0 < \alpha < 1/4$),
  \[
    \liminf_{T\to\infty}\; T^{-1/2}\,\inf_{\pi}\;
    \sup_{|\theta - \theta_{0}| \le h_{T}} R_{T}(\pi, \theta) \;\ge\; \cc .
  \]
  The constant $\cc$ decreases in $\eta$ like $\eta^{-1/2}$.
\end{theorem}

\begin{proof}
  Choose $\delta > 0$ so small that (R) holds on $\Theta = [\theta_{0} - \delta, \theta_{0} +
  \delta]$, $u^{*}$ is continuously differentiable on $\Theta$ and $g(\theta) \neq 0$ there. On
  $\Theta$ take the cosine-squared prior density
  \[
    \Pi_{\delta}(\theta) = \frac{1}{\delta}\cos^{2}\!\left(\frac{\pi(\theta - \theta_{0})}{2\delta}
    \right).
  \]
  It is continuously differentiable, positive inside $\Theta$ and zero at both endpoints, and its
  Fisher information is
  \[
    I_{\Pi_{\delta}}
    = \int_{\theta_{0}-\delta}^{\theta_{0}+\delta} \frac{1}{\delta}
      \cos^{2}\!\left(\frac{\pi(\theta - \theta_{0})}{2\delta}\right)
      \frac{\pi^{2}}{\delta^{2}}\tan^{2}\!\left(\frac{\pi(\theta - \theta_{0})}{2\delta}\right)
      d\theta
    = \frac{\pi^{2}}{\delta^{2}} .
  \]
  Fix a policy $\pi$ and write $\E_{\Pi_{\delta}}$ for the expectation over $\theta \sim
  \Pi_{\delta}$ and the trajectory. If $R_{T}(\pi, \theta) = \infty$ for some $\theta \in \Theta$,
  the supremum below is infinite and there is nothing to prove. Otherwise
  $\E_{\theta}[(u_{t} - u^{*}(\theta))^{2}] < \infty$ for every $t$, so $\bar{u}_{t}$
  exists,~\eqref{eq:identity} holds, and $\E_{\theta}[S_{T}] \le R_{T}(\pi, \theta)/A < \infty$
  for every $\theta \in \Theta$; hence (R) holds on $\Theta$ under Level~A. The map
  $\theta \mapsto R_{T}(\pi, \theta)$ is measurable because the history density is jointly
  measurable. If $\E_{\Pi_{\delta}}[S_{T}] = \infty$, then
  $\E_{\Pi_{\delta}}[R_{T}] \ge A\,\E_{\Pi_{\delta}}[S_{T}] = \infty$ by~\eqref{eq:identity}, and
  again there is nothing to prove; so let $\bar{S} := \E_{\Pi_{\delta}}[S_{T}] < \infty$.

  \emph{Step 1: the bias of each round.} The planned action $\bar{u}_{t}$ is a function of
  $h_{t-1}$ that does not depend on $\theta$, because the policy's kernel does not. Apply
  Lemma~\ref{lem:vantrees} with $\psi = u^{*}$, $\hat{\psi} = \bar{u}_{t}$ and $\lambda =
  \Pi_{\delta}$, and bound the information with Lemma~\ref{lem:additivity}:
  \[
    \E_{\Pi_{\delta}}[\beta_{t}^{2}]
    \;\ge\; \frac{(\E_{\Pi_{\delta}}[g(\theta)])^{2}}{I_{\Pi_{\delta}} + I_{0} +
      c\,\E_{\Pi_{\delta}}[S_{t-1}]}
    \qquad (t = 1, \dots, T).
  \]

  \emph{Step 2: summation.} Put $z := I_{\Pi_{\delta}} + I_{0} + c\bar{S} > 0$ and
  $K_{\delta} := A(\E_{\Pi_{\delta}}[g(\theta)])^{2}$. Since $S_{t-1} \le S_{T}$, each denominator
  in Step~1 is at most $z$. Averaging~\eqref{eq:identity} over the prior, and using that a supremum
  is at least an average, gives
  \[
    \sup_{|\theta - \theta_{0}| \le \delta} R_{T}(\pi, \theta)
    \;\ge\; \E_{\Pi_{\delta}}[R_{T}(\pi, \theta)]
    \;\ge\; A\bar{S} + \frac{K_{\delta}T}{z}
    = \frac{A}{c}\,z + \frac{K_{\delta}T}{z} - \frac{A}{c}(I_{\Pi_{\delta}} + I_{0}).
  \]

  \emph{Step 3: the arithmetic--geometric mean inequality.} For every $z > 0$,
  $\frac{A}{c}z + \frac{K_{\delta}T}{z} \ge 2\sqrt{AK_{\delta}T/c}$. The bound does not depend on the
  policy, so
  \begin{equation}\label{eq:finiteTfloor}
    \inf_{\pi}\;\sup_{|\theta - \theta_{0}| \le \delta} R_{T}(\pi, \theta)
    \;\ge\; 2\sqrt{\frac{AK_{\delta}T}{c}} - \frac{A}{c}\!\left(\frac{\pi^{2}}{\delta^{2}} +
      I_{0}\right)
  \end{equation}
  for every $T \ge 1$ and every admissible $\delta$.

  \emph{Step 4: the limits.} For the double limit, take $\delta = \Lambda T^{-1/4}$, which is
  admissible for $T$ large. Then $\pi^{2}/\delta^{2} = \pi^{2}\sqrt{T}/\Lambda^{2}$ and
  $I_{0}/\sqrt{T} \to 0$. Since $g$ is continuous at $\theta_{0}$ and $\Pi_{\delta}$ concentrates on
  $\theta_{0}$, $\E_{\Pi_{\delta}}[g(\theta)] \to g$ and $K_{\delta} \to K = Ag^{2}$ as
  $T \to \infty$. Dividing~\eqref{eq:finiteTfloor} by $\sqrt{T}$ and taking $\liminf_{T\to\infty}$
  gives
  \[
    \liminf_{T\to\infty}\; T^{-1/2}\,\inf_{\pi}\;
    \sup_{|\theta - \theta_{0}| \le \Lambda T^{-1/4}} R_{T}(\pi, \theta)
    \;\ge\; 2\sqrt{\frac{AK}{c}} - \frac{A\pi^{2}}{c\Lambda^{2}}
    = \cc - \frac{A\pi^{2}}{c\Lambda^{2}},
  \]
  and $\Lambda \to \infty$ gives $\cc = 2\sqrt{AK/c} = 2A|g|\sigma/\sqrt{\eta}$. For the single
  limit, take $\delta = h_{T}$. Again $K_{h_{T}} \to K$ and $I_{0}/\sqrt{T} \to 0$, and now
  $T^{-1/2}\pi^{2}/h_{T}^{2} = \pi^{2}/(T^{1/4}h_{T})^{2} \to 0$; dividing~\eqref{eq:finiteTfloor}
  by $\sqrt{T}$ gives $\cc$ in the limit. Finally, $\cc = 2A|g|\sigma\,\eta^{-1/2}$ with
  $A, |g|, \sigma > 0$ is strictly decreasing in $\eta$.
\end{proof}

\paragraph{Reading the constant.} Each factor of $\cc = 2A|g|\sigma/\sqrt{\eta}$ has a physical
meaning. The regret floor grows linearly with the cost $A$ of an action error, with the sensitivity
$|g| = |du^{*}/d\theta|$ of the optimal action and with the noise level $\sigma$, and it falls with
$\sqrt{\eta}$, the square root of the fraction of probe variance that survives confounding or
attenuation. On the benchmark plant $\eta = 0.6$: losing $40\%$ of the identifying probe variance
multiplies the floor by $1/\sqrt{0.6} \approx 1.291$. The lower bound holds under Level~A, and it is
sharp over the model class because Proposition~\ref{prop:etc} and Corollary~\ref{cor:nonlinear}
attain it under Level~B; we do not claim that it is attained for every experiment that satisfies
Level~A. Under the Gaussian channel~\eqref{eq:channel}, one unit of probe variance carries exactly the
information $c = \eta/\sigma^{2}$. Among regular location families with variance $\sigma^{2}$, the
Gaussian law has the smallest Fisher information, so non-Gaussian noise of the same variance raises
the information rate and lowers the floor. When the curvature $A(\theta)$ varies continuously and
stays positive near $\theta_{0}$, as $A(b) = b^{2} + r$ does on the LQ plant, the same proof with
$A(\theta)$ replaced by $\min_{|\theta - \theta_{0}| \le \delta} A(\theta) \to A(\theta_{0})$ gives
the same limits; Corollary~\ref{cor:nonlinear} proves the matching upper bound.

The outer limit $\Lambda \to \infty$ in Theorem~\ref{thm:floor} is needed. At a fixed radius
$\Lambda$, $\cc\sqrt{T}$ is not a lower bound, and at every finite horizon $T \ge 2$ there is an exact
threshold radius
\[
  \Lambda_{0,T} := \Lambda_{0}\left(\frac{T}{T - 1}\right)^{1/4}, \qquad
  \Lambda_{0} = \left(\frac{A}{Kc}\right)^{1/4}.
\]
Below it, never probing is exactly minimax at that horizon; above it, a single shrunk probe strictly
lowers the worst-case regret.

\begin{proposition}[Sharp finite-$T$ phase transition for exploration]\label{prop:finiteH}
  Consider the affine Gaussian model~\eqref{eq:excess}--\eqref{eq:channel} with $u^{*}(\theta) =
  u^{*}(\theta_{0}) + g(\theta - \theta_{0})$ and $I_{0} = 0$, on the neighbourhood
  $|\theta - \theta_{0}| \le \Lambda T^{-1/4}$ ($\delta = \Lambda T^{-1/4}$). For $T = 1$, set $\Lambda_{0,1} =
  +\infty$; for $T \ge 2$, set $\Lambda_{0,T} = \Lambda_{0}(T/(T - 1))^{1/4}$ with $\Lambda_{0} = (A/(Kc))^{1/4}$.
  Then the never-probing policy $u_{t} \equiv u^{*}(\theta_{0})$ is exact finite-$T$ minimax over
  all adaptive policies \emph{if and only if} $\Lambda \le \Lambda_{0,T}$. Specifically:
  \begin{enumerate}
    \item[(a)] \emph{Small-radius exact minimaxity ($\Lambda \le \Lambda_{0,T}$).} For every $T \ge 1$ and every
      $\Lambda \le \Lambda_{0,T}$,
      \[
        \inf_{\pi}\;\sup_{|\theta - \theta_{0}| \le \Lambda T^{-1/4}} R_{T}(\pi, \theta)
        = K\Lambda^{2}\sqrt{T} = \frac{1}{2}\left(\frac{\Lambda}{\Lambda_{0}}\right)^{2}\cc\sqrt{T},
      \]
      attained by never probing ($v_{t} \equiv 0$, $u_{t} \equiv u^{*}(\theta_{0})$). At $T \ge 2$
      and $\Lambda = \Lambda_{0,T}$, this equals $\frac{1}{2}\sqrt{T/(T - 1)}\,\cc\sqrt{T} \to
      \frac{1}{2}\cc\sqrt{T}$.
    \item[(b)] \emph{Strict finite-$T$ improvement above $\Lambda_{0,T}$ and sub-$\cc$ limit.} For every
      $T \ge 2$ and every $\Lambda > \Lambda_{0,T}$, explore-then-commit with one fixed-magnitude probe
      $e_{1} = \pm\sqrt{M}$ and linearly shrunk estimate $\tilde{\theta} = \theta_{0} +
      \frac{cM\delta^{2}}{1 + cM\delta^{2}}(\hat{\theta} - \theta_{0})$, at the strictly positive
      energy $M = (\sqrt{Kc(T - 1)/A} - \delta^{-2})/c > 0$, satisfies
      \begin{align*}
        \sup_{|\theta - \theta_{0}| \le \Lambda T^{-1/4}} R_{T}(\pi, \theta)
        &= \cc\sqrt{T - 1} - \frac{A}{c\Lambda^{2}}\sqrt{T} + K\Lambda^{2}T^{-1/2} \\
        &= K\Lambda^{2}\sqrt{T} - Ac\delta^{2}M^{2} \;<\; K\Lambda^{2}\sqrt{T}.
      \end{align*}
      In particular, for every fixed $\Lambda > \Lambda_{0}$,
      \[
        \lim_{T\to\infty}\; T^{-1/2}\sup_{|\theta - \theta_{0}| \le \Lambda T^{-1/4}} R_{T}(\pi,\theta)
        = \Bigl(1 - \frac{1}{2}\Bigl(\frac{\Lambda_{0}}{\Lambda}\Bigr)^{2}\Bigr)\cc \;<\; \cc.
      \]
  \end{enumerate}
\end{proposition}

\begin{proof}
  (a) Take the two-point prior $\Pi = \tfrac{1}{2}\delta_{\theta_{0}-\delta} +
  \tfrac{1}{2}\delta_{\theta_{0}+\delta}$ with $\delta = \Lambda T^{-1/4}$, and let $P_{+}, P_{-}$ be the
  laws of $\F_{t-1}$ under $\theta_{0} \pm \delta$. The posterior probability of $+\delta$ is
  $p_{t} = dP_{+}/(dP_{+} + dP_{-})$, so $\mathrm{Var}_{\Pi}(\theta \mid \F_{t-1}) =
  \delta^{2}(1 - (2p_{t} - 1)^{2})$. Applying the elementary inequality $(r - 1)^{2}/(2(r + 1)) \le
  \tfrac{1}{4}(r - 1)\ln r$ (valid for all $r > 0$, equivalent to the logarithmic--arithmetic mean
  inequality) to $r = dP_{+}/dP_{-}$ gives
  \[
    \E_{\Pi}[(2p_{t} - 1)^{2}]
    = \int \frac{(dP_{+} - dP_{-})^{2}}{2(dP_{+} + dP_{-})}
    \;\le\; \frac{1}{4}\bigl(\mathrm{KL}(P_{+} \| P_{-}) + \mathrm{KL}(P_{-} \| P_{+})\bigr).
  \]
  By the chain rule of KL divergence in~\eqref{eq:channel} (where the policy kernel cancels),
  $\mathrm{KL}(P_{\pm} \| P_{\mp}) = \tfrac{1}{2}c(2\delta)^{2}\E_{\pm}[S_{t-1}] =
  2c\delta^{2}\E_{\pm}[S_{t-1}]$, so the right-hand side equals $c\delta^{2}\E_{\Pi}[S_{t-1}]$.
  Hence $\E_{\Pi}[\beta_{t}^{2}] \ge g^{2}\delta^{2}(1 - c\delta^{2}\E_{\Pi}[S_{t-1}])$. Because
  $S_{0} = 0$, the round-$1$ term contributes zero probe information, so
  $\sum_{t=1}^{T}\E_{\Pi}[S_{t-1}] = \sum_{t=2}^{T}\E_{\Pi}[S_{t-1}] \le (T - 1)\E_{\Pi}[S_{T}]$.
  Summing in~\eqref{eq:identity} therefore gives
  \begin{align*}
    \sup_{|\theta - \theta_{0}| \le \delta} R_{T}(\pi, \theta)
    &\;\ge\; \E_{\Pi}[R_{T}]
    \;\ge\; K\delta^{2}T + \bigl(A - Kc\delta^{4}(T - 1)\bigr)\E_{\Pi}[S_{T}] \\
    &\;=\; K\Lambda^{2}\sqrt{T} + \biggl(A - Kc\Lambda^{4}\frac{T - 1}{T}\biggr)\E_{\Pi}[S_{T}].
  \end{align*}
  The coefficient of $\E_{\Pi}[S_{T}]$ is non-negative for all $\Lambda \ge 0$ when $T = 1$, and for all
  $\Lambda \le \Lambda_{0}(T/(T - 1))^{1/4} = \Lambda_{0,T}$ when $T \ge 2$, while never probing attains
  $K\Lambda^{2}\sqrt{T}$ identically.

  (b) After one probe $e_{1} = \pm\sqrt{M}$, $\hat{\theta} = \theta + \xi$ with $\mathrm{Var}(\xi)
  = 1/(cM)$. For $\tilde{\theta} = \theta_{0} + \alpha(\hat{\theta} - \theta_{0})$, the worst-case
  MSE over $|\theta - \theta_{0}| \le \delta$ is $(1 - \alpha)^{2}\delta^{2} + \alpha^{2}/(cM)$,
  minimised at $\alpha^{*} = cM\delta^{2}/(1 + cM\delta^{2})$ with value $1/(cM + \delta^{-2})$.
  Substituting into $R_{T} = K\delta^{2} + AM + (T - 1)K/(cM + \delta^{-2})$ and setting $z = cM +
  \delta^{-2}$ gives $z^{*} = \sqrt{Kc(T - 1)/A}$. The inequality $z^{*} > \delta^{-2}$ holds
  exactly when $\Lambda > \Lambda_{0,T}$ (at every finite $T \ge 2$), making $M = (z^{*} -
  \delta^{-2})/c > 0$ strictly feasible. Substituting $z^{*}$ yields both the closed form
  $\cc\sqrt{T - 1} - (A/(c\Lambda^{2}))\sqrt{T} + K\Lambda^{2}T^{-1/2}$ and the exact improvement over never
  probing:
  \[
    K\delta^{2}T - \sup_{|\theta - \theta_{0}| \le \delta} R_{T}(\pi, \theta)
    = \frac{A}{c}\bigl((z^{*})^{2}\delta^{2} - 2z^{*} + \delta^{-2}\bigr)
    = \frac{A}{c}\delta^{2}(z^{*} - \delta^{-2})^{2}
    = Ac\delta^{2}M^{2} > 0
  \]
  (verified symbolically in Maxima with zero residual).
\end{proof}

\begin{figure}[H]
  \centering
  \begin{tikzpicture}
    \begin{axis}[
      name=ax1,
      width=0.45\textwidth,
      height=5.4cm,
      xlabel={Radius $\Lambda$ (scale $\Lambda T^{-1/4}$)},
      ylabel={Worst-case regret $/(\cc\sqrt{T})$},
      xmin=0, xmax=12,
      ymin=0, ymax=1.14,
      grid=major,
      grid style={dashed, gray!25},
      tick label style={font=\footnotesize},
      label style={font=\small},
      title={\small (a) Finite-radius minimax ($\Lambda_{0} = 2.02$)},
      title style={font=\small, yshift=-2pt},
      legend style={font=\tiny, legend columns=2, at={(0.5,-0.30)}, anchor=north, fill=white, fill opacity=0.92, text opacity=1, draw=gray!50, cells={anchor=west}},
    ]
      \addplot[plotslate, densely dashed, thick, domain=0:12] {1};
      \addlegendentry{Double-limit floor ($1$)}
      \addplot[plotnavy, very thick] coordinates {
        (0.000,0.0000) (0.126,0.0020) (0.252,0.0078) (0.378,0.0176) (0.504,0.0312)
        (0.630,0.0488) (0.756,0.0703) (0.882,0.0957) (1.008,0.1250) (1.134,0.1582)
        (1.260,0.1953) (1.386,0.2363) (1.512,0.2812) (1.638,0.3301) (1.765,0.3828)
        (1.891,0.4395) (2.017,0.5000)
      };
      \addlegendentry{Exact minimax ($\Lambda \le \Lambda_{0}$)}
      \addplot[plotteal, very thick] coordinates {
        (2.017,0.5000) (2.361,0.6352) (2.705,0.7221) (3.049,0.7813) (3.394,0.8234)
        (3.738,0.8545) (4.082,0.8780) (4.426,0.8962) (4.771,0.9107) (5.115,0.9223)
        (5.459,0.9318) (5.803,0.9396) (6.148,0.9462) (6.492,0.9518) (6.836,0.9565)
        (7.180,0.9606) (7.525,0.9641) (7.869,0.9672) (8.213,0.9699) (8.557,0.9722)
        (8.902,0.9743) (9.246,0.9762) (9.590,0.9779) (9.934,0.9794) (10.279,0.9808)
        (10.623,0.9820) (10.967,0.9831) (11.311,0.9841) (11.656,0.9850) (12.000,0.9859)
      };
      \addlegendentry{Shrunk 1-probe upper}
      \addplot[plotcrimson, thick, dashdotted] coordinates {
        (4.480,0.0000) (4.701,0.0919) (4.922,0.1717) (5.143,0.2414) (5.364,0.3027)
        (5.586,0.3568) (5.807,0.4049) (6.028,0.4477) (6.249,0.4861) (6.470,0.5207)
        (6.692,0.5518) (6.913,0.5800) (7.134,0.6057) (7.355,0.6290) (7.576,0.6504)
        (7.797,0.6699) (8.019,0.6879) (8.240,0.7044) (8.461,0.7197) (8.682,0.7338)
        (8.903,0.7468) (9.125,0.7590) (9.346,0.7702) (9.567,0.7807) (9.788,0.7905)
        (10.009,0.7997) (10.231,0.8083) (10.452,0.8163) (10.673,0.8238) (10.894,0.8309)
        (11.115,0.8376) (11.336,0.8438) (11.558,0.8498) (11.779,0.8554) (12.000,0.8606)
      };
      \addlegendentry{van Trees lower}
      \addplot[only marks, mark=*, mark size=2pt, plotnavy, forget plot] coordinates {(2.017,0.5000)};
      \node[font=\scriptsize, anchor=south east] at (axis cs:2.0,0.52) {$\Lambda_{0}$};
    \end{axis}

    \begin{axis}[
      at={(ax1.south east)},
      xshift=1.55cm,
      width=0.45\textwidth,
      height=5.4cm,
      xlabel={Horizon $T$},
      ylabel={Cost $F(v) / \text{floor}$ (log scale)},
      ymode=log,
      xmin=2, xmax=6.1,
      ymin=0.90, ymax=180,
      xtick={2,3,4,5,6},
      xticklabels={$10^{2}$,$10^{3}$,$10^{4}$,$10^{5}$,$10^{6}$},
      ytick={1,3,10,30,100},
      yticklabels={$1$,$3$,$10$,$30$,$100$},
      grid=major,
      grid style={dashed, gray!25},
      tick label style={font=\footnotesize},
      label style={font=\small},
      title={\small (b) Schedule costs in~\eqref{eq:reduced} (Table~\ref{tab:schedules})},
      title style={font=\small, yshift=-2pt},
      legend style={font=\tiny, legend columns=2, at={(0.5,-0.30)}, anchor=north, fill=white, fill opacity=0.92, text opacity=1, draw=gray!50, cells={anchor=west}},
    ]
      \addplot[plotcrimson, thick, mark=triangle*, mark size=1.6pt] coordinates {
        (2.000,1.5433) (2.477,2.4128) (3.000,4.1553) (3.477,6.9940) (4.000,12.5504)
        (4.477,21.5489) (5.000,39.1324) (5.477,67.5944) (6.000,123.2024)
      };
      \addlegendentry{Zero probe ($v_{t}\equiv 0$)}
      \addplot[plotamber, thick, mark=square*, mark size=1.4pt] coordinates {
        (2.000,1.3245) (2.477,1.5045) (3.000,1.7201) (3.477,2.1087) (4.000,3.0357)
        (4.477,4.7106) (5.000,8.1518) (5.477,13.8390) (6.000,25.0432)
      };
      \addlegendentry{Fixed $v = 0.01$}
      \addplot[plotpurple, thick, dashed] coordinates {
        (2.000,1.3245) (2.477,1.5045) (3.000,1.6830) (3.477,1.8362) (4.000,1.9957)
        (4.477,2.1340) (5.000,2.2781) (5.477,2.4030) (6.000,2.5334)
      };
      \addlegendentry{Retuned constant $v$}
      \addplot[plotteal, very thick, mark=diamond*, mark size=1.6pt] coordinates {
        (2.000,1.3818) (2.477,1.3500) (3.000,1.3527) (3.477,1.3646) (4.000,1.3784)
        (4.477,1.3889) (5.000,1.3976) (5.477,1.4031) (6.000,1.4072)
      };
      \addlegendentry{Taper $t^{-1/2}$ (limit $2^{1/2}$)}
      \addplot[plotnavy, very thick, mark=*, mark size=1.5pt] coordinates {
        (2.000,1.0091) (2.477,1.0062) (3.000,1.0036) (3.477,1.0022) (4.000,1.0012)
        (4.477,1.0007) (5.000,1.0004) (5.477,1.0002) (6.000,1.0001)
      };
      \addlegendentry{1-round burst (limit $1$)}
      \addplot[plotslate, dotted, domain=2:6.1, forget plot] {1.41421356};
      \node[font=\tiny, anchor=south east, plotslate] at (axis cs:6.05,1.48) {$\sqrt{2}$};
    \end{axis}
  \end{tikzpicture}
  \caption{(a) Large-$T$ worst-case regret normalised by $\cc\sqrt{T}$ as a function of
    neighbourhood radius $\Lambda$ on the benchmark plant ($\Lambda_{0,T} \downarrow \Lambda_{0} = 2.017$,
    Proposition~\ref{prop:finiteH}): never probing is exact minimax up to the threshold ($\Lambda \le
    \Lambda_{0,T}$ at finite $T$), shrunk single-probe ETC strictly improves immediately above $\Lambda_{0,T}$
    and stays below $1$ for every finite $\Lambda$, while the van Trees lower bound approaches $1$ as
    $\Lambda \to \infty$.
    (b) Reduced objective~\eqref{eq:reduced} divided by the AM--GM floor $\cc\sqrt{T} - AI_{0}/c$
    across horizons: the burst attains $1$, the $1/\sqrt{t}$ taper approaches $\sqrt{2}$, and
    constant or zero probing diverge.}
  \label{fig:fig1}
\end{figure}
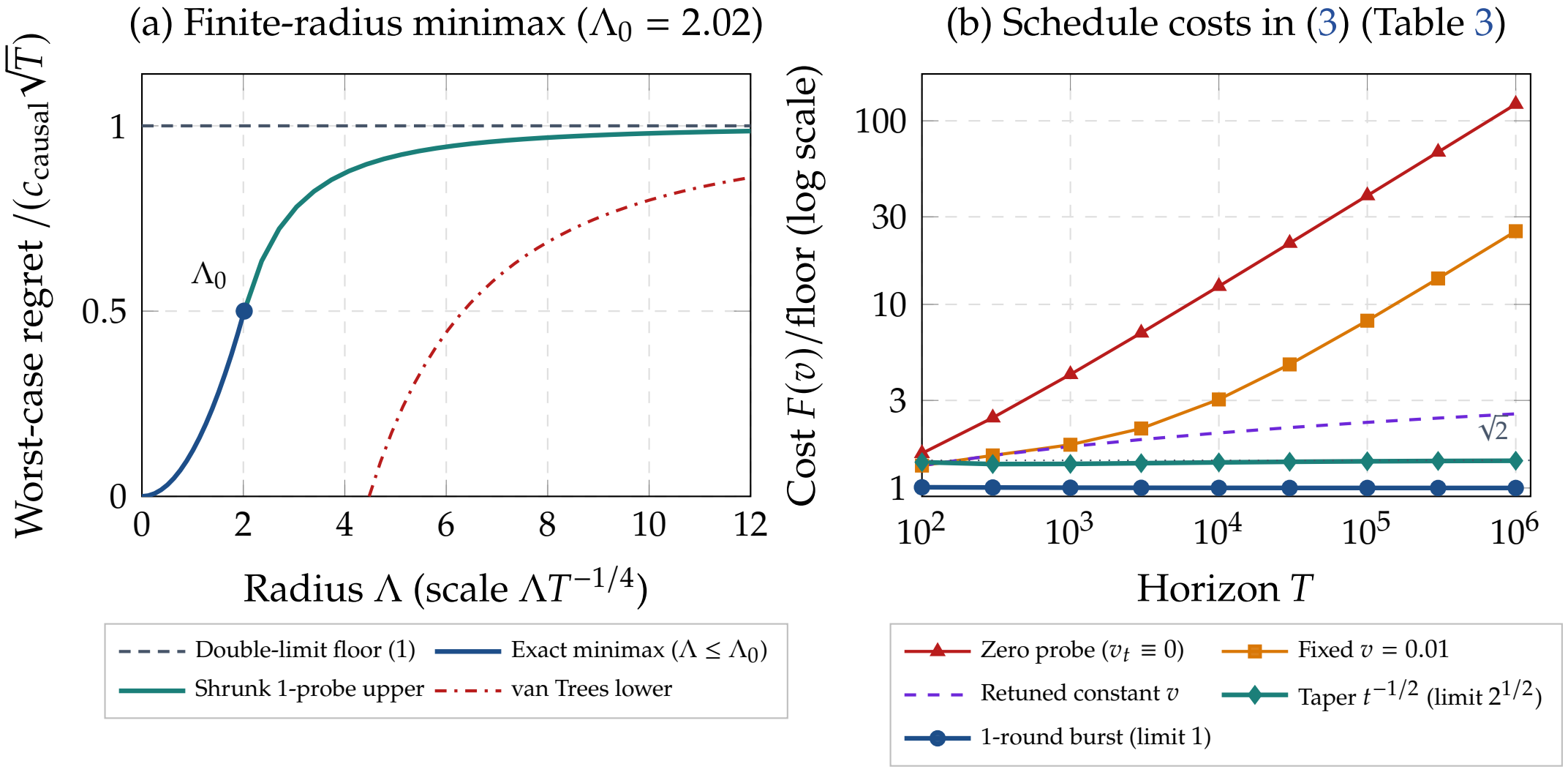

Figure~\ref{fig:fig1}(a) visualises this large-$T$ finite-radius picture on the benchmark plant
($\Lambda_{0,T} \downarrow \Lambda_{0} = 2.017$): the exact small-radius minimax curve
$\tfrac{1}{2}(\Lambda/\Lambda_{0})^{2}$ meets the shrunk single-probe upper bound $1 - \tfrac{1}{2}(\Lambda_{0}/\Lambda)^{2}$
smoothly at $(\Lambda_{0}, 1/2)$, while the cosine-prior van Trees lower bound
$1 - \tfrac{\pi^{2}}{2}(\Lambda_{0}/\Lambda)^{2}$ climbs toward $1$ as $\Lambda \to \infty$. Physically, Proposition~\ref{prop:finiteH}
shows that learning a parameter more accurately is not always worth its control cost: when prior
uncertainty is below $\Lambda_{0,T}T^{-1/4}$, even a single optimal probe loses more in immediate control
error than it saves over the remaining $T - 1$ rounds. We expect the same transition for fixed $I_{0} > 0$ up to $O(1)$, but do not prove it; Corollary~\ref{cor:capthreshold}
(\S\ref{sec:varying}) extends this exact finite-$T$ iff threshold to arbitrary actuator caps
$\kappa_{t} \ge 0$.

\begin{remark}[What is proved where]\label{rem:cited}
  Lemmas~\ref{lem:additivity} and~\ref{lem:vantrees}, the probabilistic part of
  Theorem~\ref{thm:floor}, are proved in Appendix~\ref{app:vantrees} and are not formalised. The
  Rocq development checks the algebraic steps that follow them as separate lemmas: the AM--GM step,
  the closed form of $\cc$, and the monotonicity of the floor in $\eta$. No Rocq theorem composes
  these steps with the van Trees inequality, and the measure-theoretic probability model is not
  formalised. The assumption audit reports only standard classical-real principles
  (\S\ref{sec:scope}).
\end{remark}

\section{Attaining it: a policy, and a design that does not}\label{sec:attain}

\subsection{Explore-then-commit attains the constant}

Theorem~\ref{thm:floor}'s AM--GM step is an equality when information jumps to its terminal level at
once, so a front-loaded schedule attains the floor of the reduced objective~\eqref{eq:reduced}, as
\citet{colin2023,wang2024} prove for their surrogates: in Table~\ref{tab:schedules} and
Figure~\ref{fig:fig1}(b), the one-round burst reaches $1.00012$ of the floor at $T = 10^{6}$. That is
a statement about a schedule charged $K/(I_{0} + cS_{t-1})$, not yet about a policy charged its
estimator's error. The attaining policy is fixed-magnitude explore-then-commit (ETC; summarised alongside its capped greedy-fill counterpart in Algorithm~\ref{alg:greedy}).

\begin{table}[H]
  \centering
  \small
  \caption{Schedule comparison in the reduced objective~\eqref{eq:reduced} on the benchmark plant:
    cost divided by the AM--GM floor $\cc\sqrt{T} - AI_{0}/c$ (so every feasible schedule is
    $\ge 1$). Table~\ref{tab:etc} tests an actual estimator. ``Constant $v$'' injects $v_{t} = 0.01$
    every round; ``zero probe'' sets $v_{t} \equiv 0$, costing $KT/I_{0}$.}
  \label{tab:schedules}
  \begin{tabular}{rrrrrr}
    \toprule
    $T$ & floor & 1-round burst & taper $1/\sqrt{t}$ & constant $v = 0.01$ & zero probe \\
    \midrule
    $10^{3}$ & 17.83 & 1.00361 & 1.353 & 1.720 & 4.155 \\
    $10^{4}$ & 59.02 & 1.00120 & 1.378 & 3.036 & 12.55 \\
    $10^{5}$ & 189.3 & 1.00039 & 1.398 & 8.152 & 39.13 \\
    $10^{6}$ & 601.2 & 1.00012 & 1.407 & 25.04 & 123.2 \\
    \bottomrule
  \end{tabular}
\end{table}

\begin{proposition}[Attainment by an estimator]\label{prop:etc}
  Consider $y_{t} = \theta\sqrt{\eta}\,e_{t} + \varepsilon_{t}$ with zero-mean, independent noise
  $\varepsilon_{t}$ of variance $\sigma^{2}$ (independent of $e_{t}$ and $\F_{t-1}$), known baseline
  $\E[y_{t} \mid \F_{t-1}, e_{t} = 0] = 0$, and $u^{*}(\theta)$ affine in $\theta$ with global
  quadratic excess~\eqref{eq:excess}. For any integer $1 \le n < T$, explore-then-commit plays $u^{*}(\theta_{0}) + e_{t}$ for $n$
  rounds using a \emph{fixed-magnitude} probe $e_{t} = s_{t}\sqrt{M/n}$ with independent fair signs
  $s_{t} \in \{-1, +1\}$, then commits to $u^{*}(\hat{\theta})$ using the ordinary least-squares
  estimate $\hat{\theta} = (\sum_{t=1}^{n} e_{t}y_{t})/(\sqrt{\eta}\sum_{t=1}^{n} e_{t}^{2})$. Its
  exact regret is
  \[
    R_{T}(\pi, \theta) = nK(\theta - \theta_{0})^{2} + AM + \frac{(T - n)K}{cM},
  \]
  minimised at $M^{*} = \sqrt{K(T - n)/(Ac)}$, where the committed rounds cost exactly as much as the
  probe and $R_{T}(\pi, \theta) = \cc\sqrt{T - n} + nK(\theta - \theta_{0})^{2}$. Over $|\theta -
  \theta_{0}| \le \Lambda T^{-1/4}$ with $n = 1$, the worst-case regret is $\cc\sqrt{T - 1} + K\Lambda^{2}T^{-1/2}$,
  showing that the double-limit constant $\cc$ of Theorem~\ref{thm:floor} is sharp.
\end{proposition}

\begin{proof}
  The realised probe energy $\sum_{t=1}^{n} e_{t}^{2} = M$ is deterministic regardless of the signs,
  so $\hat{\theta}$ is unbiased with exact variance $\sigma^{2}/(\eta M) = 1/(cM)$, and each of the
  $T - n$ committed rounds incurs expected excess cost $Ag^{2}/(cM) = K/(cM)$. Each probing round
  incurs $A\,\E[(u^{*}(\theta_{0}) - u^{*}(\theta) + e_{t})^{2}] = K(\theta - \theta_{0})^{2} +
  AM/n$, the cross term vanishing because $\E[s_{t}] = 0$. Optimising over $M$ gives equality in
  AM--GM.
\end{proof}

Two practical caveats are worth noting immediately. First, if the outcome includes an unknown
constant intercept $\mu$, $y_{t} = \mu + \theta\sqrt{\eta}\,w_{t} + \varepsilon_{t}$, one probe
cannot separate $\mu$ from $\theta$. A directly observed paired two-round block randomisation
$(w_{1}, w_{2}) = (+s\sqrt{M^{*}/2}, -s\sqrt{M^{*}/2})$ with a single fair sign $s \in \{-1, +1\}$
drawn before round~$1$ cancels $\mu$ identically via $\hat{\theta} = (y_{1} - y_{2})/(2\sqrt{\eta}\,w_{1})$
and keeps the leading constant $\cc$. Note, however, that $w_{2} = -w_{1}$ is predictable given $\F_{1}$, so $w_{2}$ is not a probe in the sense of Section~\ref{sec:setup} (its innovation is $e_{2} = 0$): the block needs a channel in which the deviation $w_{2}$ itself enters the outcome, and Theorem~\ref{thm:floor} does not cover that channel (under strictly independent per-round fair signs,
$e_{1} \neq e_{2}$ occurs with probability $1/2$). Second, the uncapped one-round probe is
physically huge: on the benchmark plant, $|u^{*}(b_{0})| = 0.667$, whereas $\sqrt{M^{*}}$ grows from
$2.52$ at $T = 10^{3}$ ($3.8\times |u^{*}|$) to $25.20$ at $T = 10^{7}$ ($37.8\times |u^{*}|$). That
unrealisability is the direct motivation for the actuator caps of \S\ref{sec:cap}--\S\ref{sec:varying}.

Proposition~\ref{prop:etc} assumes an affine oracle action $u^{*}$ and constant curvature $A$.
Projecting the one-round OLS estimate onto the local neighbourhood extends sharp leading-constant
attainment to every $C^{1}$ nonlinear oracle action and continuous curvature $A(\theta) > 0$.

\begin{corollary}[Sharp attainment for general $C^{1}$ oracle actions]\label{cor:nonlinear}
  Suppose $u^{*}$ is $C^{1}$ near $\theta_{0}$ with $g = u^{*\prime}(\theta_{0}) \neq 0$, the loss
  curvature $A(\theta) > 0$ in~\eqref{eq:excess} is continuous at $\theta_{0}$ (setting
  $A_{0} = A(\theta_{0})$ and $K_{0} = A_{0}g^{2}$), channel~\eqref{eq:channel} holds, and the baseline information satisfies $I_{0} = I_{0}(T) = o(\sqrt{T})$. Let
  $h_{T} \to 0$ satisfy $T^{1/4}h_{T} \to \infty$, and let $\pi_{\mathrm{ETC}}$ be the one-round
  fixed-magnitude policy with $e_{1} = s_{1}\sqrt{M_{T}}$, $M_{T} = \sqrt{K_{0}T/(A_{0}c)}$, and
  projected estimate $\tilde{\theta} = \Pi_{[\theta_{0}-h_{T},\,\theta_{0}+h_{T}]}(\hat{\theta})$,
  playing $u_{t} = u^{*}(\tilde{\theta})$ for $t = 2, \dots, T$. Then
  \[
    \lim_{T\to\infty}\; T^{-1/2}\,\inf_{\pi}\;\sup_{|\theta - \theta_{0}| \le h_{T}}
    R_{T}(\pi, \theta)
    \;=\; \lim_{T\to\infty}\; T^{-1/2}\,\sup_{|\theta - \theta_{0}| \le h_{T}}
    R_{T}(\pi_{\mathrm{ETC}}, \theta)
    \;=\; \cc(\theta_{0}).
  \]
\end{corollary}

\begin{proof}
  Bounding $A(\theta)$ below by $\underline{A}_{T} := \inf_{|u - \theta_{0}| \le h_{T}} A(u) \to A_{0}$
  in Theorem~\ref{thm:floor} gives the lower bound $\liminf_{T\to\infty} T^{-1/2}\inf_{\pi}
  \sup_{|\theta - \theta_{0}| \le h_{T}} R_{T}(\pi, \theta) \ge \cc(\theta_{0})$.

  For the upper bound, fix any $\theta \in [\theta_{0} - h_{T}, \theta_{0} + h_{T}]$. Because projection onto a
  closed interval containing $\theta$ does not increase the distance to $\theta$, $|\tilde{\theta} - \theta| \le
  |\hat{\theta} - \theta|$ almost surely while $\tilde{\theta} \in [\theta_{0} - h_{T},
  \theta_{0} + h_{T}]$. By the mean value theorem, $|u^{*}(\tilde{\theta}) - u^{*}(\theta)| \le
  L_{T}|\tilde{\theta} - \theta| \le L_{T}|\hat{\theta} - \theta|$ and $|u^{*}(\theta_{0}) -
  u^{*}(\theta)| \le L_{T}h_{T}$, where $L_{T} := \sup_{|u - \theta_{0}| \le h_{T}} |u^{*\prime}(u)|
  \to |g|$. With $\bar{A}_{T} := \sup_{|u - \theta_{0}| \le h_{T}} A(u) \to A_{0}$ and
  $\E_{\theta}[(\hat{\theta} - \theta)^{2}] = 1/(cM_{T})$,
  \[
    \sup_{|\theta - \theta_{0}| \le h_{T}} R_{T}(\pi_{\mathrm{ETC}}, \theta)
    \;\le\; \bar{A}_{T}L_{T}^{2}h_{T}^{2} + \bar{A}_{T}M_{T} + \frac{(T - 1)\bar{A}_{T}L_{T}^{2}}{cM_{T}}.
  \]
  Dividing by $\sqrt{T}$ and letting $T \to \infty$ (using $h_{T} \to 0$ and
  $M_{T} = \sqrt{K_{0}T/(A_{0}c)}$) gives
  \[
    \limsup_{T\to\infty}\; T^{-1/2}\sup_{|\theta - \theta_{0}| \le h_{T}}
    R_{T}(\pi_{\mathrm{ETC}}, \theta)
    \;\le\; \sqrt{\frac{A_{0}K_{0}}{c}} + \sqrt{\frac{A_{0}K_{0}}{c}}
    \;=\; \cc(\theta_{0}),
  \]
  matching the lower bound.
\end{proof}

\paragraph{Behaviour on a nonlinear plant (Table~\ref{tab:etc}(a), Figure~\ref{fig:fig2}(a)).} On
the one-step LQ plant, $u^{*}(b) = -bx/(b^{2} + r)$ is bounded and nonlinear, so Proposition~\ref{prop:etc} does not apply as stated; Corollary~\ref{cor:nonlinear} covers the projected estimate, and the unprojected one is checked numerically here. At the centre $b_{0} = 1$, the ratio converges to
$1$ ($0.9949$ at $T = 10^{7}$), and the committed rounds cost $0.990$ of the probe, confirming
Proposition~\ref{prop:etc}'s balance. Three finite-$T$ features stem from the plant's nonlinearity
rather than policy failure: (i) the ratio dips below $1$ at moderate $T$ because boundedness of
$u^{*}$ trims large plug-in errors below their linearisation (an $O(1)$ reduction, hence $O(T^{-1/2})$
relative to $\cc\sqrt{T}$); (ii) the $\Lambda = 1$ edges converge slowly because the local constant
$\cc(b)$ itself varies at first order across the $T^{-1/4}$ neighbourhood (tracked by the rightmost
column); and (iii) at $T = 10^{3}$, the estimator's standard deviation ($0.36$) straddles the
zero-sensitivity point $b = \sqrt{r} \approx 0.707$ (\S\ref{sec:action}) from the lower edge
$b_{0} - T^{-1/4} = 0.822$, where the first derivative vanishes and second-order curvature dominates.

\begin{table}[H]
  \centering
  \small
  \setlength{\tabcolsep}{5pt}
  \caption{Explore-then-commit with least squares on the nonlinear one-step LQ plant: exact regret
    ratio $R_{T}(\pi, b)/(\cc(b_{0})\sqrt{T})$. Every printed cell is computed by one-dimensional
    quadrature over the estimator's exact law (Gaussian in~(a), scaled Student $t_{n}$ in~(b))
    in PARI/GP and cross-checked in Maxima. An independent $200\,000$-replication Monte Carlo check
    (\texttt{paper\_three.py}, independent child RNG streams per cell, unbiased sample SE) covers
    $34/40$ cells at benchmark seed \texttt{20260926} ($15/15$ in~(a), $19/25$ in~(b), all misses
    within $1.6$ nominal $95\%$ half-widths); across $20$ independent seeds
    (\texttt{20260926}--\texttt{20260945}), coverage averages $37.0/40$ ($94.7\%$ in~(a), $91.2\%$
    in~(b)), consistent with slight finite-sample normal-CI undercoverage potentially driven by
    right-skewed sampling distributions from rare near-zero $\chi^{2}_{n}$ realisations in~(b),
    rather than estimator bias. (a) One-round $\pm\sqrt{M^{*}}$
    probe at the centre $b_{0}$ and the $\Lambda = 1$ edges $b_{0} \pm T^{-1/4}$ (testing local uniformity
    of ETC, not fixed-$\Lambda$ minimaxity: at $\Lambda = 1$, never probing achieves
    $\tfrac12(\Lambda/\Lambda_{0})^{2} = 0.1230$ in the affine model); the last column
    shows how the local constant $\cc(b)$ moves across the neighbourhood. (b) Same budget $M^{*}$
    delivered as Gaussian dither over $n$ rounds at $b_{0}$, with finite-horizon log--log slope of
    $\E[R_{T}]$ on $T$ and the asymptotic factor $(n - 1)/(n - 2)$ for $n > 2$.}
  \label{tab:etc}
  \begin{tabular}{rcccc}
    \multicolumn{5}{l}{(a) Fixed-magnitude probe ($n = 1$, $\Lambda = 1$ edges)} \\
    \toprule
    $T$ & $b_{0} - T^{-1/4}$ & $b_{0}$ & $b_{0} + T^{-1/4}$ & $\cc(b_{0} + T^{-1/4})/\cc(b_{0})$ \\
    \midrule
    $10^{3}$ & $1.8065$ & $1.2020$ & $1.2043$ & $1.4104$ \\
    $10^{4}$ & $0.7313$ & $0.8914$ & $1.1151$ & $1.2456$ \\
    $10^{5}$ & $0.8067$ & $0.9523$ & $1.0964$ & $1.1431$ \\
    $10^{6}$ & $0.8992$ & $0.9840$ & $1.0669$ & $1.0821$ \\
    $10^{7}$ & $0.9471$ & $0.9949$ & $1.0419$ & $1.0467$ \\
    \bottomrule
  \end{tabular}

  \vspace{8pt}
  \begin{tabular}{rccccccc}
    \multicolumn{8}{l}{(b) Gaussian dither of the same budget $M^{*}$ at $b_{0}$} \\
    \toprule
    $n$ & $T = 10^{3}$ & $10^{4}$ & $10^{5}$ & $10^{6}$ & $10^{7}$ & slope & $\frac{n-1}{n-2}$ \\
    \midrule
    1  & $12.94$ & $23.47$ & $41.98$ & $74.79$ & $133.1$ & $0.753$ & $\infty$ \\
    2  & $7.227$ & $8.358$ & $9.090$ & $9.691$ & $10.26$ & $0.537$ & $\infty$ \\
    3  & $4.912$ & $4.084$ & $3.209$ & $2.650$ & $2.346$ & $0.417$ & $2.0000$ \\
    10 & $1.961$ & $1.095$ & $1.045$ & $1.093$ & $1.114$ & $0.451$ & $1.1250$ \\
    30 & $1.399$ & $0.926$ & $0.978$ & $1.016$ & $1.029$ & $0.477$ & $1.0357$ \\
    \bottomrule
  \end{tabular}
\end{table}

\paragraph{Projected vs.\ unprojected ETC on shrinking neighbourhoods (Corollary~\ref{cor:nonlinear}).}
To test Corollary~\ref{cor:nonlinear} directly on the same nonlinear one-step LQ plant, we take the
shrinking neighbourhood $h_{T} = T^{-1/6}$ (satisfying $h_{T} \to 0$ and $T^{1/4}h_{T} = T^{1/12}
\to \infty$) and compute a \mbox{grid-based} approximation to the worst-case normalised regret,
$\max_{b \in \mathcal{G}_{T}} R_{T}(\pi, b)/(\cc(b_{0})\sqrt{T})$, by exact one-dimensional
quadrature over a $41$-point uniform grid $\mathcal{G}_{T} \subset [b_{0} - h_{T}, b_{0} + h_{T}]$
(\texttt{anc/misspec\_check.py}). Unprojected one-round OLS suffers severe finite-$T$ overshoot from
tail realisations near the nonlinear peak $b = \sqrt{r} \approx 0.707$: its grid maximum equals
$2.8014$ at $T = 10^{3}$, $1.3775$ at $10^{4}$, $1.3125$ at $10^{5}$, $1.2357$ at $10^{6}$,
$1.1696$ at $10^{7}$, and $1.1190$ at $10^{8}$. Projecting the estimate onto
$[b_{0} - h_{T}, b_{0} + h_{T}]$ substantially reduces this overshoot, yielding grid maxima
$1.0516$ at $T = 10^{3}$ (a $2.66\times$ reduction on the grid), $0.9887$ at $10^{4}$, $0.9317$ at
$10^{5}$, $0.9183$ at $10^{6}$, $0.9606$ at $10^{7}$, and $0.9893$ at $10^{8}$, approaching the
sharp constant~$1$ as $h_{T}/\mathrm{sd}(\hat{b})$ grows. The projection step and
Corollary~\ref{cor:nonlinear}'s upper-bound algebra are machine-checked in Rocq~9.3
(\texttt{anc/p3\_extensions.v}).

\subsection{Tapering costs \texorpdfstring{$\sqrt{2}$}{sqrt 2} asymptotically}

\begin{proposition}\label{prop:taper}
  In the reduced objective~\eqref{eq:reduced} with fixed $I_{0} > 0$, the rate-optimal tapered
  schedule $v_{t} = a^{*}/\sqrt{t}$, at its optimal scale $a^{*} = \sqrt{K/(2Ac)}$,
  satisfies $F(v) = \sqrt{2}\,\cc\sqrt{T} + O(\ln T)$, and hence $F(v)/(\cc\sqrt{T}) \to \sqrt{2}$
  as $T \to \infty$.
\end{proposition}

\begin{proof}
  For any scale $a > 0$ and $v_{t} = a/\sqrt{t}$, integral comparison yields
  $\sum_{t=1}^{T} v_{t} = 2a\sqrt{T} + O(1)$ and $S_{t-1} = \sum_{s=1}^{t-1} a/\sqrt{s} =
  2a\sqrt{t} + O(1)$. Hence for fixed $I_{0} > 0$ and $t \ge 2$,
  $(I_{0} + cS_{t-1})^{-1} = (2ac\sqrt{t})^{-1} + O(t^{-1})$, and summing over $t = 1, \dots, T$
  gives
  \[
    F(v) = A\bigl(2a\sqrt{T} + O(1)\bigr) + K\!\left(\frac{2\sqrt{T}}{2ac} + O(\ln T)\right)
         = \left(2Aa + \frac{K}{ca}\right)\sqrt{T} + O(\ln T).
  \]
  By AM--GM, $2Aa + K/(ca) \ge 2\sqrt{2AK/c} = \sqrt{2}\,\cc$, attained uniquely at
  $a^{*} = \sqrt{K/(2Ac)}$. Dividing by $\cc\sqrt{T}$ completes the proof.
\end{proof}

By the equality case in the proof of Proposition~\ref{prop:bayesopt}, which holds for every deterministic schedule, $F(v)$ is the exact fixed-prior Bayes regret of the policy that plays $u^{*}(\hat{\theta}_{t-1}) + s_{t}\sqrt{v_{t}}$ with the posterior mean $\hat{\theta}_{t-1}$ and independent fair signs $s_{t}$. The factor $\sqrt{2}$ is therefore a ratio of Bayes regrets; we do not prove a local-minimax version.

In Table~\ref{tab:schedules}, the ratio rises monotonically through $1.353$, $1.378$, $1.398$, and $1.407$ over
$T = 10^{3}, \dots, 10^{6}$ toward $\sqrt{2} = 1.4142$. Spreading exploration across $\Theta(T)$
rounds makes information grow like $\sqrt{t}$ rather than jump, so early-round estimation error is
never recovered. Zero probing and fixed-variance probing ($v_{t} \equiv 0.01$) both incur $\Theta(T)$
cost ($123.2$ and $25.04$ times the floor at $T = 10^{6}$). Even a constant $v$ re-optimised for each
horizon $T$ grows without bound relative to $\cc\sqrt{T}$ ($1.683, 1.996, 2.278, 2.533$ over
$T = 10^{3}, \dots, 10^{6}$; Figure~\ref{fig:fig1}(b)).

\subsection{The same budget as Gaussian dither is not the same design}

The reduced objective~\eqref{eq:reduced} sees a probe only through its variance, whereas least
squares sees its \emph{realised energy}. For independent Gaussian probes $e_{t} \sim N(0, M/n)$, the
realised energy is $\sum_{t=1}^{n} e_{t}^{2} = (M/n)\chi^{2}_{n}$, whose inverse moment is
$\E[1/\chi^{2}_{n}] = 1/(n - 2)$ for $n > 2$ and $+\infty$ for $n \le 2$.

\begin{proposition}[Gaussian dither]\label{prop:dither}
  Consider the affine Gaussian model~\eqref{eq:excess}--\eqref{eq:channel} and a horizon $T > n$,
  with $n$ fixed. The policy plays $u_{t} = u^{*}(\theta_{0}) + e_{t}$ in rounds $t = 1, \dots, n$,
  with independent Gaussian probes $e_{t} \sim N(0, M/n)$ of total expected energy $M$, and then
  commits to an estimate in rounds $n + 1, \dots, T$ as described in each part.
  \begin{enumerate}
    \item[(a)] \emph{Multi-round OLS ($n > 2$).} Under least-squares commitment, the committed rounds
      cost exactly $n/(n - 2)$ times as much as under a fixed-magnitude probe of budget $M$. At the
      fixed-magnitude optimal budget $M^{*} = \sqrt{K(T - n)/(Ac)}$, total regret satisfies
      $R_{T}(\pi, \theta_{0})/(\cc\sqrt{T}) \to (n - 1)/(n - 2)$ as $T \to \infty$; re-optimising
      $M$ for the inflated variance reduces the asymptotic factor to $\sqrt{n/(n - 2)}$. At
      $\theta_{0}$, both multiples are exact against the fixed-magnitude total $\cc\sqrt{T - n}$ at
      every finite $T > n$.
    \item[(b)] \emph{OLS failure ($n \le 2$).} Under least-squares commitment in the affine model,
      expected regret is infinite for $n = 1$ and $n = 2$.
    \item[(c)] \emph{Optimised single-round Bayes Gaussian dither ($n = 1$, $T^{2/3}$ rate).} Under
      any fixed Gaussian prior $\theta \sim N(\theta_{0}, I_{0}^{-1})$ ($I_{0} > 0$), a single
      Gaussian probe $e_{1} \sim N(0, M)$ followed by posterior-mean commitment
      $u_{t} = u^{*}(\E[\theta \mid \F_{1}])$ ($t = 2, \dots, T$) incurs exact Bayes regret
      \[
        R_{T}^{\mathrm{Bayes}}(M) = \frac{K}{I_{0}} + AM + (T - 1)K\,V(M),
      \]
      where for $Z \sim N(0, 1)$,
      \begin{align*}
        V(M) &= \E\!\left[\frac{1}{I_{0} + cMZ^{2}}\right]
        = \sqrt{\frac{\pi}{2 I_{0} c M}}\,\exp\!\left(\frac{I_{0}}{2cM}\right)
          \operatorname{erfc}\!\left(\sqrt{\frac{I_{0}}{2cM}}\right) \\
        &\sim \sqrt{\frac{\pi}{2 I_{0} c M}} \qquad (M \to \infty).
      \end{align*}
      Minimising over $M > 0$ yields $M^{*} \sim \bigl(\frac{K}{2A}\sqrt{\frac{\pi}{2I_{0}c}}\,T\bigr)^{2/3}$
      and exact asymptotic Bayes regret
      \[
        \inf_{M > 0} R_{T}^{\mathrm{Bayes}}(M)
        \;\sim\; \frac{3}{2}\left(\frac{\pi A K^{2}}{I_{0} c}\right)^{1/3} T^{2/3}
        \qquad (T \to \infty).
      \]
  \end{enumerate}
\end{proposition}

\begin{proof}
  (a), (b) Given the probes, the least-squares error is
  $\hat{\theta} - \theta = \sum_{t} e_{t}\varepsilon_{t}/(\sqrt{\eta}\sum_{t} e_{t}^{2})$, which is
  Gaussian with mean $0$ and variance $\sigma^{2}/(\eta\sum_{t} e_{t}^{2}) = 1/(c\sum_{t}
  e_{t}^{2})$. With $\sum_{t=1}^{n} e_{t}^{2} = (M/n)\chi^{2}_{n}$, each committed round costs
  $K\,\E[1/(c\sum_{t} e_{t}^{2})] = (K/(cM))\,n\,\E[1/\chi^{2}_{n}]$. This equals
  $(n/(n - 2))\,K/(cM)$ for $n > 2$, that is, $n/(n - 2)$ times the cost $K/(cM)$ under a
  fixed-magnitude probe (Proposition~\ref{prop:etc}), and it is infinite for $n \le 2$, which
  proves~(b). At $\theta_{0}$ the probing rounds cost $AM$ in total. At
  $M^{*} = \sqrt{K(T - n)/(Ac)}$ we have $AM^{*} = (T - n)K/(cM^{*}) = \cc\sqrt{T - n}/2$, so the
  total is $\cc\sqrt{T - n}\,(1 + n/(n - 2))/2 = \cc\sqrt{T - n}\,(n - 1)/(n - 2)$. Minimising
  $AM + (T - n)Kn/((n - 2)cM)$ over $M$ instead gives $\cc\sqrt{T - n}\,\sqrt{n/(n - 2)}$. Both
  totals divided by $\cc\sqrt{T}$ converge to the stated factors.

  (c) By Proposition~\ref{prop:bayesopt}, whose proof does not use this part, the posterior after
  round~$1$ is Gaussian with variance $(I_{0} + ce_{1}^{2})^{-1}$. Round~$1$ costs
  $K/I_{0} + AM$, and each committed round costs $K\,\E[(I_{0} + ce_{1}^{2})^{-1}] = K\,V(M)$.
  Writing $(I_{0} + cMZ^{2})^{-1} = \int_{0}^{\infty} e^{-s(I_{0} + cMZ^{2})}\,ds$ and
  applying Tonelli's theorem with $\E[e^{-scMZ^{2}}] = (1 + 2scM)^{-1/2}$ gives
  \begin{align*}
    V(M) &= \int_{0}^{\infty} \frac{e^{-sI_{0}}}{\sqrt{1 + 2scM}}\,ds
    = \sqrt{\frac{2}{I_{0}cM}}\,e^{I_{0}/(2cM)} \int_{\sqrt{I_{0}/(2cM)}}^{\infty} e^{-u^{2}}\,du \\
    &= \sqrt{\frac{\pi}{2 I_{0} c M}}\,e^{I_{0}/(2cM)}\operatorname{erfc}\!\left(\sqrt{\frac{I_{0}}{2cM}}\right)
  \end{align*}
  via $u = \sqrt{I_{0}(1 + 2scM)/(2cM)}$.

  For the asymptotics put $b = \sqrt{\pi/(2I_{0}c)}$, $a = \sqrt{I_{0}/(2cM)}$ and
  $\gamma(a) = e^{a^{2}}\operatorname{erfc}(a)$, so that $V(M) = bM^{-1/2}\gamma(a)$. Since
  $\gamma(0) = 1$ and $\gamma'(a) = 2a\gamma(a) - 2/\sqrt{\pi} \ge -2/\sqrt{\pi}$ for $a \ge 0$, we
  have $1 - 2a/\sqrt{\pi} \le \gamma(a) \le 1$. The upper bound holds because $\gamma$ is
  decreasing: the Mills-ratio bound $\operatorname{erfc}(a) < e^{-a^{2}}/(a\sqrt{\pi})$ for $a > 0$
  gives $a\gamma(a) < 1/\sqrt{\pi}$, that is, $\gamma'(a) < 0$.
  Hence
  \[
    bM^{-1/2} - \frac{1}{cM} \;\le\; V(M) \;\le\; bM^{-1/2}.
  \]
  Let $G_{T}(M) = AM + (T - 1)KbM^{-1/2}$. Its minimum over $M > 0$ is
  $3AM_{T}$ at $M_{T} = ((T - 1)Kb/(2A))^{2/3}$, and $3AM_{T} \sim
  \frac{3}{2}(\pi AK^{2}/(I_{0}c))^{1/3}T^{2/3} =: \Gamma_{\infty}T^{2/3}$. The upper bound
  $V \le bM^{-1/2}$ gives $\inf_{M} R_{T}^{\mathrm{Bayes}} \le K/I_{0} + G_{T}(M_{T})$. For the
  lower bound fix $\epsilon > 0$. If $M \le \epsilon T^{2/3}$, then, since $V$ is decreasing,
  $R_{T}^{\mathrm{Bayes}}(M) \ge (T - 1)K\,V(\epsilon T^{2/3}) = Kb\,\epsilon^{-1/2}T^{2/3}(1 +
  o(1))$, which exceeds $\Gamma_{\infty}T^{2/3}$ for small $\epsilon$. If $M > \epsilon T^{2/3}$, the
  lower bound on $V$ gives $R_{T}^{\mathrm{Bayes}}(M) \ge G_{T}(M) - (T - 1)K/(cM) \ge
  3AM_{T} - KT^{1/3}/(c\epsilon)$, and $T^{1/3} = o(T^{2/3})$. Together,
  $\inf_{M} R_{T}^{\mathrm{Bayes}}(M) \sim \Gamma_{\infty}T^{2/3}$. The minimiser exists and is
  unique: $V''(M) = \E[2c^{2}Z^{4}/(I_{0} + cMZ^{2})^{3}] > 0$, so $R_{T}^{\mathrm{Bayes}}$ is
  strictly convex and continuous on $[0, \infty)$; it tends to $+\infty$ as $M \to \infty$; and its
  right derivative at $0$, $A - (T - 1)Kc/I_{0}^{2}$, is negative once $T > 1 + AI_{0}^{2}/(Kc)$, so
  the minimiser is positive. Finally, for every fixed $s > 0$ the same two bounds give
  $R_{T}^{\mathrm{Bayes}}(sM_{T})/T^{2/3} \to (s + 2s^{-1/2})\Gamma_{\infty}/3$, which exceeds the
  limit $\Gamma_{\infty}$ of the minimum when $s \neq 1$; by convexity the minimiser therefore lies
  in $((1 - \epsilon)M_{T}, (1 + \epsilon)M_{T})$ for large $T$, which is
  $M^{*} \sim (\frac{K}{2A}\sqrt{\frac{\pi}{2I_{0}c}}\,T)^{2/3}$.
\end{proof}

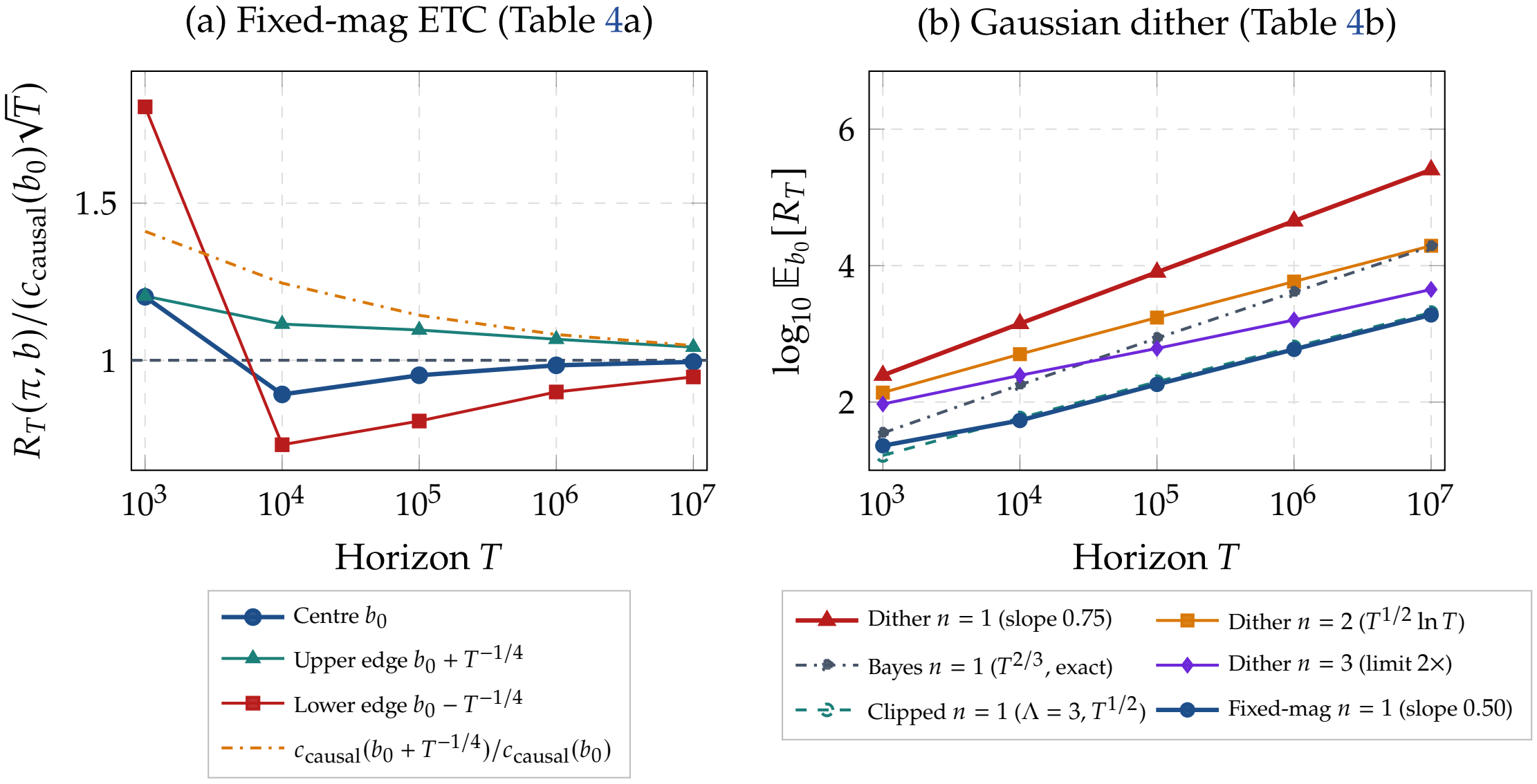
\begin{figure}[H]
  \centering
  \begin{tikzpicture}
    \begin{axis}[
      name=ax2,
      width=0.45\textwidth,
      height=5.4cm,
      xlabel={Horizon $T$},
      ylabel={$R_{T}(\pi, b) / (\cc(b_{0})\sqrt{T})$},
      xmin=2.9, xmax=7.1,
      ymin=0.65, ymax=1.92,
      xtick={3,4,5,6,7},
      xticklabels={$10^{3}$,$10^{4}$,$10^{5}$,$10^{6}$,$10^{7}$},
      grid=major,
      grid style={dashed, gray!25},
      tick label style={font=\footnotesize},
      label style={font=\small},
      title={\small (a) Fixed-mag ETC (Table~\ref{tab:etc}a)},
      title style={font=\small, yshift=-2pt},
      legend style={font=\tiny, legend columns=1, at={(0.5,-0.30)}, anchor=north, fill=white, fill opacity=0.92, text opacity=1, draw=gray!50, cells={anchor=west}},
    ]
      \addplot[plotslate, densely dashed, thick, domain=2.9:7.1, forget plot] {1};
      \addplot[plotnavy, very thick, mark=*, mark size=1.8pt] coordinates {
        (3,1.2020) (4,0.8914) (5,0.9523) (6,0.9840) (7,0.9949)
      };
      \addlegendentry{Centre $b_{0}$}
      \addplot[plotteal, thick, mark=triangle*, mark size=1.8pt] coordinates {
        (3,1.2043) (4,1.1151) (5,1.0964) (6,1.0669) (7,1.0419)
      };
      \addlegendentry{Upper edge $b_{0}+T^{-1/4}$}
      \addplot[plotcrimson, thick, mark=square*, mark size=1.6pt] coordinates {
        (3,1.8065) (4,0.7313) (5,0.8067) (6,0.8992) (7,0.9471)
      };
      \addlegendentry{Lower edge $b_{0}-T^{-1/4}$}
      \addplot[plotamber, thick, dashdotted] coordinates {
        (3,1.4104) (4,1.2456) (5,1.1431) (6,1.0821) (7,1.0467)
      };
      \addlegendentry{$\cc(b_{0}+T^{-1/4})/\cc(b_{0})$}
    \end{axis}

    \begin{axis}[
      at={(ax2.south east)},
      xshift=1.55cm,
      width=0.45\textwidth,
      height=5.4cm,
      xlabel={Horizon $T$},
      ylabel={$\log_{10} \E_{b_{0}}[R_{T}]$},
      xmin=2.9, xmax=7.1,
      ymin=1.0, ymax=6.85,
      xtick={3,4,5,6,7},
      xticklabels={$10^{3}$,$10^{4}$,$10^{5}$,$10^{6}$,$10^{7}$},
      grid=major,
      grid style={dashed, gray!25},
      tick label style={font=\footnotesize},
      label style={font=\small},
      title={\small (b) Gaussian dither (Table~\ref{tab:etc}b)},
      title style={font=\small, yshift=-2pt},
      legend style={font=\tiny, legend columns=2, at={(0.5,-0.30)}, anchor=north, fill=white, fill opacity=0.92, text opacity=1, draw=gray!50, cells={anchor=west}},
    ]
      \addplot[plotcrimson, very thick, mark=triangle*, mark size=1.8pt] coordinates {
        (3,2.3919) (4,3.1504) (5,3.9030) (6,4.6538) (7,5.4041)
      };
      \addlegendentry{Dither $n=1$ (slope $0.75$)}
      \addplot[plotamber, thick, mark=square*, mark size=1.5pt] coordinates {
        (3,2.1389) (4,2.7020) (5,3.2385) (6,3.7663) (7,4.2911)
      };
      \addlegendentry{Dither $n=2$ ($T^{1/2}\ln T$)}
      \addplot[plotslate, thick, dashdotted, mark=pentagon*, mark size=1.5pt] coordinates {
        (3,1.5457) (4,2.2517) (5,2.9360) (6,3.6107) (7,4.2811)
      };
      \addlegendentry{Bayes $n=1$ ($T^{2/3}$, exact)}
      \addplot[plotpurple, thick, mark=diamond*, mark size=1.7pt] coordinates {
        (3,1.9712) (4,2.3910) (5,2.7863) (6,3.2032) (7,3.6503)
      };
      \addlegendentry{Dither $n=3$ (limit $2\times$)}
      \addplot[plotteal, thick, dashed, mark=o, mark size=1.6pt] coordinates {
        (3,1.2172) (4,1.7666) (5,2.2977) (6,2.8080) (7,3.3114)
      };
      \addlegendentry{Clipped $n=1$ ($\Lambda=3$, $T^{1/2}$)}
      \addplot[plotnavy, very thick, mark=*, mark size=1.5pt] coordinates {
        (3,1.3598) (4,1.7300) (5,2.2587) (6,2.7729) (7,3.2777)
      };
      \addlegendentry{Fixed-mag $n=1$ (slope $0.50$)}
    \end{axis}
  \end{tikzpicture}
  \caption{(a) Exact normalised regret of fixed-magnitude one-round ETC on the nonlinear LQ plant
    (Table~\ref{tab:etc}(a)): the centre converges to $1$ while the edges track the moving local
    constant. (b) Expected regret on log--log axes (Table~\ref{tab:etc}(b) and Proposition~\ref{prop:dither}(c)):
    one round of unclipped OLS Gaussian dither loses the $\sqrt{T}$ rate (slope $3/4$, exact constant
    $1.4259$), optimised fixed-prior Bayes $n = 1$ dither is trapped at slope $2/3$ (exact coefficient
    $0.4146$), two OLS rounds add a $\ln T$ factor, and clipping the $n = 1$ estimate to
    $b_{0} \pm 3T^{-1/4}$ restores the $\sqrt{T}$ rate in the local frequentist regime.}
  \label{fig:fig2}
\end{figure}

\paragraph{Exact Student-$t_{n}$ tails on the nonlinear plant (Table~\ref{tab:etc}(b),
Figure~\ref{fig:fig2}(b)).} When $u^{*}$ is bounded, the least-squares estimate is implicitly
bounded through $u^{*}(\hat{b})$ rather than infinite, and the estimation error follows a scaled
Student-$t_{n}$ law: $\hat{b} = b_{0} + T_{n}/\sqrt{cM^{*}}$ with $s_{T} = \sqrt{cM^{*}} \sim
(Kc/A)^{1/4}T^{1/4}$.
\begin{itemize}
  \item For $n = 1$ (Cauchy), changing variables $u = b_{0} + t/s_{T}$ in the exact integral gives
    \[
      \lim_{T\to\infty}\frac{\E_{b_{0}}[R_{T}]}{T^{3/4}}
      = \frac{A}{\pi(Kc/A)^{1/4}} \int_{-\infty}^{\infty}
      \left(\frac{u^{*}(u) - u^{*}(b_{0})}{u - b_{0}}\right)^{2} du
      = \frac{x^{2}}{2\sqrt{r}}\,\Lambda_{0} = 1.425944
    \]
    on the one-step LQ plant (verified symbolically in Maxima; at $T = 10^{7}$ this predicts ratio
    $133.10$, matching Table~\ref{tab:etc}(b)'s $133.1$ and slope $0.753$).
  \item For $n = 2$ ($t_{2}$ density $f_{2}(t) \sim |t|^{-3}$), a heuristic extension of this computation: the truncated second moment grows as
    $2\ln s_{T} \sim \tfrac{1}{2}\ln T$, yielding $\E_{b_{0}}[R_{T}] \sim \tfrac{1}{4}\cc\sqrt{T}\ln T$
    (explaining the finite-horizon log--log slope $0.537$ over $T = 10^{3}$--$10^{7}$).
\end{itemize}
Proposition~\ref{prop:dither}(c) shows that this $n = 1$ rate loss is not an artefact of unclipped
least squares: even under the optimal fixed-prior Gaussian Bayes estimator, a single Gaussian probe
lands near zero with positive density, trapping the re-optimised Bayes regret at $\Theta(T^{2/3})$
rather than $\Theta(\sqrt{T})$. On the benchmark plant, the exact $V(M)$ formula agrees with
numerical quadrature to $3.3 \cdot 10^{-16}$, the asymptotic leading coefficient is
$\frac{3}{2}(\pi AK^{2}/(I_{0}c))^{1/3} = 0.414601$, and the exact optimised Bayes regret reaches
$0.9927$ of this law at $T = 10^{7}$ and $0.9966$ at $T = 10^{8}$ (\texttt{anc/misspec\_check.py};
Figure~\ref{fig:fig2}(b)). Bounding the probe magnitude away from zero is sufficient to restore the $\sqrt{T}$ rate under the
fixed Gaussian prior; more generally, a finite inverse second moment $\E[Z^{-2}] < \infty$ of the
normalised probe amplitude $Z = e_{1}/\sqrt{M}$ suffices (yielding $\E[(I_{0} + cMZ^{2})^{-1}]
\sim \E[Z^{-2}]/(cM)$ by dominated convergence, and hence optimal regret $\Theta(\sqrt{T})$). Clipping the estimate to a shrinking neighbourhood
$[b_{0} - \Lambda T^{-1/4}, b_{0} + \Lambda T^{-1/4}]$ restores the $\sqrt{T}$ rate in the shrinking-neighbourhood
frequentist regime, not under the fixed Gaussian prior of Proposition~\ref{prop:dither}(c) (where
the prior mass outside the shrinking interval approaches~$1$): Figure~\ref{fig:fig2}(b) shows that
in the local frequentist evaluation at $b_{0}$, clipping the $n = 1$ Gaussian-dither estimate to
$b_{0} \pm 3T^{-1/4}$ restores the $\sqrt{T}$ slope immediately (ratio $1.075$ at $T = 10^{7}$). For $n \ge 3$, the $\sqrt{T}$ rate returns and the ratio approaches
$(n - 1)/(n - 2)$. In practice, the probe should be front-loaded with a fixed magnitude and a
random sign. Under a
constant actuator cap (\S\ref{sec:cap}), the block length $n^{*} = \Theta(\sqrt{T})$ grows with $T$,
which is why capped blocks automatically wash out the $(n - 1)/(n - 2)$ dither penalty.

\section{A capped actuator}\label{sec:cap}

Our capped-exploration theorems impose a per-round \emph{probe-variance cap}
$0 \le \mathrm{Var}(u_{t} \mid \F_{t-1}) = v_{t} \le \kappa_{t}$ (for a symmetric probe
$\pm\sqrt{v_{t}}$ with available headroom $h_{t}$, $\kappa_{t} = h_{t}^{2}$; \S\ref{sec:real}).
This constraint is distinct from a physical hard action bound $u_{\min} \le u_{t} \le u_{\max}$: in
Proposition~\ref{prop:bayesopt}, the Gaussian prior and affine oracle action permit an unbounded
posterior-mean action $u^{*}(\hat{\theta}_{t-1})$ while capping only the injected probe variance;
full policy-level optimality under hard action bounds $u_{\min} \le u_{t} \le u_{\max}$ is not
proved here. Under probe-variance caps, one might guess that a tight cap favours tapering; in fact,
the exact opposite is true.

\subsection{Exact Bayes optimality and greedy-fill dominance}

Strengthening Assumption~A2 to the Gaussian Level~B channel and A4 to a fixed
Gaussian prior ($I_{0} > 0$, affine $u^{*}$), we first establish why minimising the reduced
objective~\eqref{eq:reduced} under deterministic per-round probe-variance caps
$0 \le v_{t} \le \kappa_{t}$ (recall $K = Ag^{2}$, $c = \eta/\sigma^{2}$, and
$C_{t} = \sum_{s \le t}\kappa_{s}$) is an exact policy-level Bayes problem, not merely a heuristic
surrogate.

\begin{proposition}[Exact finite-$T$ Bayes optimality of $F(v)$]\label{prop:bayesopt}
  Consider the affine Gaussian model~\eqref{eq:excess}--\eqref{eq:channel} with prior $\theta \sim
  N(\theta_{0}, I_{0}^{-1})$ ($I_{0} > 0$) and per-round variance caps $\mathrm{Var}(u_{t} \mid
  \F_{t-1}) \le \kappa_{t}$ almost surely. Then every adaptive policy $\pi$ satisfies
  \[
    \E_{\Pi}\bigl[R_{T}(\pi, \theta)\bigr] \;\ge\; F(\bar{v}) \;\ge\;
    \min_{0 \le v_{t} \le \kappa_{t}} F(v),
  \]
  where $\bar{v}_{t} = \E_{\Pi}[v_{t}] \in [0, \kappa_{t}]$. Moreover, the lower bound is attained
  with equality at every finite $T$ by the policy that plays $u_{t} = u^{*}(\hat{\theta}_{t-1}) +
  s_{t}\sqrt{v_{t}^{*}}$, where $\hat{\theta}_{t-1} = \E[\theta \mid \F_{t-1}]$ is the Gaussian
  posterior mean, $s_{t} \in \{-1, +1\}$ are independent fair signs, and $v^{*} = \arg\min_{0 \le
  v_{t} \le \kappa_{t}} F(v)$.
\end{proposition}

\begin{proof}
  For any policy $\pi$, taking prior expectations in~\eqref{eq:identity} gives
  $\E_{\Pi}[R_{T}(\pi,\theta)] = A\sum_{t=1}^{T}(\E_{\Pi}[v_{t}] + \E_{\Pi}[\beta_{t}^{2}])$.
  Because $\bar{u}_{t}$ is $\F_{t-1}$-measurable and $u^{*}(\theta)$ is affine with slope $g$,
  $\E_{\Pi}[\beta_{t}^{2} \mid \F_{t-1}] \ge g^{2}\mathrm{Var}(\theta \mid \F_{t-1})$, with equality
  when $\bar{u}_{t} = u^{*}(\hat{\theta}_{t-1})$. Write the history up to round $t - 1$ as $h_{t-1} = (e_{1}, y_{1}, \dots, e_{t-1}, y_{t-1})$.
  Because the policy's randomisation kernel $q_{s}(e_{s} \mid h_{s-1})$ does not depend on $\theta$
  and $\varepsilon_{s} \sim N(0, \sigma^{2})$ is independent of $(\F_{s-1}, e_{s})$, the sequential
  likelihood factorises as
  \[
    p_{\theta}(h_{t-1})
    = \prod_{s=1}^{t-1} q_{s}(e_{s} \mid h_{s-1})\,
      \frac{1}{\sqrt{2\pi\sigma^{2}}}
      \exp\!\left(-\frac{(y_{s} - \theta\sqrt{\eta}\,e_{s})^{2}}{2\sigma^{2}}\right).
  \]
  Multiplying by the Gaussian prior density $p(\theta) \propto \exp(-\tfrac{1}{2}I_{0}(\theta -
  \theta_{0})^{2})$, every $\theta$-free policy kernel $q_{s}$ cancels in Bayes' rule, leaving a
  conjugate Gaussian posterior $\theta \mid \F_{t-1} \sim N(\hat{\theta}_{t-1}, (I_{0} +
  c\sum_{s<t} e_{s}^{2})^{-1})$ with exact posterior variance
  $\mathrm{Var}(\theta \mid \F_{t-1}) = (I_{0} + c\sum_{s < t} e_{s}^{2})^{-1}$. Since
  $x \mapsto (I_{0} + cx)^{-1}$ is convex on $[0, \infty)$ and $\E_{\Pi}[\sum_{s<t} e_{s}^{2}] =
  \sum_{s<t} \bar{v}_{s}$, Jensen's inequality gives
  \[
    \E_{\Pi}\!\left[\frac{1}{I_{0} + c\sum_{s<t} e_{s}^{2}}\right]
    \;\ge\; \frac{1}{I_{0} + c\sum_{s<t}\bar{v}_{s}},
  \]
  so $\E_{\Pi}[R_{T}(\pi,\theta)] \ge F(\bar{v})$ with $\bar{v}_{t} \in [0, \kappa_{t}]$. When
  $e_{t} = s_{t}\sqrt{v_{t}^{*}}$ with deterministic $v_{t}^{*}$, $\sum_{s<t} e_{s}^{2} =
  \sum_{s<t} v_{s}^{*}$ deterministically, making both the posterior-mean inequality and Jensen's
  inequality exact equalities.
\end{proof}

Proposition~\ref{prop:bayesopt} connects the capped reduced objective directly to exact finite-$T$
Bayes regret; Proposition~\ref{prop:bayes_vs_freq} below formalises how its $(K/(2c\kappa))\ln T$
second-order penalty contrasts with capped local-frequentist explore-then-commit.

Now consider the broader class of objectives $F(v) = A\sum_{t=1}^{T} v_{t} +
\sum_{t=1}^{T}\phi_{t}(S_{t-1})$, where each $\phi_{t}$ is \emph{any} non-increasing function on
$[0, \infty)$ (no convexity required), subject to $0 \le v_{t} \le \kappa_{t}$ with $\kappa_{t} \ge
0$ and cap prefix sums $C_{t} = \kappa_{1} + \cdots + \kappa_{t}$ ($C_{0} = 0$). The \emph{greedy
fill} of total mass $M \in [0, C_{T}]$, denoted $\Gfill(M)$, saturates each round at its cap until
$M$ is exhausted:
\[
  \Gfill_{t}(M) = \max\bigl(0,\, \min(\kappa_{t},\, M - C_{t-1})\bigr).
\]

\begin{theorem}[Greedy-fill optimality]\label{thm:greedy}
  For every feasible schedule $v$ ($0 \le v_{t} \le \kappa_{t}$) of total mass $M =
  \sum_{t=1}^{T} v_{t}$, we have $F(\Gfill(M)) \le F(v)$. The inequality is strict whenever $v$ has
  strictly smaller prefix sum than $\Gfill(M)$ before some round $t$ whose $\phi_{t}$ is strictly
  decreasing. (Step-by-step proof: Appendix~\ref{app:proofs}; Rocq formalisation:
  Appendix~\ref{app:checks}.)
\end{theorem}

\begin{proof}
  Every feasible schedule satisfies $S_{t} \le M$ (non-negativity) and $S_{t} \le C_{t}$ (caps), so
  $S_{t} \le \min(M, C_{t})$ for all $t$. The greedy fill $\Gfill(M)$ attains prefix sums
  $\min(M, C_{t})$ at every $t$ simultaneously. Because each $\phi_{t}$ is non-increasing and the
  linear exploration cost $AM$ is identical for both schedules, $F(\Gfill(M)) \le F(v)$.
\end{proof}

Theorem~\ref{thm:greedy} (the comparison at every fixed total mass) is machine-checked in Rocq~9.3 at every finite horizon over
\texttt{Stdlib.Reals} without convexity and independently corroborated on an exhaustive non-convex
$T = 3$ schedule grid (both in Appendix~\ref{app:checks}). For the convex model
term $\phi_{t}(S) = K/(I_{0} + cS)$ ($I_{0} > 0$), KKT conditions also yield
Theorem~\ref{thm:greedy} directly; bypassing convexity matters for non-convex estimation terms such
as step-function or thresholded losses.

Two structural consequences follow immediately: (i) the $T$-dimensional capped problem reduces to
the \emph{one-dimensional} infimum $\inf_{M \in [0, C_{T}]} F(\Gfill(M))$, which is attained as a
minimum whenever each $\phi_{t}$ is lower semicontinuous (in particular, continuous); and (ii)
adding a total budget cap $\sum_{t} v_{t} \le \bar{M}$ simply restricts $M$ to
$[0, \min(\bar{M}, C_{T})]$, altering the optimal total mass without ever altering the front-loaded
shape. Algorithm~\ref{alg:greedy} summarises both the uncapped local-minimax ETC policy of
\S\ref{sec:attain} and the exact finite-$T$ Bayes-optimal capped greedy-fill policy.

\begin{figure}[!ht]
  \centering
  \small
  \begin{minipage}{0.94\textwidth}
    \hrule height 0.9pt
    \vspace{4pt}
    \noindent\refstepcounter{algbox}\label{alg:greedy}\textbf{Algorithm~\thealgbox:}
    \textbf{Fixed-Magnitude Explore-Then-Commit and Capped Greedy-Fill Control}
    \vspace{3pt}
    \hrule height 0.5pt
    \vspace{4pt}
    \noindent\textbf{Inputs:} Horizon $T$, loss curvature $A > 0$, oracle action $u^{*}(\cdot)$ with
    slope $g = u^{*\prime}(\theta_{0})$, Fisher rate $c = \eta/\sigma^{2}$, reference $\theta_{0}$,
    prior precision $I_{0} \ge 0$, projection half-width $h_{T} > 0$ (for nonlinear ETC),
    deterministic per-round variance caps $(\kappa_{t})_{t=1}^{T}$ ($\kappa_{t} \in [0, \infty]$,
    $C_{T} = \sum_{t=1}^{T}\kappa_{t}$), and optional total energy budget $\bar{M} \in (0, \infty]$
    (default $\bar{M} = +\infty$ when unconstrained).
    \begin{enumerate}\setlength{\itemsep}{2pt}\setlength{\parskip}{0pt}
      \item \emph{Choose total probe energy $M^{*}$:}
        \begin{itemize}\setlength{\itemsep}{1pt}\setlength{\parskip}{0pt}
          \item \emph{Uncapped frequentist ETC} ($I_{0} = 0$, $\kappa_{1} = \infty$; Prop.~\ref{prop:etc}, Cor.~\ref{cor:nonlinear}):
            set $M^{*} = \sqrt{K(T - 1)/(Ac)}$ (or $\sqrt{KT/(Ac)}$ with projection onto
            $[\theta_{0} - h_{T}, \theta_{0} + h_{T}]$ for nonlinear $u^{*}$).
          \item \emph{Capped exact Bayes} (affine $u^{*}$, Gaussian Level~B channel, $I_{0} > 0$,
            deterministic finite caps $0 \le \kappa_{t} < \infty$; Prop.~\ref{prop:bayesopt}, Thm.~\ref{thm:varying}):
            find a minimiser
            $M^{*} \in \arg\min_{0 \le M \le \min(\bar{M}, C_{T})} F(\Gfill(M))$ of the
            one-dimensional convex objective (computed via Theorem~\ref{thm:varying}(i)'s stopping condition, truncated at $\min(\bar{M}, C_{T})$).
        \end{itemize}
      \item \emph{Form the greedy-fill variance schedule:} for $t = 1, \dots, T$, set
        $v_{t}^{*} = \max\bigl(0,\, \min(\kappa_{t},\, M^{*} - C_{t-1})\bigr)$ (with $C_{0} = 0$;
        in uncapped ETC this puts $v_{1}^{*} = M^{*}$ and $v_{t}^{*} = 0$ for $t \ge 2$).
      \item \emph{Initialise sufficient statistics:} $P_{0} \leftarrow I_{0}$, $b_{0} \leftarrow I_{0}\theta_{0}$
        (for $I_{0} = 0$, use $\hat{\theta}_{0} = \theta_{0}$ on round $1$ and OLS thereafter).
      \item \textbf{For} $t = 1, \dots, T$:
        \begin{enumerate}\setlength{\itemsep}{1pt}\setlength{\parskip}{0pt}
          \item Compute $\hat{\theta}_{t-1} = b_{t-1}/P_{t-1}$ (if $P_{t-1} > 0$, else $\theta_{0}$;
            project onto $[\theta_{0} - h_{T}, \theta_{0} + h_{T}]$ in nonlinear ETC).
          \item Draw an independent fair sign $s_{t} \in \{-1, +1\}$ and set
            $e_{t} = s_{t}\sqrt{v_{t}^{*}}$.
          \item Play $u_{t} = u^{*}(\hat{\theta}_{t-1}) + e_{t}$ and observe residualised outcome $y_{t}$.
          \item Update $P_{t} \leftarrow P_{t-1} + c\,e_{t}^{2}$ and
            $b_{t} \leftarrow b_{t-1} + (\sqrt{\eta}/\sigma^{2})e_{t}y_{t}$.
        \end{enumerate}
    \end{enumerate}
    \vspace{2pt}
    \hrule height 0.9pt
  \end{minipage}
\end{figure}

\subsection{Under the model's term, a constant cap costs an additive logarithm}

\begin{theorem}[Constant cap]\label{thm:cap}
  With $\phi_{t}(S) = K/(I_{0} + cS)$, $I_{0} > 0$, and a constant cap $\kappa_{t} \equiv \kappa > 0$,
  let $F^{*}_{T} := \min\{F(v) : 0 \le v_{t} \le \kappa\}$. The optimal greedy-fill block has length $n^{*} = \sqrt{KT/(Ac)}/\kappa + O(1)$, its leading cost
  is the uncapped floor $\cc\sqrt{T}$, and the price of the cap is an additive logarithm from the harmonic sum inside the exploring block, plus a $\kappa$-dependent constant:
  \[
    F^{*}_{T} = \cc\sqrt{T} + \frac{K}{2c\kappa}\ln T + C_{\kappa} + O(T^{-1/2}), \qquad
    C_{\kappa} = -\frac{AI_{0}}{c} + \frac{K}{c\kappa}\!\left[\ln\frac{\sqrt{K/(Ac)}}{\kappa}
      - \psi\!\left(\frac{I_{0}}{c\kappa}\right) - 1\right],
  \]
  where $\psi$ is the digamma function and $C_{\kappa}$ is a horizon-independent constant. (Proof:
  Appendix~\ref{app:proofs}.)
\end{theorem}

Combining Proposition~\ref{prop:bayesopt} and Theorem~\ref{thm:cap} with an upper bound for capped greedy-fill ETC contrasts the fixed-prior Bayes value with the worst-case regret of one policy on a shrinking local-frequentist neighbourhood.

\begin{proposition}[Fixed-prior capped Bayes regret vs.\ local frequentist ETC upper bound]\label{prop:bayes_vs_freq}
  Consider the affine Gaussian model~\eqref{eq:excess}--\eqref{eq:channel} under a constant
  per-round variance cap $0 \le v_{t} \le \kappa$ ($\kappa > 0$).
  \begin{enumerate}
    \item[(a)] \emph{Fixed-prior Bayes (exact).} For any fixed Gaussian prior
      $\theta \sim N(\theta_{0}, I_{0}^{-1})$ ($I_{0} > 0$),
      \[
        \inf_{\pi\text{ capped}} \E_{\Pi}\bigl[R_{T}(\pi, \theta)\bigr]
        = \cc\sqrt{T} + \frac{K}{2c\kappa}\ln T + C_{\kappa} + O(T^{-1/2}).
      \]
    \item[(b)] \emph{Local frequentist ETC (upper bound).} On any fixed-$\Lambda$ neighbourhood
      $|\theta - \theta_{0}| \le \Lambda T^{-1/4}$ ($\Lambda > 0$, $I_{0} = 0$), let
      $M_{T} = \sqrt{KT/(Ac)}$ and $n_{T} = \lceil M_{T}/\kappa\rceil$. Whenever $n_{T} < T$, the
      capped greedy-fill ETC policy playing $u^{*}(\theta_{0}) + s_{t}\sqrt{\Gfill_{t}(M_{T})}$
      (independent fair signs $s_{t} \in \{-1, +1\}$) on rounds $1, \dots, n_{T}$ and committing to
      $u^{*}(\hat{\theta})$ via OLS on rounds $n_{T} + 1, \dots, T$ satisfies
      \[
        \sup_{|\theta - \theta_{0}| \le \Lambda T^{-1/4}} R_{T}(\pi_{\mathrm{ETC}}, \theta)
        \;\le\; \cc\sqrt{T} + \frac{K\Lambda^{2}}{\kappa}\sqrt{\frac{K}{Ac}} + K\Lambda^{2}T^{-1/2}
        \;=\; \cc\sqrt{T} + O_{\Lambda,\kappa}(1).
      \]
  \end{enumerate}
\end{proposition}

\begin{proof}
  Part~(a) combines Proposition~\ref{prop:bayesopt} and Theorem~\ref{thm:cap}. For~(b), the
  realised probe energy over rounds $1, \dots, n_{T}$ equals
  $\sum_{t=1}^{n_{T}} \Gfill_{t}(M_{T}) = M_{T}$ deterministically, so $\hat{\theta}$ is unbiased
  with exact variance $1/(cM_{T})$ and
  \[
    R_{T}(\pi_{\mathrm{ETC}}, \theta)
    = n_{T}K(\theta - \theta_{0})^{2} + AM_{T} + \frac{(T - n_{T})K}{cM_{T}}
    \;\le\; n_{T}K\Lambda^{2}T^{-1/2} + AM_{T} + \frac{TK}{cM_{T}}
  \]
  for all $|\theta - \theta_{0}| \le \Lambda T^{-1/4}$. Substituting $AM_{T} + TK/(cM_{T}) = \cc\sqrt{T}$
  and $n_{T} = \lceil M_{T}/\kappa\rceil \le (\sqrt{K/(Ac)}/\kappa)\sqrt{T} + 1$ yields the stated
  bound.
\end{proof}

Proposition~\ref{prop:bayes_vs_freq}(b) is an upper bound for capped ETC, not a
second-order frequentist minimax expansion: the logarithmic gap in~(a) arises because a fixed
$O(1)$ prior precision produces $O(1/t)$ posterior variances across the $n^{*} = \Theta(\sqrt{T})$
exploring rounds (summing to $\Theta(\ln T)$), whereas on a shrinking $\Lambda T^{-1/4}$ neighbourhood each
exploring round pays worst-case prior squared error $O(\Lambda^{2}T^{-1/2})$, summing to
$O(n_{T}\Lambda^{2}T^{-1/2}) = O_{\Lambda,\kappa}(1)$.

Thus, under any fixed positive actuator limit $\kappa > 0$, the cap leaves the leading
$\cc\sqrt{T}$ constant completely intact and adds $(K/(2c\kappa))\ln T + O(1)$ to the fixed-prior Bayes regret;
tightening $\kappa$ simply stretches the initial full-power block proportionally to $1/\kappa$.
Figure~\ref{fig:fig3} and Table~\ref{tab:cap} (Appendix~\ref{app:checks}) confirm this logarithmic
price across three actuator caps ($\kappa = 0.1, 0.03, 0.01$): every cost ratio
$F^{*}_{T}/\text{floor}$ decreases toward $1$ and per-decade excess increments converge to
$K\ln 10/(2c\kappa)$, whereas the $1/\sqrt{t}$ taper clipped to the same cap sits $12$--$40\%$
above the optimal block and drifts toward its uncapped $\sqrt{2}$ penalty. Detailed Hessian,
projected-gradient, and per-decade numerical checks appear in Appendix~\ref{app:checks}.

\subsection{A tighter actuator explores for longer, not more gently}

\begin{figure}[H]
  \centering
  \begin{tikzpicture}
    \begin{axis}[
      name=ax3,
      width=0.45\textwidth,
      height=5.3cm,
      xlabel={Horizon $T$},
      ylabel={Cap excess $F^{*}_{T} - \text{floor}$},
      xmin=2.9, xmax=8.1,
      ymin=0, ymax=58,
      xtick={3,4,5,6,7,8},
      xticklabels={$10^{3}$,$10^{4}$,$10^{5}$,$10^{6}$,$10^{7}$,$10^{8}$},
      grid=major,
      grid style={dashed, gray!25},
      tick label style={font=\footnotesize},
      label style={font=\small},
      title={\small (a) Additive logarithmic cap price (Thm.~\ref{thm:cap})},
      title style={font=\small, yshift=-2pt},
      legend style={font=\scriptsize, at={(0.03,0.97)}, anchor=north west, fill=white, fill opacity=0.9, text opacity=1, draw=gray!50, cells={anchor=west}},
    ]
      \addplot[plotcrimson, very thick, mark=triangle*, mark size=1.6pt] coordinates {
        (3.00,6.473) (3.50,9.854) (4.00,13.326) (4.50,16.817) (5.00,20.308)
        (5.50,23.797) (6.00,27.284) (6.50,30.768) (7.00,34.252) (8.00,41.218)
      };
      \addlegendentry{$\kappa = 0.01$ (slope $6.96$/dec)}
      \addplot[plotteal, very thick, mark=square*, mark size=1.4pt] coordinates {
        (3.00,2.331) (3.50,3.409) (4.00,4.528) (4.50,5.666) (5.00,6.815)
        (5.50,7.969) (6.00,9.126) (6.50,10.285) (7.00,11.444) (8.00,13.765)
      };
      \addlegendentry{$\kappa = 0.03$ (slope $2.32$/dec)}
      \addplot[plotnavy, very thick, mark=*, mark size=1.5pt] coordinates {
        (3.00,0.739) (3.50,1.058) (4.00,1.390) (4.50,1.730) (5.00,2.073)
        (5.50,2.418) (6.00,2.765) (6.50,3.112) (7.00,3.460) (8.00,4.156)
      };
      \addlegendentry{$\kappa = 0.10$ (slope $0.70$/dec)}
    \end{axis}

    \begin{axis}[
      at={(ax3.south east)},
      xshift=1.55cm,
      width=0.45\textwidth,
      height=5.3cm,
      xlabel={Horizon $T$},
      ylabel={Block length $n^{*}$},
      xmin=2.9, xmax=8.1,
      ymin=1.5, ymax=5.6,
      xtick={3,4,5,6,7,8},
      xticklabels={$10^{3}$,$10^{4}$,$10^{5}$,$10^{6}$,$10^{7}$,$10^{8}$},
      ytick={2,3,4,5},
      yticklabels={$10^{2}$,$10^{3}$,$10^{4}$,$10^{5}$},
      grid=major,
      grid style={dashed, gray!25},
      tick label style={font=\footnotesize},
      label style={font=\small},
      title={\small (b) Optimal block duration $n^{*} \propto \sqrt{T}/\kappa$},
      title style={font=\small, yshift=-2pt},
      legend style={font=\scriptsize, at={(0.03,0.97)}, anchor=north west, fill=white, fill opacity=0.9, text opacity=1, draw=gray!50, cells={anchor=west}},
    ]
      \addplot[plotcrimson, very thick, mark=triangle*, mark size=1.6pt] coordinates {
        (3.00,2.6096) (3.50,2.9435) (4.00,3.2415) (4.50,3.5184) (5.00,3.7834)
        (5.50,4.0419) (6.00,4.2967) (6.50,4.5494) (7.00,4.8009) (8.00,5.3022)
      };
      \addlegendentry{$\kappa = 0.01$}
      \addplot[plotteal, very thick, mark=square*, mark size=1.4pt] coordinates {
        (3.00,2.2201) (3.50,2.5185) (4.00,2.7938) (4.50,3.0577) (5.00,3.3156)
        (5.50,3.5700) (6.00,3.8225) (6.50,4.0739) (7.00,4.3247) (8.00,4.8254)
      };
      \addlegendentry{$\kappa = 0.03$}
      \addplot[plotnavy, very thick, mark=*, mark size=1.5pt] coordinates {
        (3.00,1.7324) (3.50,2.0128) (4.00,2.2810) (4.50,2.5403) (5.00,2.7959)
        (5.50,3.0492) (6.00,3.3008) (6.50,3.5516) (7.00,3.8022) (8.00,4.3026)
      };
      \addlegendentry{$\kappa = 0.10$}
    \end{axis}
  \end{tikzpicture}
  \caption{Constant actuator cap on the benchmark plant (Table~\ref{tab:cap}): (a) the excess cost
    $F^{*}_{T} - (\cc\sqrt{T} - AI_{0}/c)$ grows linearly in $\log_{10} T$ with exact slope
    $K\ln 10/(2c\kappa)$; (b) optimal block length $n^{*}$ scales as $\sqrt{T}/\kappa$ across five
    orders of magnitude.}
  \label{fig:fig3}
\end{figure}
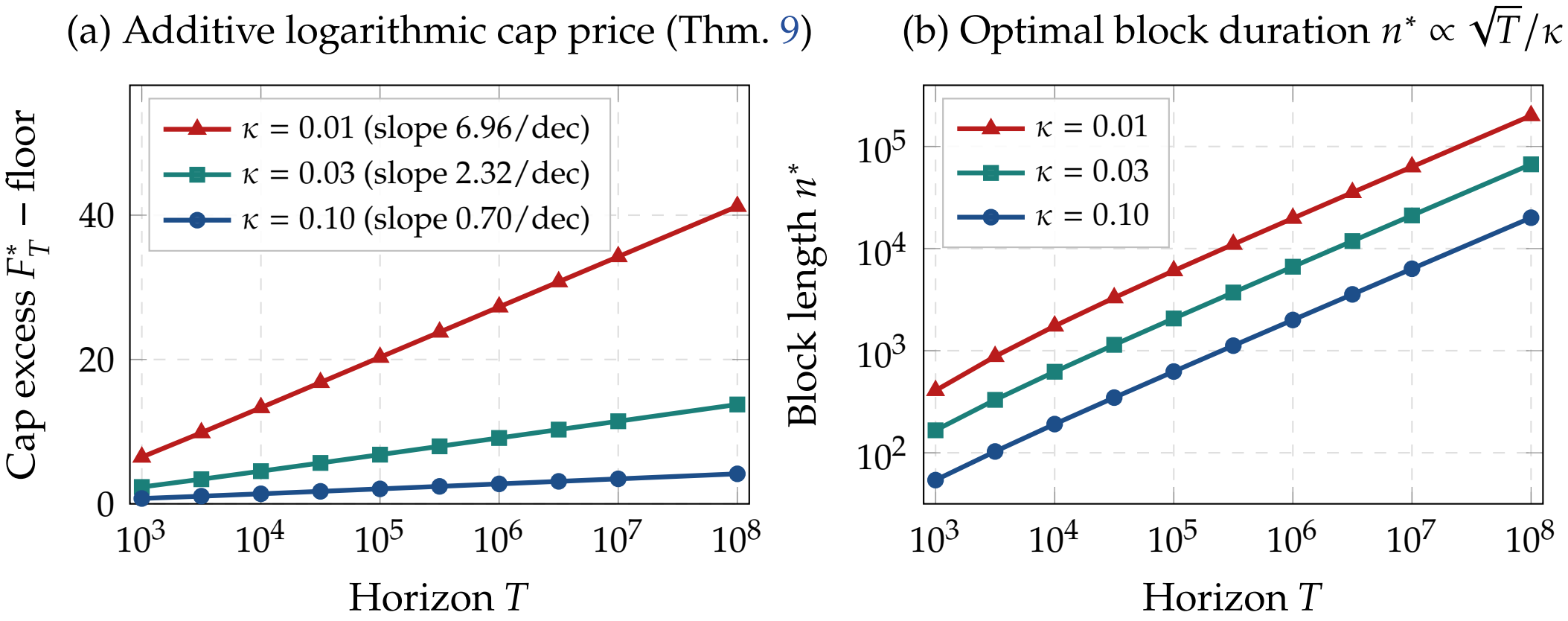

Because $n^{*} \approx \sqrt{KT/(Ac)}/\kappa$, tightening the actuator cap by $10\times$ (from
$\kappa = 0.1$ to $0.01$) lengthens the exploring block roughly $10\times$ (from $1\,999$ to
$19\,801$ rounds at $T = 10^{6}$; Figure~\ref{fig:fig3}(b)). Treating an actuator limit as a call for
a softer, tapered probe misdiagnoses the constraint: a cap is a \emph{rate} limit on how fast
information can be bought, and the optimal response to a rate limit is duration, not shape: probe
at the cap for $n^{*}$ rounds, then stop.

\section{Varying caps and budgets: what is invariant}\label{sec:varying}

Theorem~\ref{thm:greedy} reduces any cap schedule $(\kappa_{t})_{t=1}^{T}$ to choosing a single
total mass $M \in [0, C_{T}]$. When caps vary across rounds, no closed form exists for $n^{*}$,
and a stopping condition that contains no cap level takes its place.

\subsection{The stopping condition contains no cap level}

For any total mass $M \in (0, C_{T}]$, let $n(M) = \min\{n \ge 1 : C_{n} \ge M\}$ be the round on
which the greedy fill finishes delivering $M$ (so $C_{n-1} < M \le C_{n}$ and necessarily
$\kappa_{n} > 0$). Before round $t$ the fill holds $\min(M, C_{t-1})$, so on each non-degenerate
interval $(C_{n-1}, C_{n})$ its cost and derivative are
\[
  F_{T}(M) = AM + \sum_{t=1}^{n}\frac{K}{I_{0} + cC_{t-1}} + \frac{K(T - n)}{I_{0} + cM},
  \qquad F_{T}'(M) = A - \frac{Kc(T - n)}{(I_{0} + cM)^{2}} .
\]
Because $F_{T}$ is continuous and piecewise convex on $[0, C_{T}]$, its slope increases strictly
inside each active interval $(C_{n-1}, C_{n})$ (for $n < T$) and jumps upward at every breakpoint
$C_{n}$. The slope $F_{T}'(M)$ contains no cap level, because the caps enter only through the round
index $n(M)$. Hence the \emph{stopping condition} $A(I_{0} + cS)^{2} = Kc(T - n)$ is cap-free, while
the optimal \emph{mass} $S^{*}$ moves with the schedule.

When interior rounds have zero caps ($\kappa_{t} = 0$), consecutive prefix sums coincide on a plateau
$C_{n_{-}} = C_{n_{-}+1} = \dots = C_{n_{+}}$. The left slope at $C = C_{n_{-}}$ comes from the
active interval ending at $n_{-}$, whereas the right slope comes from the next active interval
starting at $n_{+} + 1$ (if $n_{+} < T$). Accounting for plateaus gives the exact optimality
characterisation for arbitrary non-negative cap schedules.

\begin{theorem}[Varying cap, budget, and idle prefix]\label{thm:varying}
  Let $I_{0} > 0$ and $0 \le \kappa_{t} < \infty$ for $t = 1, \dots, T$. Write
  $F_{T}(M) := F(\Gfill(M))$ for the cost of the greedy fill of mass $M \in [0, C_{T}]$, $S^{*}$
  for its minimiser and $n^{*}$ for the first round in which the greedy fill of mass $S^{*}$
  reaches $S^{*}$.
  \begin{enumerate}
    \item[(i)] \emph{Exact stopping condition.} If $C_{T} = 0$, then $S^{*} = 0$ and $n^{*} = 0$.
      Otherwise, $F_{T}$ is convex on $[0, C_{T}]$ with non-decreasing one-sided derivatives:
      $S^{*} = 0$ if $F_{T}'(0^{+}) \ge 0$ (i.e.\ $AI_{0}^{2} \ge Kc(T - n_{1})$, where
      $n_{1} = \min\{k : \kappa_{k} > 0\}$), and otherwise either
      \begin{itemize}
        \item $S^{*} \in (C_{n-1}, C_{n})$ solves $A(I_{0} + cS^{*})^{2} = Kc(T - n)$ inside an
          active interval ($\kappa_{n} > 0$), or
        \item $S^{*} = C > 0$ sits at a cap breakpoint with plateau indices
          $n_{-} = \min\{k \ge 1 : C_{k} = C\}$ and $n_{+} = \max\{k \le T : C_{k} = C\}$,
          satisfying
          \[
            Kc(T - n_{+} - 1) \;\le\; A(I_{0} + cC)^{2} \;\le\; Kc(T - n_{-})
          \]
          (omitting the left inequality when $n_{+} = T$, i.e.\ $C = C_{T}$).
      \end{itemize}
      When all caps are strictly positive ($n_{-} = n_{+} = n$), the breakpoint condition reduces to
      $Kc(T - n - 1) \le A(I_{0} + cC_{n})^{2} \le Kc(T - n)$. Under a total budget cap $\bar{M}$,
      the optimal delivered mass is $\min(\bar{M}, S^{*})$, delivered by the greedy fill ending at
      round $n^{*} = \min\{n \ge 0 : C_{n} \ge \min(\bar{M}, S^{*})\}$.
    \item[(ii)] \emph{Idle prefix.} If $\kappa_{t} = 0$ for $t \le m$, then
      $F(T;\ m \text{ idle rounds, then caps}) = mK/I_{0} + F(T - m;\ \text{caps})$: an initially
      dead actuator adds a fixed cost without distorting the remaining problem.
    \item[(iii)] \emph{Flat tail.} Once the budget is spent, any additional round that explores
      nothing adds one estimation term and removes one exploitation term at the same information, so
      the two cancel identically. For this reason $n^{*}$ is defined as the \emph{first} round
      reaching the optimal mass.
  \end{enumerate}
  (Proof: Appendix~\ref{app:proofs}.)
\end{theorem}

Figure~\ref{fig:fig4}(a) and Table~\ref{tab:varying} (Appendix~\ref{app:checks}) evaluate five cap
schedules at $T = 4000$ whose stopping rounds span a $6.9\times$ range ($236$ to $1\,632$; active
exploring rounds $236$ to $767$, with the dead-first-third schedule idling for $1\,333$ rounds and
probing actively for $299$). In every case, the exact optimum stops on Theorem~\ref{thm:varying}(i)'s
round and matches its interior root to $77$-digit precision in PARI/GP, whereas the classical uncapped
formula $S_{0} = \sqrt{KT/(Ac)} - I_{0}/c$ ignores when caps open and overstates the delivered mass
by $1.327\times$ on the dead-first-third schedule. Independent multi-start box-constrained L-BFGS-B
verification across $240$ random instances is detailed in Appendix~\ref{app:checks}.

Theorem~\ref{thm:varying}(ii) shows that an idle prefix reduces the effective horizon in the Bayes
objective; the same mechanism sharpens Proposition~\ref{prop:finiteH}'s exact finite-$T$ minimax
phase transition under \emph{arbitrary} per-round caps $\kappa_{t} \ge 0$.

\begin{corollary}[Exact finite-$T$ exploration threshold under arbitrary caps]\label{cor:capthreshold}
  Consider the affine Gaussian model~\eqref{eq:excess}--\eqref{eq:channel} with $u^{*}(\theta) =
  u^{*}(\theta_{0}) + g(\theta - \theta_{0})$, $I_{0} = 0$, and arbitrary per-round variance caps
  $0 \le v_{t} \le \kappa_{t}$ ($\kappa_{t} \ge 0$, $t = 1, \dots, T$), on
  $|\theta - \theta_{0}| \le \Lambda T^{-1/4}$ ($\delta = \Lambda T^{-1/4}$). Let
  $\tau = \min\{t \in \{1, \dots, T\} : \kappa_{t} > 0\}$ be the first active round (with
  $\tau = T + 1$ if $C_{T} = 0$), and define
  \[
    \Lambda_{0,T,\tau} := \begin{cases}
      \Lambda_{0}\!\left(\dfrac{T}{T - \tau}\right)^{1/4}, & \text{if } \tau < T, \\[8pt]
      +\infty, & \text{if } \tau \ge T.
    \end{cases}
  \]
  Then never probing ($u_{t} \equiv u^{*}(\theta_{0})$) is exact finite-$T$ minimax over all capped
  adaptive policies \emph{if and only if} $\Lambda \le \Lambda_{0,T,\tau}$. In particular, whenever $\tau < T$,
  the threshold depends solely on the first active round $\tau$ and is completely invariant to the
  cap magnitude $\kappa_{\tau} > 0$.
\end{corollary}

\begin{proof}
  \emph{If ($\Lambda \le \Lambda_{0,T,\tau}$).} Every feasible capped policy has $v_{s} = 0$ for all $s < \tau$,
  so $S_{t-1} = 0$ for $t \le \tau$ and $\sum_{t=1}^{T}\E_{\Pi}[S_{t-1}] =
  \sum_{t=\tau+1}^{T}\E_{\Pi}[S_{t-1}] \le (T - \tau)_{+}\E_{\Pi}[S_{T}]$. Repeating the
  two-point-prior KL chain-rule argument of Proposition~\ref{prop:finiteH}(a) gives
  \[
    \sup_{|\theta - \theta_{0}| \le \delta} R_{T}(\pi, \theta)
    \;\ge\; K\Lambda^{2}\sqrt{T} + \bigl(A - Kc\delta^{4}(T - \tau)_{+}\bigr)\E_{\Pi}[S_{T}].
  \]
  The probe-energy coefficient is non-negative whenever $\tau \ge T$ or
  $\Lambda \le \Lambda_{0}(T/(T - \tau))^{1/4} = \Lambda_{0,T,\tau}$, and never probing attains $K\Lambda^{2}\sqrt{T}$
  identically.

  \emph{Only if ($\Lambda > \Lambda_{0,T,\tau}$, so $\tau < T$ and $\kappa_{\tau} > 0$).} Play
  $u^{*}(\theta_{0})$ on rounds $1, \dots, \tau - 1$, inject a single fixed-magnitude probe
  $e_{\tau} = s_{\tau}\sqrt{m}$ at round $\tau$ with $m := \min(\kappa_{\tau}, M_{\tau}^{*}) > 0$,
  where $M_{\tau}^{*} := (\sqrt{Kc(T - \tau)/A} - \delta^{-2})/c > 0$ (strictly positive precisely
  because $\Lambda > \Lambda_{0,T,\tau}$), and commit on rounds $\tau + 1, \dots, T$ to the linearly shrunk
  estimate $\tilde{\theta} = \theta_{0} + \frac{cm\delta^{2}}{1 + cm\delta^{2}}(\hat{\theta} -
  \theta_{0})$. Its worst-case regret over $|\theta - \theta_{0}| \le \delta$ is
  $\tau K\delta^{2} + Am + (T - \tau)K/(cm + \delta^{-2})$, whose gain over never probing
  simplifies identically to
  \[
    K\delta^{2}T - \sup_{|\theta - \theta_{0}| \le \delta} R_{T}(\pi, \theta)
    \;=\; \frac{m\bigl(Kc\delta^{4}(T - \tau) - A - Ac\delta^{2}m\bigr)}{1 + c\delta^{2}m}
  \]
  (verified symbolically in Maxima with zero residual). Since $m \le M_{\tau}^{*}$, we have
  $A + Ac\delta^{2}m \le A + Ac\delta^{2}M_{\tau}^{*} = \sqrt{AKc(T - \tau)}\,\delta^{2} <
  Kc\delta^{4}(T - \tau)$ because $Kc\delta^{4}(T - \tau) > A$. Hence the gain is strictly positive,
  so never probing is not minimax.
\end{proof}

The algebraic final steps of both directions of Corollary~\ref{cor:capthreshold}, and
Proposition~\ref{prop:finiteH}'s exact uncapped gain $Ac\delta^{2}(M_{\tau}^{*})^{2}$, are
machine-checked in Rocq~9.3
(\texttt{anc/p3\_extensions.v}); numerical threshold-invariance sweeps across opening rounds and
four orders of magnitude of $\kappa_{\tau}$ appear in Appendix~\ref{app:checks}.

\subsection{The constant the classical stopping mass drops}

Under a \emph{constant} cap $\kappa > 0$, the stopping round is $n = \lceil S/\kappa\rceil$.
Relaxing the ceiling to $S/\kappa$ turns the stopping condition into a quadratic in the terminal
information $I_{c} = I_{0} + cS_{c}$, whose positive root defines the \emph{smooth} stopping mass
$S_{c}$:
\[
  AI_{c}^{2} + \frac{K}{\kappa}\,I_{c} = KcT + \frac{KI_{0}}{\kappa},
\]
compared against the classical uncapped balance $AI_{\mathrm{cls}}^{2} = KcT$
($I_{\mathrm{cls}} = I_{0} + cS_{0}$), which holds the remaining horizon at the full $T$. Let
$I_{d} = I_{0} + cS_{d}$ denote the terminal information of the exact discrete optimum $S_{d}$.

\begin{theorem}[Smooth and exact stopping mass]\label{thm:overstate}
  Let the cap be a constant $\kappa > 0$, $I_{0} > 0$, and $AI_{0}^{2} \le KcT$.
  \begin{enumerate}
    \item[(a)] Subtracting the two balances eliminates $T$:
      $A(I_{\mathrm{cls}}^{2} - I_{c}^{2}) = KcS_{c}/\kappa$. Consequently, at every horizon $T$,
      $0 \le S_{0} - S_{c} \le K/(2Ac\kappa)$, and
      \[
        S_{c} = \sqrt{\frac{KT}{Ac}} - \frac{I_{0}}{c} - \frac{K}{2Ac\kappa}
          + \frac{B_{\kappa}}{\sqrt{T}} + O(T^{-3/2}), \qquad
        B_{\kappa} = \frac{(K + 4AI_{0}\kappa)\sqrt{K/(Ac)}}{8Ac\kappa^{2}} .
      \]
    \item[(b)] Extending $S_{c}|_{\tau} := 0$ whenever $Kc\tau \le AI_{0}^{2}$, the exact optimum
      $S_{d}$ is bracketed by smooth masses one round apart,
      $S_{c}|_{T - 1} \le S_{d} \le S_{c}|_{T}$. Because $S_{c}|_{\tau}$ is strictly increasing for
      $Kc\tau \ge AI_{0}^{2}$, the unique shift $\rho_{T} \in [0, 1]$ solving
      $AI_{d}^{2} + (K/\kappa)I_{d} = Kc(T - \rho_{T}) + KI_{0}/\kappa$ satisfies
      $S_{d} = S_{c}|_{T - \rho_{T}}$ (with $\rho_{T} = \lceil S_{d}/\kappa\rceil - S_{d}/\kappa$
      off cap boundaries), and
      \[
        0 \;\le\; S_{c} - S_{d} = \frac{K\rho_{T}}{A(I_{c} + I_{d}) + K/\kappa} \;<\; \kappa .
      \]
      The expansion of (a) holds for $S_{d}$ with $B_{\kappa} - \rho_{T}\sqrt{K/(Ac)}/2$ in place
      of $B_{\kappa}$. Moreover, $S_{0} - S_{d} \le K/(2Ac\kappa)$ holds if and only if
      $c\kappa\rho_{T} \le I_{0} + (I_{\mathrm{cls}} - I_{d})/2$, in particular whenever
      $c\kappa \le I_{0}$.
  \end{enumerate}
  (Proof: Appendix~\ref{app:proofs}.)
\end{theorem}

\begin{figure}[H]
  \centering
  \begin{tikzpicture}
    \begin{axis}[
      name=ax4,
      width=0.44\textwidth,
      height=5.4cm,
      xlabel={Round $t$ (horizon $T = 4000$)},
      ylabel={Cumulative energy $S_{t}$},
      xmin=0, xmax=1850,
      ymin=-0.4, ymax=20.5,
      ytick={0,4,8,12,16},
      grid=major,
      grid style={dashed, gray!25},
      tick label style={font=\footnotesize},
      label style={font=\small},
      title={\small (a) Greedy-fill trajectories (Table~\ref{tab:varying})},
      title style={font=\small, yshift=-2pt},
      legend style={font=\tiny, legend columns=2, at={(0.5,0.98)}, anchor=north, fill=white, fill opacity=0.92, text opacity=1, draw=gray!50, cells={anchor=west}},
    ]
      \addplot[plotnavy, very thick] coordinates {
        (1,0.030) (101,3.030) (201,6.030) (301,9.030) (376,11.273) (1850,11.273)
      };
      \addlegendentry{Const.\ $0.03$ ($376$)}
      \addplot[plotteal, very thick] coordinates {
        (1,0.050) (101,4.999) (201,9.849) (236,11.504) (1850,11.504)
      };
      \addlegendentry{Ramp down ($236$)}
      \addplot[plotpurple, thick, dashed] coordinates {
        (1,0.038) (101,3.319) (201,6.495) (301,9.779) (353,11.311) (1850,11.311)
      };
      \addlegendentry{$U(0,0.06)$ ($353$)}
      \addplot[plotamber, very thick] coordinates {
        (1,0.010) (101,1.061) (201,2.211) (376,4.465) (501,6.263) (701,9.464) (767,10.602) (1850,10.602)
      };
      \addlegendentry{Ramp up ($767$)}
      \addplot[plotcrimson, very thick] coordinates {
        (1,0.000) (1333,0.000) (1334,0.030) (1451,3.540) (1551,6.540) (1632,8.956) (1850,8.956)
      };
      \addlegendentry{Dead 1st 1/3 ($299$ act.)}
      \addplot[only marks, mark=*, mark size=1.8pt, black, forget plot] coordinates {
        (376,11.273) (236,11.504) (353,11.311) (767,10.602) (1632,8.956)
      };
    \end{axis}

    \begin{axis}[
      at={(ax4.south east)},
      xshift=1.65cm,
      width=0.44\textwidth,
      height=5.4cm,
      xlabel={Horizon $T$ (thousands)},
      ylabel={Scaled residual $\times\sqrt{T}$},
      xmin=100, xmax=103.2,
      ymin=-3.88, ymax=-3.65,
      ytick={-3.85,-3.80,-3.75,-3.70},
      yticklabel style={/pgf/number format/fixed, /pgf/number format/precision=2, /pgf/number format/fixed zerofill},
      grid=major,
      grid style={dashed, gray!25},
      tick label style={font=\footnotesize},
      label style={font=\small},
      title={\small (b) Discrete rounding sawtooth ($\kappa = 0.03$)},
      title style={font=\small, yshift=-2pt},
      legend style={font=\tiny, at={(0.97,0.97)}, anchor=north east, fill=white, fill opacity=0.92, text opacity=1, draw=gray!50, cells={anchor=west}},
    ]
      \addplot[plotslate, dashed, thick, domain=100:103.2] {-3.75785};
      \addlegendentry{Asymptotic upper edge}
      \addplot[plotteal, very thick, domain=100:103.2] {-3.8579};
      \addlegendentry{Smooth $S_{c}$}
      \addplot[plotnavy, thick, mark=*, mark size=0.9pt] coordinates {
        (100.00,-3.8196) (100.08,-3.8040) (100.16,-3.7884) (100.24,-3.7727) (100.32,-3.8019)
        (100.40,-3.8428) (100.48,-3.8270) (100.56,-3.8112) (100.64,-3.7954) (100.72,-3.7795)
        (100.80,-3.7637) (100.88,-3.8492) (100.96,-3.8332) (101.04,-3.8172) (101.12,-3.8012)
        (101.20,-3.7852) (101.28,-3.7691) (101.36,-3.8544) (101.44,-3.8382) (101.52,-3.8220)
        (101.60,-3.8058) (101.68,-3.7895) (101.76,-3.7733) (101.84,-3.8120) (101.92,-3.8420)
        (102.00,-3.8256) (102.08,-3.8092) (102.16,-3.7927) (102.24,-3.7762) (102.32,-3.7597)
        (102.40,-3.8446) (102.48,-3.8280) (102.56,-3.8114) (102.64,-3.7947) (102.72,-3.7780)
        (102.80,-3.7613) (102.88,-3.8460) (102.96,-3.8292) (103.04,-3.8124) (103.12,-3.7955)
        (103.20,-3.7786)
      };
      \addlegendentry{Exact discrete $S_{d}$}
    \end{axis}
  \end{tikzpicture}
  \caption{(a) Cumulative delivered energy $S_{t}$ for the five varying-cap schedules of
    Table~\ref{tab:varying} ($T = 4000$), with dots marking the exact stopping round $n^{*}$ of
    Theorem~\ref{thm:varying}(i). (b) Sawtooth oscillation of the exact discrete mass residual
    $(S_{0} - S_{d} - K/(2Ac\kappa))\sqrt{T}$ at $\kappa = 0.03$ driven by $\rho_{T} \in [0, 1]$
    (Theorem~\ref{thm:overstate}(b)).}
  \label{fig:fig4}
\end{figure}
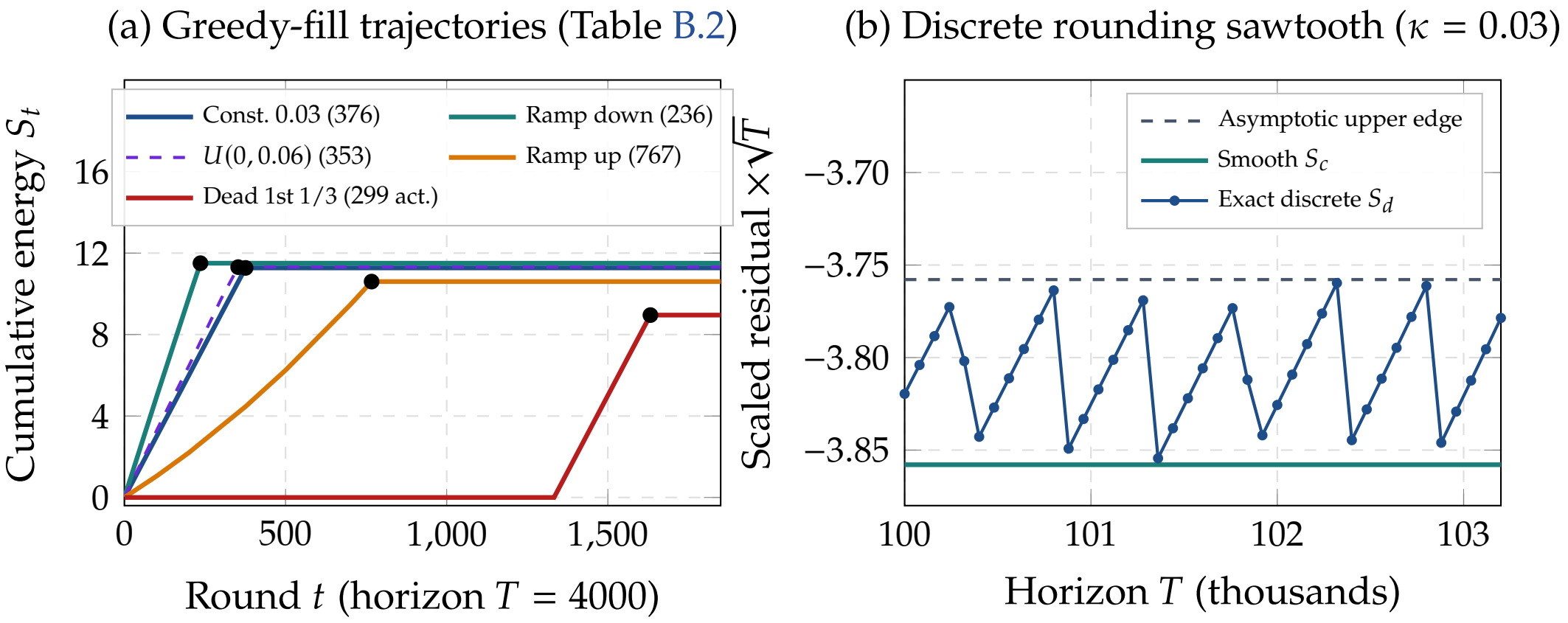

For the smooth mass $S_{c}$, Theorem~\ref{thm:overstate}(a) holds at every finite $T$, not only
asymptotically: at $\kappa = 0.03$, the gap $S_{0} - S_{c}$ climbs monotonically toward the ceiling
$K/(2Ac\kappa) = 0.672154$ while its scaled residual $(S_{0} - S_{c} - K/(2Ac\kappa))\sqrt{T}$
converges to $-B_{\kappa} = -3.85826$. Because $c\kappa = 0.037 < I_{0}$, the exact discrete mass
$S_{d}$ likewise stays strictly below the ceiling, trailing $S_{c}$ by less than $10^{-3}$ at
$T = 10^{4}$ and $1.6 \cdot 10^{-6}$ at $T = 10^{8}$, while its scaled residual oscillates with the
fractional rounding $\rho_{T} \in [0, 1]$ inside the asymptotic band $[-3.8583, -3.7578]$
(Figure~\ref{fig:fig4}(b)). Practically, at $T = 4000$, omitting the $K/(2Ac\kappa)$ correction
causes $S_{0}$ to overstate $S_{d}$ by $1.60\%$ at $\kappa = 0.1$, $17.05\%$ at $\kappa = 0.01$,
and $236.6\%$ at $\kappa = 0.001$, whereas $S_{c}$ remains within $0.03$ percentage points
throughout. Full $77$-digit PARI/GP stopping-mass ladders (Table~\ref{tab:mass}), the $c\kappa >
I_{0}$ ceiling-violation counterexample, and independent Z3/cvc5 SMT checks are collected in
Appendix~\ref{app:checks}.

\section{The per-round floor: exact in the action, a trace in several dimensions}\label{sec:matrix}

Sections~\ref{sec:floor}--\ref{sec:varying} charge each round $K/\text{information}$. Here we remove
unbiasedness and delta-method linearisation on the one-step LQ plant, separate finite-sample
integrated Bayes bounds from shrinking-neighbourhood local-minimax limits, and extend
the floor to vector actions and vector effects.

\subsection{van Trees on the action}\label{sec:action}

When a scalar effect $b$ is estimated from $n$ observations whose identifying regressor has residual
variance $\Vid$ (Fisher information $n\Vid/\sigma^{2}$), the unbiased Cram\'er--Rao delta-method
approximation for control regret is $\CCR(b)\sigma^{2}/(n\Vid)$ per round, with
$\CCR(b) = (b^{2} + r)u^{*\prime}(b)^{2}$. That approximation relies on both unbiasedness and
linearising $u^{*}(b)$. Note that no \emph{pointwise} finite-$n$ lower bound can hold over all
estimators: the constant estimator $\hat{u} \equiv u^{*}(b_{0})$ has exact zero risk at $b = b_{0}$.
The van Trees inequality therefore gives a finite-$n$ \emph{integrated} (Bayes) lower bound and, on
shrinking neighbourhoods, a \emph{local asymptotic minimax} lower bound.

\begin{proposition}[Scalar per-round action and regret floors]\label{prop:action}
  For $J(u, b) = (x + bu)^{2} + r\,u^{2}$ ($r > 0$), the excess cost satisfies the global identity
  $J(u, b) - J(u^{*}(b), b) = (b^{2} + r)(u - u^{*}(b))^{2}$ for every $u \in \R$, with
  $u^{*}(b) = -bx/(b^{2} + r)$ and $\CCR(b) = (b^{2} + r)u^{*\prime}(b)^{2} =
  x^{2}(r - b^{2})^{2}/(r + b^{2})^{3}$.
  \begin{enumerate}
    \item[(a)] \emph{Finite-sample integrated bounds.} For any smooth prior $\lambda$ of finite
      Fisher information $I(\lambda)$ vanishing at the boundary of its support and any estimator
      $\hat{u}$ built from $n$ observations that satisfy the regularity conditions of Lemma~\ref{lem:vantrees}, with Fisher information $nI_{\mathrm{data}} =
      n\Vid/\sigma^{2}$,
      \begin{align*}
        \E_{\lambda, b}\bigl[(\hat{u} - u^{*}(b))^{2}\bigr] &\;\ge\;
        \frac{(\E_{\lambda}[u^{*\prime}(b)])^{2}}{n\Vid/\sigma^{2} + I(\lambda)}, \\
        \E_{\lambda, b}\bigl[J(\hat{u}, b) - J(u^{*}(b), b)\bigr] &\;\ge\;
        \frac{a_{\min}(\lambda)\,(\E_{\lambda}[u^{*\prime}(b)])^{2}}{n\Vid/\sigma^{2} + I(\lambda)},
      \end{align*}
      where $a_{\min}(\lambda) = \inf_{b \in \mathrm{supp}(\lambda)} (b^{2} + r) \ge r$. For any
      fixed prior, the finite-$n$ shortfall of the unweighted bound relative to
      $(\E_{\lambda}u^{*\prime})^{2}\sigma^{2}/(n\Vid)$ is $O(1/n^{2})$ in level ($O(1/n)$ after
      scaling by $n$).
    \item[(b)] \emph{Local asymptotic minimax floor.} Taking the rescaled smooth prior family
      $\lambda_{n}(b) = h_{n}^{-1}\lambda_{0}((b - b_{0})/h_{n})$ for a fixed smooth density
      $\lambda_{0}$ supported on $[-1, 1]$ vanishing at the endpoints with finite Fisher
      information $I(\lambda_{0}) < \infty$, and letting $h_{n} \to 0$ with $\sqrt{n}\,h_{n} \to
      \infty$ (so $I(\lambda_{n}) = h_{n}^{-2}I(\lambda_{0}) = o(n)$, $a_{\min}(\lambda_{n}) \to
      b_{0}^{2} + r$, and $\E_{\lambda_{n}}[u^{*\prime}] \to u^{*\prime}(b_{0})$),
      \[
        \liminf_{n\to\infty}\; n \inf_{\hat{u}} \sup_{|b - b_{0}| \le h_{n}}
        \E_{b}\bigl[J(\hat{u}, b) - J(u^{*}(b), b)\bigr]
        \;\ge\; \frac{\CCR(b_{0})\,\sigma^{2}}{\Vid} .
      \]
  \end{enumerate}
\end{proposition}

\begin{proof}
  Expanding $J(u, b) = (b^{2} + r)u^{2} + 2bxu + x^{2}$ and completing the square in $u$ shows that
  $u^{*}(b) = -bx/(b^{2} + r)$ uniquely minimises $J(\cdot, b)$ with global quadratic excess
  $J(u, b) - J(u^{*}(b), b) = (b^{2} + r)(u - u^{*}(b))^{2}$. Differentiating gives
  $u^{*\prime}(b) = x(b^{2} - r)/(b^{2} + r)^{2}$, so
  $\CCR(b) = (b^{2} + r)u^{*\prime}(b)^{2} = x^{2}(r - b^{2})^{2}/(r + b^{2})^{3}$.

  (a) Under a smooth prior $\lambda$ vanishing at the endpoints of its support, the scalar van Trees
  inequality \citep{vantrees1968,gill1995} applied to the functional $u^{*}(b)$ with data Fisher
  information $n\Vid/\sigma^{2}$ gives the action-error lower bound
  $\E_{\lambda, b}[(\hat{u} - u^{*}(b))^{2}] \ge (\E_{\lambda}[u^{*\prime}(b)])^{2} / (n\Vid/\sigma^{2} + I(\lambda))$.
  Bounding $b^{2} + r \ge a_{\min}(\lambda)$ uniformly on $\mathrm{supp}(\lambda)$ yields the
  integrated regret bound. For any fixed $\lambda$,
  \[
    \frac{1}{n\Vid/\sigma^{2}} - \frac{1}{n\Vid/\sigma^{2} + I(\lambda)}
    = \frac{I(\lambda)}{(n\Vid/\sigma^{2})(n\Vid/\sigma^{2} + I(\lambda))}
    = O(1/n^{2}),
  \]
  so the finite-$n$ shortfall is $O(1/n^{2})$ in level and $O(1/n)$ after multiplying by $n$.

  (b) For the rescaled prior $\lambda_{n}(b) = h_{n}^{-1}\lambda_{0}((b - b_{0})/h_{n})$ supported
  on $[b_{0} - h_{n}, b_{0} + h_{n}]$, a change of variables gives $I(\lambda_{n}) = h_{n}^{-2}I(\lambda_{0})$.
  Because $h_{n} \to 0$ and $\sqrt{n}\,h_{n} \to \infty$, we have $I(\lambda_{n})/n =
  I(\lambda_{0})/(\sqrt{n}\,h_{n})^{2} \to 0$, $a_{\min}(\lambda_{n}) \to b_{0}^{2} + r$, and
  $\E_{\lambda_{n}}[u^{*\prime}(b)] \to u^{*\prime}(b_{0})$ by continuity of $u^{*\prime}$.
  Bounding the supremum over $|b - b_{0}| \le h_{n}$ below by the $\lambda_{n}$-expectation in~(a),
  multiplying by $n$, and taking $\liminf_{n\to\infty}$ yields
  $(b_{0}^{2} + r)u^{*\prime}(b_{0})^{2}\sigma^{2}/\Vid = \CCR(b_{0})\sigma^{2}/\Vid$.
\end{proof}

\paragraph{Why unbiased Cram\'er--Rao fails: Hodges superefficiency and the zero-sensitivity point.}
Consider the scalar testbench $x = 1$, $r = 0.5$, $\sigma = 0.5$, $\Vid = 2$, $n = 4000$
(data Fisher information $n\Vid/\sigma^{2} = 32\,000$), prior $b \sim N(1, 0.25^{2})$
($I(\lambda) = 16$), and a Hodges-type estimator that snaps $\hat{b}$ to $b_{0} = 1$ whenever
$|\hat{b} - 1| \le n^{-1/4}$. At $b = b_{0}$, the probability that $\hat{b}$ escapes the snap zone
is $2\Phi(-n^{-1/4}\sqrt{32\,000}) \approx 4.8 \cdot 10^{-112}$, so the finite-sample pointwise
risk at $b_{0}$ is strictly positive yet vanishingly small (every simulated draw snaps to $b_{0}$,
and the asymptotic pointwise risk tends to $0$), beating any unbiased Cram\'er--Rao benchmark at
$b_{0}$. Under the integrated Bayes action-error bound of Proposition~\ref{prop:action}(a),
however, exact quadrature gives $145.42\times$ the floor for Hodges against $2.7555\times$ for the
efficient plug-in $u^{*}(\hat{b})$ (matching the benchmark's single-seed Monte Carlo $144.7\times$
and $2.73\times$). Why is the plug-in $2.7555\times$ above the \emph{unweighted} floor? Because
$12.07\%$ of the $N(1, 0.25^{2})$ prior mass crosses the zero-sensitivity point $b = \sqrt{r} =
\sqrt{0.5} \approx 0.7071$ where $u^{*\prime}(b)$ changes sign; cancellation in
$(\E_{\lambda}[u^{*\prime}])^{2}$ produces a Jensen ratio
$\E_{\lambda}[(u^{*\prime})^{2}]/(\E_{\lambda}[u^{*\prime}])^{2} = 2.7533$, accounting for virtually
the entire $2.7555\times$ gap (a weighted Gill--Levit floor directly on regret binds tightly near
$1.00$). What survives under \emph{every} inequality is the zero-sensitivity point $b^{2} = r$,
where $u^{*\prime}(b) = 0$ and the leading $1/n$ floor vanishes. This is the phenomenon seen at the
lower edge of Table~\ref{tab:etc}(a) at $T = 10^{3}$.

\subsection{The matrix floor is a trace}

We now move from a scalar action to a $q$-dimensional control vector $u \in \R^{q}$ acting on an
$m$-dimensional state $x \in \R^{m}$ through an unknown effect matrix $B \in \R^{m \times q}$
(stacked into a parameter vector $\theta = \operatorname{vec}(B) \in \R^{d}$, $d = mq$). With
state-weight matrix $Q \succeq 0$, action-penalty matrix $R \succ 0$, and quadratic cost
$J(u, B) = (x + Bu)^{\top}Q(x + Bu) + u^{\top}Ru$, the excess-cost identity extends to every
dimension:
\[
  J(u, B) - J(\Psi(\theta), B) = \bigl(u - \Psi(\theta)\bigr)^{\top} W_{u}(\theta)\,
  \bigl(u - \Psi(\theta)\bigr), \qquad W_{u}(\theta) = B^{\top}QB + R \succ 0,
\]
where $\Psi(\theta) = -W_{u}(\theta)^{-1}B^{\top}Qx$ is the oracle action and $\Psi'(\theta) \in
\R^{q \times d}$ is its Jacobian. Because $e^{\top}W_{u}e = \tr(W_{u}\,ee^{\top})$ and
$X \mapsto \tr(W_{-}X)$ is monotone in the positive semidefinite order for $W_{-} \succeq 0$, the
multivariate van Trees inequality in matrix form \citep[Theorem~12]{gassiat2024} translates directly
into a scalar regret floor; the same matrix inequality follows from \citet[Theorem~1]{gill1995}
applied to $a^{\top}\Psi$ with a constant weight, for every $a \in \R^{q}$.

\begin{theorem}[Multivariate per-round regret floor]\label{thm:trace}
  Let $\Sigma = \E_{\lambda,\theta}[(\hat{u} - \Psi(\theta))(\hat{u} - \Psi(\theta))^{\top}]$ be
  the integrated second-moment error matrix of any estimator $\hat{u}$, $\bar{D} =
  \E_{\lambda}[\Psi'(\theta)]$, and $G = \E_{\lambda}[I_{n}(\theta)] + I(\lambda) \succ 0$.
  \begin{enumerate}
    \item[(a)] \emph{Finite-sample integrated floor.} Under the regularity conditions of the multivariate van Trees inequality (assumptions (I)--(V) of~\cite[Theorem~1]{gill1995}), with $I_{n}(\theta)$ the Fisher information matrix of the data, $\Sigma \succeq \bar{D}G^{-1}\bar{D}^{\top}$, and hence for
      every constant matrix $W_{-} \succeq 0$ satisfying $W_{u}(\theta) \succeq W_{-}$ on
      $\mathrm{supp}(\lambda)$,
      \[
        \E_{\lambda, \theta}\bigl[J(\hat{u}, \theta) - J(\Psi(\theta), \theta)\bigr]
        \;\ge\; \tr\!\bigl(W_{-}\,\bar{D}G^{-1}\bar{D}^{\top}\bigr).
      \]
    \item[(b)] \emph{Local asymptotic minimax floor.} For $I_{n}(\theta) = nI_{\mathrm{data}}$ with
      $I_{\mathrm{data}} \succ 0$ and rescaled smooth priors
      $\lambda_{n}(\theta) = h_{n}^{-d}\lambda_{0}((\theta - \theta_{0})/h_{n})$ (where $\lambda_{0}$
      is a fixed smooth density supported on the unit ball of $\R^{d}$ vanishing on the boundary
      with finite Fisher information $I(\lambda_{0})$, so $I(\lambda_{n}) = h_{n}^{-2}I(\lambda_{0})
      = o(n)$ whenever $h_{n} \to 0$ and $\sqrt{n}\,h_{n} \to \infty$),
      \[
        \liminf_{n\to\infty}\; n \inf_{\hat{u}} \sup_{\|\theta - \theta_{0}\| \le h_{n}}
        \E_{\theta}\bigl[J(\hat{u}, \theta) - J(\Psi(\theta), \theta)\bigr]
        \;\ge\; \tr\!\bigl(W_{u}(\theta_{0})\,\Psi'(\theta_{0})\,I_{\mathrm{data}}^{-1}\,
        \Psi'(\theta_{0})^{\top}\bigr).
      \]
  \end{enumerate}
  In one dimension this reduces to Proposition~\ref{prop:action}; on decoupled channels it is the sum
  of the scalar constants divided by each channel's information.
\end{theorem}

\begin{proof}
  (a) For every $\theta \in \mathrm{supp}(\lambda)$ we have $W_{u}(\theta) \succeq W_{-} \succeq 0$,
  so the quadratic excess-cost identity gives
  \[
    \E_{\lambda,\theta}\bigl[J(\hat{u}, \theta) - J(\Psi(\theta), \theta)\bigr]
    \;\ge\; \E_{\lambda,\theta}\bigl[(\hat{u} - \Psi(\theta))^{\top}W_{-}(\hat{u} - \Psi(\theta))\bigr]
    = \tr(W_{-}\Sigma).
  \]
  By the multivariate van Trees inequality in matrix form \citep[Theorem~12]{gassiat2024}
  (equivalently, \citealp[Theorem~1]{gill1995} applied to $a^{\top}\Psi$ with a constant weight, for
  every $a$), $\Delta := \Sigma - \bar{D}G^{-1}\bar{D}^{\top} \succeq 0$.
  Since $W_{-} \succeq 0$ has a symmetric positive semidefinite square root $W_{-}^{1/2}$,
  $\tr(W_{-}\Delta) = \tr(W_{-}^{1/2}\Delta W_{-}^{1/2}) \ge 0$, establishing
  $\tr(W_{-}\Sigma) \ge \tr(W_{-}\bar{D}G^{-1}\bar{D}^{\top})$.

  (b) Under the rescaled prior $\lambda_{n}(\theta) = h_{n}^{-d}\lambda_{0}((\theta - \theta_{0})/h_{n})$
  supported on $\|\theta - \theta_{0}\| \le h_{n}$, a change of variables yields
  $I(\lambda_{n}) = h_{n}^{-2}I(\lambda_{0})$, so
  $n^{-1}G_{n} = I_{\mathrm{data}} + (\sqrt{n}\,h_{n})^{-2}I(\lambda_{0}) \to I_{\mathrm{data}} \succ 0$
  as $\sqrt{n}\,h_{n} \to \infty$. Because $W_{u}(\theta) = B^{\top}QB + R \succ 0$ is continuous at
  $\theta_{0}$, setting
  $\epsilon_{n} := \sup_{\|\theta - \theta_{0}\| \le h_{n}} \|W_{u}(\theta) - W_{u}(\theta_{0})\|_{\mathrm{op}} / \lambda_{\min}(W_{u}(\theta_{0})) \to 0$
  gives $W_{u}(\theta) \succeq W_{-,n} := (1 - \epsilon_{n})_{+}W_{u}(\theta_{0}) \succeq 0$ on
  $\mathrm{supp}(\lambda_{n})$, with $W_{-,n} \to W_{u}(\theta_{0})$. Likewise
  $\bar{D}_{n} = \E_{\lambda_{n}}[\Psi'(\theta)] \to \Psi'(\theta_{0})$ by continuity of $\Psi'$.
  Bounding the supremum over $\|\theta - \theta_{0}\| \le h_{n}$ below by the $\lambda_{n}$-Bayes
  risk in~(a), multiplying by $n$, and letting $n \to \infty$ gives
  $\tr\bigl(W_{u}(\theta_{0})\Psi'(\theta_{0})I_{\mathrm{data}}^{-1}\Psi'(\theta_{0})^{\top}\bigr)$.
  In one dimension ($q = d = 1$) the matrices reduce to scalars and recover
  Proposition~\ref{prop:action}; when $W_{u}$, $\Psi'$, and $G$ are block-diagonal across decoupled
  channels, the trace separates into the sum of channel-wise scalar floors.
\end{proof}

\subsection{Confounding is priced by alignment}

Whereas the scalar floor is a \emph{product} of curvature and inverse information, the matrix floor
$\tr(W_{u}\Psi'G^{-1}\Psi'^{\top}) = \tr(WG^{-1})$ interleaves the action curvature $W_{u}$, the
policy sensitivity Jacobian $\Psi'$, and the total Fisher information matrix $G$ through the
parameter-space decision weight $W = \Psi'^{\top}W_{u}\Psi'$. Intuitively, $W$ measures which
directions of parameter error actually change the control cost, so confounding is \emph{dangerous}
when it removes information along large eigendirections of $W$, and \emph{neutral} (in first order)
when it removes information along directions that do not move the optimal action. Expanding over the eigenpairs $(q_{i}, \lambda_{i})$
of $G \succ 0$ gives
\[
  \tr(WG^{-1}) = \sum_{i=1}^{d}\frac{(\Psi'q_{i})^{\top}W_{u}(\Psi'q_{i})}{\lambda_{i}} .
\]
Suppose confounding reduces by a factor $k > 1$ the information about a single linear functional
$w^{\top}\theta$ ($w \neq 0$): the rank-one information loss
$G \mapsto G - (1 - 1/k)ww^{\top}/(w^{\top}G^{-1}w)$ multiplies the Cram\'er--Rao variance
$w^{\top}G^{-1}w$ by $k$. Assuming $\tr(WG^{-1}) > 0$ (equivalently $\Psi' \neq 0$; when $\Psi' = 0$, the floor vanishes
identically and the relative ratio is undefined), Sherman--Morrison gives the exact floor
multiplier
\begin{equation}\label{eq:alignment}
  \mathrm{factor}(w; k)
  = 1 + (k - 1)\,\frac{w^{\top}G^{-1}WG^{-1}w}{(w^{\top}G^{-1}w)\,\tr(WG^{-1})}
  \;\in\; [1, k],
\end{equation}
because the fraction is a Rayleigh quotient of the positive semidefinite matrix
$G^{-1/2}WG^{-1/2}$ divided by its trace. Since $W_{u} \succ 0$, $\mathrm{factor}(w; k) = 1$ if and
only if $\Psi'G^{-1}w = 0$.

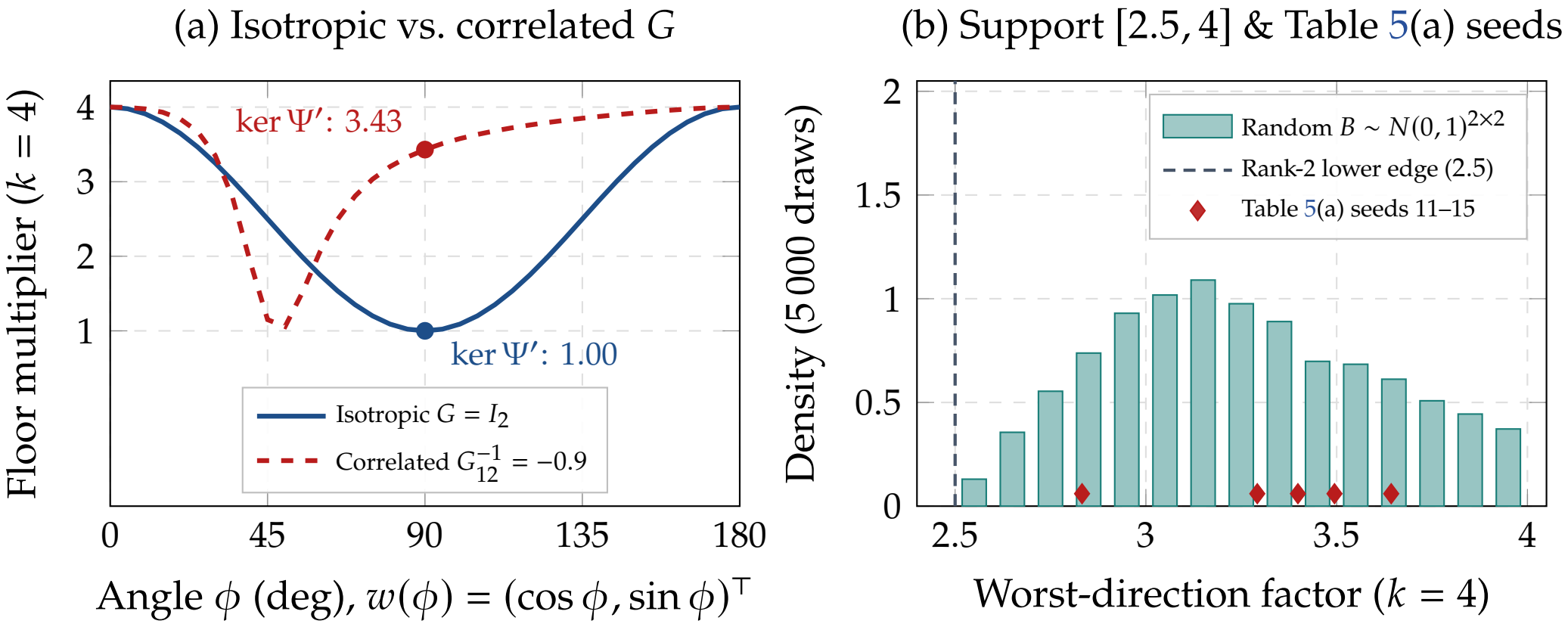
\begin{figure}[H]
  \centering
  \begin{tikzpicture}
    \begin{axis}[
      name=ax5,
      width=0.45\textwidth,
      height=5.3cm,
      xlabel={Angle $\phi$ (deg), $w(\phi) = (\cos\phi, \sin\phi)^{\top}$},
      ylabel={Floor multiplier ($k = 4$)},
      xmin=0, xmax=180,
      ymin=-1.35, ymax=4.35,
      ytick={1,2,3,4},
      xtick={0,45,90,135,180},
      grid=major,
      grid style={dashed, gray!25},
      tick label style={font=\footnotesize},
      label style={font=\small},
      title={\small (a) Isotropic vs.\ correlated $G$},
      title style={font=\small, yshift=-2pt},
      legend style={font=\tiny, at={(0.5,0.03)}, anchor=south, fill=white, fill opacity=0.92, text opacity=1, draw=gray!50, cells={anchor=west}},
    ]
      \addplot[plotnavy, very thick] coordinates {
        (0,4.0000) (5,3.9772) (10,3.9095) (15,3.7990) (20,3.6491) (25,3.4642) (30,3.2500)
        (35,3.0130) (40,2.7605) (45,2.5000) (50,2.2395) (55,1.9870) (60,1.7500) (65,1.5358)
        (70,1.3509) (75,1.2010) (80,1.0905) (85,1.0228) (90,1.0000) (95,1.0228) (100,1.0905)
        (105,1.2010) (110,1.3509) (115,1.5358) (120,1.7500) (125,1.9870) (130,2.2395)
        (135,2.5000) (140,2.7605) (145,3.0130) (150,3.2500) (155,3.4642) (160,3.6491)
        (165,3.7990) (170,3.9095) (175,3.9772) (180,4.0000)
      };
      \addlegendentry{Isotropic $G = I_{2}$}
      \addplot[plotcrimson, very thick, dashed] coordinates {
        (0,4.0000) (5,3.9949) (10,3.9752) (15,3.9306) (20,3.8418) (25,3.6722) (30,3.3540)
        (35,2.7845) (40,1.9282) (45,1.1500) (50,1.0574) (55,1.5208) (60,2.0619) (65,2.4924)
        (70,2.8059) (75,3.0331) (80,3.2013) (85,3.3295) (90,3.4300) (95,3.5108) (100,3.5773)
        (105,3.6332) (110,3.6811) (115,3.7229) (120,3.7598) (125,3.7928) (130,3.8227)
        (135,3.8500) (140,3.8751) (145,3.8984) (150,3.9199) (155,3.9397) (160,3.9578)
        (165,3.9737) (170,3.9869) (175,3.9963) (180,4.0000)
      };
      \addlegendentry{Correlated $G^{-1}_{12} = -0.9$}
      \addplot[only marks, mark=*, mark size=2pt, plotnavy, forget plot] coordinates {(90,1.0000)};
      \addplot[only marks, mark=*, mark size=2pt, plotcrimson, forget plot] coordinates {(90,3.4300)};
      \node[font=\scriptsize, anchor=west, plotnavy] at (axis cs:93,0.70) {$\ker\Psi'$: $1.00$};
      \node[font=\scriptsize, anchor=south east, plotcrimson] at (axis cs:88,3.46) {$\ker\Psi'$: $3.43$};
    \end{axis}

    \begin{axis}[
      at={(ax5.south east)},
      xshift=1.55cm,
      width=0.45\textwidth,
      height=5.3cm,
      xlabel={Worst-direction factor ($k = 4$)},
      ylabel={Density ($5\,000$ draws)},
      xmin=2.4, xmax=4.05,
      ymin=0, ymax=2.05,
      grid=major,
      grid style={dashed, gray!25},
      tick label style={font=\footnotesize},
      label style={font=\small},
      title={\small (b) Support $[2.5, 4]$ \& Table~\ref{tab:matrix}(a) seeds},
      title style={font=\small, yshift=-2pt},
      legend style={font=\tiny, at={(0.97,0.97)}, anchor=north east, fill=white, fill opacity=0.92, text opacity=1, draw=gray!50, cells={anchor=west}},
    ]
      \addplot[ybar, area legend, bar width=6pt, fill=plotteal!45, draw=plotteal] coordinates {
        (2.55,0.130) (2.65,0.356) (2.75,0.554) (2.85,0.738) (2.95,0.930)
        (3.05,1.018) (3.15,1.090) (3.25,0.976) (3.35,0.890) (3.45,0.698)
        (3.55,0.684) (3.65,0.612) (3.75,0.508) (3.85,0.444) (3.95,0.372)
      };
      \addlegendentry{Random $B \sim N(0,1)^{2\times 2}$}
      \addplot[plotslate, densely dashed, thick] coordinates {(2.5,0) (2.5,2.05)};
      \addlegendentry{Rank-2 lower edge ($2.5$)}
      \addplot[only marks, mark=diamond*, mark size=2.4pt, plotcrimson] coordinates {
        (2.8327,0.06) (3.2920,0.06) (3.3985,0.06) (3.4944,0.06) (3.6430,0.06)
      };
      \addlegendentry{Table~\ref{tab:matrix}(a) seeds 11--15}
    \end{axis}
  \end{tikzpicture}
  \caption{(a) Floor multiplier~\eqref{eq:alignment} for a fourfold rank-one information loss along
    $w(\phi)$ with $\Psi' = (1, 0)$: under isotropic $G$, $\ker\Psi'$ ($\phi = 90^{\circ}$) pays
    factor $1$, whereas under correlated $G$ it jumps to $3.43$. (b) Empirical distribution of the
    worst-direction alignment factor over $5\,000$ random $2 \times 2$ plants (strictly inside the
    rank-2 theoretical bracket $[2.5, 4]$), with the five Table~\ref{tab:matrix}(a) seeds marked.}
  \label{fig:fig5}
\end{figure}

When $G$ is \emph{isotropic} ($G \propto I_{d}$), $G^{-1}w \propto w$ and~\eqref{eq:alignment}
simplifies to
\[
  \mathrm{factor}(w; k) = 1 + (k - 1)\,\frac{\alpha_{w}}{\sum_{i=1}^{d} \alpha_{i}},
  \qquad \alpha_{w} = (\Psi'w)^{\top}W_{u}(\Psi'w) \quad (\|w\| = 1),
\]
so the overall information scale cancels while the action curvature $W_{u}$ remains in the alignment
weights $\alpha_{i}$, and the multiplier equals $1$ if and only if $w \in \ker\Psi'$. Both
qualifiers, \emph{isotropic $G$} and \emph{PSD rank-one information loss}, are needed (Figure~\ref{fig:fig5}(a)):
\begin{itemize}
  \item From a \emph{correlated} $G$ with $G^{-1} = \bigl(\begin{smallmatrix}1 & -0.9\\ -0.9 & 1\end{smallmatrix}\bigr)$
    and $\Psi' = (1, 0)$, a fourfold rank-one loss along $e_{2} \in \ker\Psi'$ raises the floor by
    $3.43\times$ (since $\Psi'G^{-1}e_{2} = -0.9 \neq 0$).
  \item \emph{Coordinate-wise regressor attenuation} can exceed $k$ because it is not a PSD
    rank-one information loss: halving one regressor via $G \mapsto DGD$ with
    $D = \operatorname{diag}(1/2, 1)$ at the same correlated $G$ multiplies that coordinate's
    marginal variance by $4$, yet $G - DGD$ is indefinite ($\det(G - DGD) < 0$, so
    $G - DGD \not\succeq 0$ in the Loewner order), and with $\Psi' = (1, 1)$ it raises the floor
    by $7\times$.
\end{itemize}

\begin{table}[H]
  \centering
  \small
  \caption{Multivariate per-round floor and alignment factor across three explicitly separated
    testbenches (all with $Q = I_{2}$, $R = 0.5I_{2}$, $x = (1, 0.8)^{\top}$, $\sigma = 0.5$,
    $n = 4000$). \emph{Panel (a)}: random $2 \times 2$ effect matrices $B \sim N(0, 1)^{2 \times 2}$
    (seeds $11$--$15$), fourfold rank-one loss ($k = 4$) from isotropic $G = 25I_{4}$; because
    $\mathrm{rank}(W) \le 2$, the worst-direction factor necessarily lies in $[2.5, 4]$.
    \emph{Panel (b)}: deterministic $B = \operatorname{diag}(1, \sqrt{0.5})$, showing exact zero
    weight at the knife edge versus $2/27$ on the live
    channel. \emph{Panel (c)}: deterministic decoupled plant $B = \operatorname{diag}(1, 0.4)$ with
    independent priors $N(b_{i}, 0.25^{2})$, comparing unweighted Euclidean action MSE against the
    sum of scalar Bayes action-error floors (exact quadrature vs.\ five-seed Monte Carlo ranges).}
  \label{tab:matrix}
  \footnotesize
  \setlength{\tabcolsep}{4pt}
  \begin{tabular}{@{}>{\raggedright\arraybackslash}p{6.5cm}>{\raggedright\arraybackslash}p{5.8cm}>{\raggedright\arraybackslash}p{2.7cm}@{}}
    \toprule
    Quantity & Value (exact / range) & Variation \\
    \midrule
    \multicolumn{3}{@{}l}{\emph{(a) Rank-one confounding ($k = 4$, isotropic $G = 25I_{4}$, five random $2 \times 2$ plants $B$)}} \\
    Factor, worst direction (top eigendirection of $W$) & $2.833$--$3.643$ \ ($[2.5, 4]$ theory) & Drawn plant $B$ \\
    Factor, direction in $\ker\Psi'$ & $1$ & Invariant \\
    \addlinespace[4pt]
    \multicolumn{3}{@{}l}{\emph{(b) Zero-sensitivity channel (deterministic $B = \operatorname{diag}(1, \sqrt{0.5})$)}} \\
    Decision weight $\CCR(b)$, knife-edge vs.\ live channel & $0$ vs.\ $2/27$ ($0.0741$) & Deterministic \\
    \addlinespace[4pt]
    \multicolumn{3}{@{}l}{\emph{(c) Estimator comparison (deterministic $B = \operatorname{diag}(1, 0.4)$, unweighted action MSE / Bayes floor)}} \\
    Efficient plug-in / sum of Bayes action floors & $1.6803$ exact \ ($1.670$--$1.686$ MC) & MC noise only \\
    Hodges ($|\hat{b}_{i} - b_{i}| \le n^{-1/4}$), pointwise at centre & $> 0$ ($0$ observed; $p_{\mathrm{esc}} \approx 5.8 \cdot 10^{-57}$ per channel) & Deterministic \\
    Hodges, integrated Bayes / sum of Bayes floors & $31.932$ exact \ ($31.35$--$32.06$ MC) & MC noise only \\
    \bottomrule
  \end{tabular}
\end{table}

Table~\ref{tab:matrix} keeps the three computations separate. In Panel (a), for a
$2 \times 2$ plant ($q = 2$ actions, $d = 4$ parameters), $\mathrm{rank}(W) \le q = 2$, so the
largest eigenvalue of $W$ is at least half its trace; hence from isotropic $G$ at $k = 4$, the
worst-direction factor necessarily sits in $[1 + 3/2, 4] = [2.5, 4]$ (Figure~\ref{fig:fig5}(b),
confirming $2.833$--$3.643$ across seeds $11$--$15$, a $22\%$ span relative to the maximum), whereas
every direction in $\ker\Psi'$ gives $1$ identically. A scalar plant ($q = d = 1$) has only one
direction and always sits at the aligned upper corner $k$, hiding alignment completely. Likewise, the
zero-sensitivity knife edge of \S\ref{sec:action} becomes a single entry of a vector: the full
matrix floor vanishes only when $\Psi' = 0$ outright, that is, when all $q \cdot d$ entries of the
$q \times d$ Jacobian $\Psi'$ vanish, whereas a
single channel at $b^{2} = r$ simply receives zero weight (Panel (b)). In Panel (c), exact quadrature
gives $1.6803\times$ (plug-in) and $31.932\times$ (Hodges) for unweighted Euclidean action MSE over
the sum of scalar Bayes action-error floors on $B = \operatorname{diag}(1, 0.4)$, removing the seed
noise of the Monte Carlo cross-check ($1.670$--$1.686$ and $31.35$--$32.06$).

\paragraph{Read in reverse, this is an exploration statement.} Formula~\eqref{eq:alignment} holds
for any $k > 0$: information \emph{added} along any $w$ with $\Psi'G^{-1}w = 0$ (from isotropic $G$,
along $\ker\Psi'$) buys zero regret reduction. In several dimensions, the scalar scheduling problem
of \S\S\ref{sec:floor}--\ref{sec:varying} becomes a decision-weighted experimental design problem:
which directions to probe, weighted by $(\Psi'v)^{\top}W_{u}(\Psi'v)$. That problem remains open.

\section{Stress tests and transfer to a heat-pump emulator}\label{sec:real}

Theorem~\ref{thm:greedy} and Proposition~\ref{prop:bayesopt} are theorems about an idealised static
model. Before testing on a coupled physical emulator where multiple departures act at once, we
isolate individual model violations in a controlled Monte Carlo stress test (\S\ref{sec:misspec})
to empirically characterise where front-loading survives and where tapering overtakes it, and then report our
pre-registered live BOPTEST heat-pump test (\S\ref{sec:boptest}).

\subsection{Controlled misspecification: where front-loading survives and where it flips}\label{sec:misspec}

\paragraph{Experimental design.} We take the scalar benchmark plant of \S\ref{sec:setup} ($A = 3/2$,
$g = 2/9$, $K = 2/27$, $\sigma = 0.7$, $\eta = 0.6$, $c = 60/49$, $I_{0} = 1$) at horizon $T = 200$
under a constant actuator cap $\kappa = 0.03$, where the exact greedy-fill optimum has budget
$M^{*} = 1.6099$ and block length $n^{*} = 54$ rounds. In each of $N = 10\,000$ paired common-random-number (CRN) replications
(\texttt{anc/misspec\_check.py}, seed \texttt{20261122}), the true initial parameter is drawn
independently from the baseline Gaussian prior $\theta \sim N(\theta_{0}, I_{0}^{-1}) = N(1, 1)$
(held fixed across all $T$ rounds except under parameter drift~(v), where $\theta_{t}$ evolves from
that draw) and shared identically between both arms. We compare the greedy-fill \emph{block}
against the clipped equal-energy $1/\sqrt{t}$ \emph{taper}, both feasible in $[0, \kappa]$ with
identical total energy $M^{*}$, probes $e_{t} = s_{t}\sqrt{v_{t}}$ of deterministic magnitude
$\sqrt{v_{t}}$ with shared independent Rademacher signs $s_{t} \stackrel{\mathrm{i.i.d.}}{\sim}
\mathrm{Unif}\{-1, +1\}$, and the online recursive updates specified below. The primary metric is
$D = R_{\mathrm{taper}} - R_{\mathrm{block}}$, so $D > 0$ favours front-loading and $D < 0$
favours tapering. On the well-specified baseline, exact theory gives $F(\text{block}) = 8.2837$,
$F(\text{taper}) = 9.4162$, and $D_{\mathrm{th}} = +1.1325$; simulation yields
$R_{\mathrm{block}} = 8.2501$, $R_{\mathrm{taper}} = 9.3741$, and
$D = +1.1240 \pm 0.0748$ ($95\%$ CI; block wins in $64.6\%$ of pairs).

We introduce seven controlled departures from Proposition~\ref{prop:bayesopt}:
(i)~stationary AR(1) outcome noise $\varepsilon_{t} = \phi\varepsilon_{t-1} + \sigma\sqrt{1-\phi^{2}}\,z_{t}$
($\phi = 0.85$);
(ii)~an estimate-dependent cap $\kappa_{t} = \kappa/(1 + 4(\hat{\theta}_{t-1} - 1)^{2})$ with
per-replication spend matched exactly as in BOPTEST (taper runs first, block receives the taper's
realised spend);
(iii)~the nonlinear one-step LQ plant $u^{*}(\theta) = -\theta/(\theta^{2} + 0.5)$ with
state-dependent curvature $A(\theta) = \theta^{2} + 0.5$;
(iv)~linear state carryover $x_{t} = \rho x_{t-1} + (u_{t} - u^{*}(\theta))$ with $\rho = 0.5$ and
loss $Ax_{t}^{2}$;
(v)~parameter random-walk drift $\theta_{t} = \theta_{t-1} + \sigma_{\omega}\omega_{t}$
($\omega_{t} \stackrel{\mathrm{i.i.d.}}{\sim} N(0, 1)$, sweeping $\sigma_{\omega} \in [0, 0.12]$);
(vi)~early-block excess observation noise multiplying $\varepsilon_{t}$ by $m_{\mathrm{early}} \in
[1, 3]$ during rounds $t \le n^{*} = 54$ (a proxy for exogenous transient noise concentrated inside
the probing window); and (vii)~online estimated confounder nuisance replacing oracle residualisation
with the partially linear model $Y_{t} = \theta\sqrt{\eta}\,e_{t} + \gamma^{\top}X_{t} +
\varepsilon_{t}$, where covariates $X_{t} \stackrel{\mathrm{i.i.d.}}{\sim} N(0, I_{d_{X}})$ are
drawn independently of the probes $e_{t}$ (testing online estimation of an unknown additive nuisance
function rather than endogenous treatment selection), and an online ridge estimator
$\hat{\gamma}_{t-1}$ ($\lambda = 1$, updated via Sherman--Morrison) partials out
$\hat{\gamma}_{t-1}^{\top}X_{t}$ before each $\hat{\theta}_{t}$ update across
$(d_{X}, \|\gamma\|) \in \{(2, 0.5), (6, 1.5), (10, 2.5), (15, 4.0)\}$ (seed \texttt{20261123}).

\begin{table}[H]
  \centering
  \footnotesize
  \setlength{\tabcolsep}{4.5pt}
  \caption{Controlled misspecification suite on the benchmark plant ($T = 200$, $\kappa = 0.03$,
    $M^{*} = 1.6099$, $n^{*} = 54$, $N = 10\,000$ paired CRN replications, seeds \texttt{20261122} and \texttt{20261123};
    \texttt{anc/misspec\_check.py}). $D = R_{\mathrm{taper}} - R_{\mathrm{block}}$ with $95\%$
    normal CI half-width ($D > 0$: block wins; $D < 0$: taper wins). Exact theory baseline:
    $F(\text{block}) = 8.2837$, $F(\text{taper}) = 9.4162$, $D_{\mathrm{th}} = +1.1325$.}
  \label{tab:misspec}
  \begin{tabular}{lrrrcl}
    \toprule
    Scenario & $R_{\mathrm{block}}$ & $R_{\mathrm{taper}}$ & $D$ ($\pm 95\%$ CI) & Block wins & Verdict \\
    \midrule
    Baseline (well-specified) & $8.2501$ & $9.3741$ & $+1.1240 \pm 0.0748$ & $64.6\%$ & Block wins \\
    AR(1) noise ($\phi = 0.85$) & $8.2090$ & $9.3401$ & $+1.1311 \pm 0.0768$ & $65.9\%$ & Survives \\
    Estimate-dependent cap (matched spend) & $8.9322$ & $9.5904$ & $+0.6581 \pm 0.0477$ & $60.5\%$ & Survives \\
    Nonlinear 1D LQ plant & $31.7183$ & $37.1655$ & $+5.4472 \pm 0.7145$ & $60.0\%$ & Survives \\
    Linear state carryover ($\rho = 0.5$) & $26.1530$ & $30.6466$ & $+4.4936 \pm 0.2975$ & $64.5\%$ & Survives \\
    Online ridge nuisance ($d_{X} = 6, \|\gamma\| = 1.5$) & $11.4847$ & $13.0847$ & $+1.6000 \pm 0.1020$ & $65.1\%$ & Survives \\
    Online ridge nuisance ($d_{X} = 15, \|\gamma\| = 4.0$) & $35.6315$ & $40.5400$ & $+4.9085 \pm 0.2673$ & $64.7\%$ & Survives \\
    \addlinespace[3pt]
    Parameter drift ($\sigma_{\omega} = 0.06$) & $12.1882$ & $12.5874$ & $+0.3992 \pm 0.1004$ & $56.5\%$ & Narrowing \\
    Parameter drift ($\sigma_{\omega} = 0.08$) & $15.3068$ & $15.1532$ & $-0.1536 \pm 0.1203$ & $52.8\%$ & Flips to taper \\
    Parameter drift ($\sigma_{\omega} = 0.12$) & $24.2528$ & $22.5269$ & $-1.7258 \pm 0.1755$ & $46.8\%$ & Taper wins \\
    \addlinespace[3pt]
    Early excess noise ($m_{\mathrm{early}} = 1.50$) & $12.3310$ & $12.5506$ & $+0.2196 \pm 0.1046$ & $54.6\%$ & Narrowing \\
    Early excess noise ($m_{\mathrm{early}} = 1.75$) & $14.9790$ & $14.6093$ & $-0.3696 \pm 0.1248$ & $50.4\%$ & Flips to taper \\
    Early excess noise ($m_{\mathrm{early}} = 2.50$) & $25.3527$ & $22.6675$ & $-2.6852 \pm 0.2065$ & $42.2\%$ & Taper wins \\
    \bottomrule
  \end{tabular}
\end{table}

\paragraph{Estimator update rules.} In scenarios (i)--(vi), both arms deliberately run the
\emph{misspecified static conjugate RLS update} calibrated to the baseline model:
\[
  I_{t} = I_{t-1} + c v_{t}, \qquad
  \mathrm{num}_{t} = \mathrm{num}_{t-1} + \frac{\sqrt{\eta}}{\sigma^{2}}\,e_{t}y_{t}, \qquad
  \hat{\theta}_{t} = \frac{\mathrm{num}_{t}}{I_{t}},
\]
initialised at $I_{0} = 1$, $\mathrm{num}_{0} = I_{0}\theta_{0}$ ($\theta_{0} = 1$). The controller
is thus unaware of AR(1) correlation, state carryover, parameter drift, or early-block excess noise;
only in scenario~(iii) does it use the known nonlinear action map $u^{*}(\hat{\theta}_{t-1}) =
-\hat{\theta}_{t-1}/(\hat{\theta}_{t-1}^{2} + 0.5)$ while keeping the same static update for
$\hat{\theta}_{t}$. In scenario~(vii), the controller observes $X_{t}$ (without knowing $\gamma$),
maintains an online ridge estimate $\hat{\gamma}_{t-1} = P_{t-1}r_{t-1}$ ($\lambda = 1$,
$P_{0} = I_{d_{X}}$, $r_{0} = 0$), feeds the pre-round partialled-out outcome $\tilde{y}_{t} =
y_{t} - \hat{\gamma}_{t-1}^{\top}X_{t}$ into the same static RLS update for $\hat{\theta}_{t}$, and
then updates $P_{t} = P_{t-1} - P_{t-1}X_{t}X_{t}^{\top}P_{t-1}/(1 + X_{t}^{\top}P_{t-1}X_{t})$ and
$r_{t} = r_{t-1} + X_{t}(y_{t} - \hat{\theta}_{t}\sqrt{\eta}\,e_{t})$.

\begin{figure}[H]
  \centering
  \begin{tikzpicture}
    \begin{axis}[
      name=axm1,
      width=0.45\textwidth,
      height=5.2cm,
      xlabel={Parameter drift s.d.\ $\sigma_{\omega}$ per round},
      ylabel={Mean $D = R_{\mathrm{taper}} - R_{\mathrm{block}}$},
      xmin=-0.005, xmax=0.125,
      ymin=-2.15, ymax=1.55,
      xtick={0,0.03,0.06,0.09,0.12},
      xticklabels={$0$,$0.03$,$0.06$,$0.09$,$0.12$},
      scaled x ticks=false,
      grid=major,
      grid style={dashed, gray!25},
      tick label style={font=\footnotesize},
      label style={font=\small},
      title={\small (a) Parameter random-walk drift},
      title style={font=\small, yshift=-2pt},
      legend style={font=\tiny, at={(0.03,0.04)}, anchor=south west, fill=white, fill opacity=0.92, text opacity=1, draw=gray!50, cells={anchor=west}},
    ]
      \addplot[plotslate, dashed, thick, domain=-0.005:0.125, forget plot] {0};
      \addplot[plotnavy, very thick, mark=*, mark size=1.8pt,
        error bars/.cd, y dir=both, y explicit, error bar style={thick}] coordinates {
        (0.00, 1.1240) +- (0,0.0748)
        (0.02, 1.0380) +- (0,0.0773)
        (0.04, 0.7964) +- (0,0.0859)
        (0.06, 0.3992) +- (0,0.1004)
        (0.07, 0.1422) +- (0,0.1097)
        (0.08,-0.1536) +- (0,0.1203)
        (0.10,-0.8619) +- (0,0.1454)
        (0.12,-1.7258) +- (0,0.1755)
      };
      \addlegendentry{Paired $D$ ($\pm 95\%$ CI)}
      \addplot[plotcrimson, dotted, thick, forget plot] coordinates {(0.075,-2.15) (0.075,1.55)};
      \node[font=\scriptsize, anchor=south west, plotteal] at (axis cs:0.002,0.12) {Block wins};
      \node[font=\scriptsize, anchor=north west, plotcrimson] at (axis cs:0.077,-0.12) {Taper wins};
    \end{axis}

    \begin{axis}[
      at={(axm1.south east)},
      xshift=1.60cm,
      width=0.45\textwidth,
      height=5.2cm,
      xlabel={Early-block noise multiplier $m_{\mathrm{early}}$ ($t \le 54$)},
      ylabel={Mean $D = R_{\mathrm{taper}} - R_{\mathrm{block}}$},
      xmin=0.92, xmax=3.08,
      ymin=-5.3, ymax=2.25,
      grid=major,
      grid style={dashed, gray!25},
      tick label style={font=\footnotesize},
      label style={font=\small},
      title={\small (b) Early-round excess observation noise},
      title style={font=\small, yshift=-2pt},
      legend style={font=\tiny, at={(0.03,0.04)}, anchor=south west, fill=white, fill opacity=0.92, text opacity=1, draw=gray!50, cells={anchor=west}},
    ]
      \addplot[plotslate, dashed, thick, domain=0.92:3.08, forget plot] {0};
      \addplot[plotteal, very thick, mark=square*, mark size=1.6pt,
        error bars/.cd, y dir=both, y explicit, error bar style={thick}] coordinates {
        (1.00, 1.1240) +- (0,0.0748)
        (1.25, 0.7175) +- (0,0.0880)
        (1.50, 0.2196) +- (0,0.1046)
        (1.75,-0.3696) +- (0,0.1248)
        (2.00,-1.0502) +- (0,0.1485)
        (2.50,-2.6852) +- (0,0.2065)
        (3.00,-4.6855) +- (0,0.2782)
      };
      \addlegendentry{Paired $D$ ($\pm 95\%$ CI)}
      \addplot[plotcrimson, dotted, thick, forget plot] coordinates {(1.60,-5.3) (1.60,2.25)};
      \node[font=\scriptsize, anchor=west, plotteal] at (axis cs:0.98,1.75) {Block wins};
      \node[font=\scriptsize, anchor=north east, plotcrimson] at (axis cs:3.00,-0.25) {Taper wins};
    \end{axis}
  \end{tikzpicture}
  \caption{Empirical crossover points under controlled misspecification for the tested configuration
    ($T = 200$, $\kappa = 0.03$, $I_{0} = 1$, $n^{*} = 54$, $N = 10\,000$ paired CRN replications;
    Table~\ref{tab:misspec}): front-loading beats equal-energy tapering ($D > 0$) below each
    crossover and reverses to tapering ($D < 0$) once (a)~parameter random-walk drift exceeds
    $\sigma_{\omega} \approx 0.075$ per round or (b)~early-block noise exceeds
    $m_{\mathrm{early}} \approx 1.60\times$ stationary noise. Crossover values are specific to
    $(T, \kappa, I_{0})$ rather than universal constants.}
  \label{fig:misspec}
\end{figure}
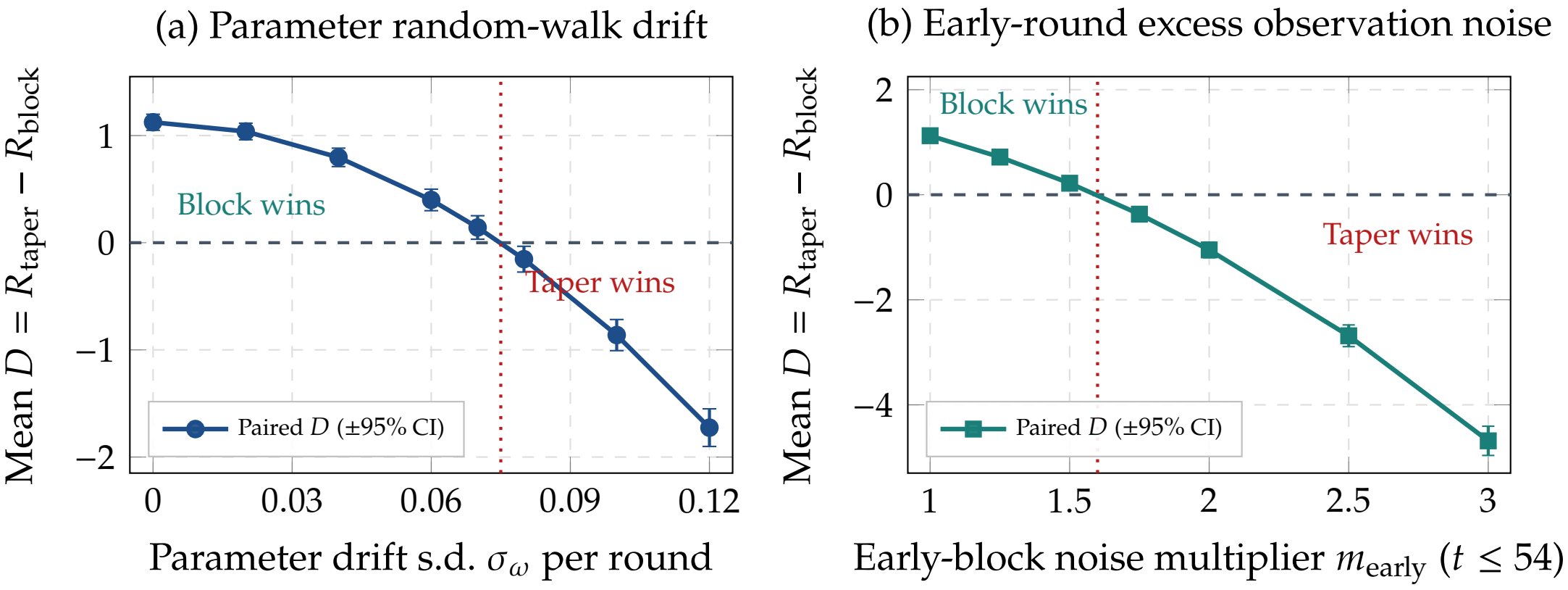

\paragraph{Findings: the domain of validity of front-loading.} Table~\ref{tab:misspec} and
Figure~\ref{fig:misspec} separate two sharp regimes:
\begin{itemize}
  \item \emph{Departures where front-loading survives robustly.} Strongly correlated AR(1) noise
    ($\phi = 0.85$) leaves the block advantage essentially untouched ($D = +1.1311 \pm 0.0768$),
    because independent fair signs $s_{t}$ automatically decorrelate the score sequence
    $e_{t}\varepsilon_{t}$ across rounds. Front-loading also retains a large, highly significant
    advantage under matched-spend estimate-dependent caps ($D = +0.6581 \pm 0.0477$), nonlinear LQ
    curvature ($D = +5.4472 \pm 0.7145$), and linear state carryover $\rho = 0.5$ ($D = +4.4936 \pm
    0.2975$). Replacing oracle partialling-out with online ridge nuisance estimation
    inflates both schedules' regret sharply (from $8.25$ to $35.63$ for block as $(d_{X}, \|\gamma\|)$
    grows from $(0, 0)$ to $(15, 4.0)$), yet \emph{widens} front-loading's advantage monotonically:
    $D = +1.1633 \pm 0.0800$ at $(2, 0.5)$, $+1.6000 \pm 0.1020$ at $(6, 1.5)$,
    $+2.6053 \pm 0.1468$ at $(10, 2.5)$, and $+4.9085 \pm 0.2673$ at $(15, 4.0)$ ($64.5\%$--$65.6\%$
    block win rate). Because faster early precision growth under front-loading dampens how strongly
    early nuisance-estimation residuals perturb $\hat{\theta}_{t}$ over subsequent rounds, within the tested linear Gaussian nuisance models, online confounder-estimation error does not
    by itself reverse the empirical front-loading advantage.
  \item \emph{Departures where the empirical ordering reverses.} Two structural violations
    invalidate the assumptions of Theorem~\ref{thm:greedy} and reverse the empirical ordering
    monotonically (at the tested configuration $T = 200$, $\kappa = 0.03$, $I_{0} = 1$):
    (a)~\emph{non-stationary parameter drift} ($\sigma_{\omega} \gtrsim 0.075$), where early
    information becomes stale while a taper keeps tracking $\theta_{t}$, and (b)~\emph{elevated
    early-round noise} ($m_{\mathrm{early}} \gtrsim 1.60$), where buying information early purchases
    fewer effective precision units per unit control cost than waiting until the noise subsides.
    The post-hoc live heat-pump diagnostics in \S\ref{sec:boptest} and Appendix~\ref{app:boptest}
    are consistent with both mechanisms, though they do not establish causation.
\end{itemize}

\begin{remark}[Analytical link via time-varying information rates $c_{t} = \eta_{t}/\sigma_{t}^{2}$]\label{rem:varying_c}
  The early-noise reversal in Figure~\ref{fig:misspec}(b) admits a direct analytical explanation.
  When the information rate $c_{t} = \eta_{t}/\sigma_{t}^{2}$ varies across rounds, the reduced
  objective generalises to $F(v) = A\sum_{t=1}^{T} v_{t} + K\sum_{t=1}^{T}(I_{0} + \sum_{s < t}
  c_{s}v_{s})^{-1}$, with partial derivative $\partial F/\partial v_{s} = A - Kc_{s}\sum_{t=s+1}^{T}
  (I_{0} + \sum_{j < t} c_{j}v_{j})^{-2}$. If $c_{1} \ge c_{2} \ge \dots \ge c_{T} \ge 0$,
  summation by parts gives $\sum_{s=1}^{t-1} c_{s}v_{s} = c_{t-1}S_{t-1} + \sum_{k=1}^{t-2}
  (c_{k} - c_{k+1})S_{k}$, so greedy-fill prefix dominance ($S_{k}^{*} \ge S_{k}$ for all $k$)
  maximises every weighted information prefix simultaneously and preserves front-loading optimality
  at every fixed budget $M$. Conversely, when $c_{t}$ increases over time (as under early excess
  noise $m_{\mathrm{early}} > 1$), early probes benefit more future rounds but buy less precision
  per unit energy than later probes, creating the qualitative trade-off observed above. Note that this functional models a
  correctly specified time-varying information channel, whereas the early-noise experiment in
  Table~\ref{tab:misspec} and Figure~\ref{fig:misspec}(b) intentionally runs misspecified static
  RLS (unaware of the changing noise variance); Remark~\ref{rem:varying_c} thus isolates the underlying
  information-timing mechanism rather than giving an exact formula for the misspecified estimator.
  A full theory of time-varying $c_{t}$ is left to future work.
\end{remark}

\paragraph{Horizon robustness ($T \in \{100, 200, 500\}$).} Repeating the paired $N = 10\,000$
experiment across horizons $T = 100$ ($M^{*} = 0.8700$, $n^{*} = 29$), $T = 200$ ($1.6099$, $54$),
and $T = 500$ ($3.1695$, $106$) at $\kappa = 0.03$ (\texttt{anc/misspec\_check.py}, independent seed $\texttt{20261124} + T$ per
horizon, so the $T = 200$ values differ from Table~\ref{tab:misspec} by Monte Carlo error only)
confirms the expected scaling. Under the well-specified baseline, simulated $D$ tracks exact theory closely at
every horizon: $+0.5320 \pm 0.0449$ vs.\ $D_{\mathrm{th}} = +0.5465$ ($T = 100$),
$+1.0708 \pm 0.0720$ vs.\ $+1.1325$ ($T = 200$), and $+2.7388 \pm 0.1420$ vs.\ $+2.6087$
($T = 500$). At fixed drift $\sigma_{\omega} = 0.08$, cumulative staleness grows with horizon,
flipping the sign from block advantage at $T = 100$ ($D = +0.3443 \pm 0.0558$) through the boundary
at $T = 200$ ($-0.1693 \pm 0.1185$) to decisive taper dominance at $T = 500$
($-9.5392 \pm 0.5098$). Conversely, exogenous early-block noise $m_{\mathrm{early}} = 2.0$ favours
tapering at all three horizons ($-1.0488 \pm 0.0891$, $-1.1545 \pm 0.1471$, and
$-0.4250 \pm 0.2936$).

\subsection{Summary of a pre-registered heat-pump emulator test}\label{sec:boptest}

To test how these static-model predictions behave on a real bounded actuator ($u \in [0, 1]$) in a
coupled nonlinear dynamical plant, we ran a pre-registered $168$-pair comparison of equal-energy
front-loaded block versus $1/\sqrt{t}$ taper schedules on the BOPTEST hydronic heat-pump emulator
\citep{blum2021} across seven overlapping $24$-day heating-season weather windows (protocol
SSH-signed in \texttt{causaldyn-bench} commit \texttt{15d1d59}, scored results in \texttt{ac2705d},
post-hoc diagnostics in \texttt{86b0a6e}). \emph{The primary test was statistically inconclusive}:
although both validity checks passed and probing substantially reduced regret relative to never
probing ($9.72$ and $9.41\ \mathrm{K}^{2}$ versus $16.38\ \mathrm{K}^{2}$), the mean paired contrast
$D = R_{\mathrm{taper}} - R_{\mathrm{block}} = -0.3084\ \mathrm{K}^{2}$ ($95\%$ window-stratified
bootstrap CI $[-1.4956, 0.8974]\ \mathrm{K}^{2}$; taper lower in $86/168$ pairs) spanned both zero
and the static model's $+0.5680\ \mathrm{K}^{2}$ prediction. This is consistent with the low power
that the pre-registered surrogate routine computed before any scored pair ran ($0.111$ at $168$
pairs; $80\%$ power would require $n_{80} \approx 2\,431$ pairs).

Post-hoc diagnostics exposed concrete controller--emulator departures consistent with the reversal
mechanisms isolated in \S\ref{sec:misspec}: at equal energy the block's final estimate was noisier
than nominal ($\mathrm{var}\,z = 1.683$ vs.\ $0.939$ for the taper), as early-round regression noise
would produce; the
certainty-equivalent regret landscape was asymmetric and minimised near $1.1\theta_{\mathrm{ref}}$
rather than $\theta_{\mathrm{ref}}$, probe cost and headroom caps depended on the running estimate,
and the contrast flipped sign between high-prior ($D = -1.93\ \mathrm{K}^{2}$) and low-prior
($D = +1.31\ \mathrm{K}^{2}$) starts. Rather than confirming the static optimum, this live test
motivates extending the theory to state-dependent noise and cost curvature. Appendix~\ref{app:boptest}
provides the complete pre-registered protocol, full metrics (Table~\ref{tab:real}), post-hoc
diagnostics (Figure~\ref{fig:fig6}), and experimental-design limitations.

\section{Scope}\label{sec:scope}

\subsection{Statistical experiment and causal identification}\label{scope:info}

As separated in \S\ref{sec:setup} (Assumption~A2), Theorem~\ref{thm:floor} requires only Level~A
(regular expected Fisher-information rate $cv_{t}$ with $\theta$-independent conditional laws for
all auxiliary covariates and observations), whereas exact attainment, posterior variance, and
Proposition~\ref{prop:bayesopt} use the Gaussian probe channel~\eqref{eq:channel} (Level~B). In the
partially linear structural model of \S\ref{sec:setup}, oracle residualisation with
$\theta$-independent covariate laws recovers Level~A (with $\eta = 1$ under independent
randomisation orthogonal to $X_{t}$, so $\eta < 1$ requires a separate attenuation mechanism).
Estimating unknown nuisance functions online introduces finite-sample bias and cross-round
dependence not analysed theoretically here; our lower bounds are therefore \emph{oracle-nuisance
information floors} and do not automatically transfer to arbitrary unknown-nuisance semiparametric
models without a separate experiment-dominance comparison. Throughout, the noise variance
$\sigma^{2}$ is treated as known; online estimation of unknown $\sigma^{2}$ is not analysed here.
When $\eta = 1$ (unattenuated randomisation), the contribution lies in the sharp double-limit floor
over all adaptive policies, the exact finite-$T$ thresholds $\Lambda_{0,T}$ and $\Lambda_{0,T,\tau}$, sharp
attainment for affine and $C^{1}$ actions, taper/dither pricing, and exact capped Bayes and
stopping results.

\subsection{Control dynamics and actuator constraints}

\begin{itemize}\setlength{\itemsep}{3pt}\setlength{\parskip}{0pt}
  \item \emph{Scalar repeated static decision vs.\ state-evolving dynamics.}
    Sections~\ref{sec:floor}--\ref{sec:varying} study one scalar effect in a repeated decision whose
    oracle action does not evolve with a state. When state dynamics make $u^{*}(\theta; x_{t})$
    time-varying, Theorem~\ref{thm:floor}'s identity must be conditioned on the state trajectory,
    which is not analysed here. The matrix results of \S\ref{sec:matrix} are one-step; multi-step
    dynamics turn $W_{u}$ into a Riccati curvature and $\Psi'$ into a policy Jacobian, and
    multivariate sequential exploration remains open. Every expectation here is taken in the
    quadratic model of A1, where the excess loss is $A(u - u^{*})^{2}$ for every action. In
    closed-loop LQ control this fails: a certainty-equivalent gain built from a Gaussian parameter
    estimate destabilises the plant with positive probability, and given stability the regret has a
    pole where the closed-loop spectral radius reaches one, so its expectation is infinite;
    statements about closed-loop LQ must use quantiles or a truncated mean instead.
  \item \emph{Probe-variance caps vs.\ physical hard action bounds.}
    Our capped optimality results (\S\S\ref{sec:cap}--\ref{sec:varying}) constrain the conditional
    probe variance $v_{t} = \mathrm{Var}(u_{t} \mid \F_{t-1}) \le \kappa_{t}$ under deterministic
    caps $\kappa_{t} \ge 0$, whereas physical hard action bounds $u_{\min} \le u_{t} \le u_{\max}$
    couple probe headroom to the state and estimate $\hat{\theta}_{t-1}$. Full policy-level
    optimality under hard action bounds is not proved here.
  \item \emph{Varying caps vs.\ constant-cap asymptotics.}
    Theorem~\ref{thm:varying} is an exact finite-$T$ characterisation for arbitrary caps
    $\kappa_{t} \ge 0$, including degenerate regimes such as $\kappa_{t} \equiv 0$ where
    $S^{*} = 0$ and $F^{*}_{T} = KT/I_{0} = \Theta(T)$. Asymptotic $\Theta(\sqrt{T})$ scaling with
    logarithmic and $O(1)$ remainders requires sufficient cumulative capacity (such as a uniform
    constant cap $\kappa > 0$ in Theorem~\ref{thm:cap}); no closed-form asymptotic expansion is
    claimed for arbitrary varying caps. Under a constant cap $\kappa > 0$, both $C_{\kappa}$
    (Theorem~\ref{thm:cap}) and the mass gap $K/(2Ac\kappa)$ (Theorem~\ref{thm:overstate}) are
    exact, while the discrete mass's $T^{-1/2}$ coefficient sweeps an asymptotic band driven by
    $\rho_{T}$.
  \item \emph{Attainment and dither tail rates.}
    Proposition~\ref{prop:etc} is an exact finite-$T$ identity in the affine model;
    Corollary~\ref{cor:nonlinear} proves sharp leading-constant attainment for every $C^{1}$ oracle
    action with continuous $A(\theta) > 0$ via projection onto $[\theta_{0} - h_{T}, \theta_{0} +
    h_{T}]$; and Table~\ref{tab:etc}(a) evaluates unprojected OLS by exact quadrature on the
    nonlinear LQ plant. The dither $T^{3/4}$ ($n = 1$) and $\sqrt{T}\ln T$ ($n = 2$) tail rates
    apply to a bounded nonlinear $u^{*}$ with non-zero sensitivity under unclipped least-squares
    plug-in, with explicit constants computed for the one-step LQ plant.
\end{itemize}

\subsection{Formal verification boundaries}\label{scope:rocq}

Table~\ref{tab:rocq} delineates which components are machine-checked in Rocq~9.3 and which enter as
analytic proofs or cited statistical inputs. Seven core Rocq files in
\texttt{causal-hybrid-control} (\texttt{v1.3.1}, folder \texttt{proofs/}: \texttt{greedy\_\allowbreak fill.v},
\texttt{minimax\_\allowbreak exploration.v}, \texttt{capped\_\allowbreak exploration.v},
\texttt{capped\_\allowbreak exploration\_\allowbreak schedule.v}, \texttt{van\_\allowbreak trees.v},
\texttt{action\_\allowbreak van\_\allowbreak trees.v} and
\texttt{multivariate\_\allowbreak van\_\allowbreak trees.v}) and an eighth ancillary file accompanying this
preprint (\texttt{anc/p3\_extensions.v}) compile over \texttt{Stdlib.Reals} only with zero
\texttt{Admitted} and zero custom axioms (audited via \texttt{Print Assumptions}); an additional
arbitrary-dimension matrix lift (\texttt{proofs/\allowbreak mathcomp/\allowbreak multivariate\_\allowbreak van\_\allowbreak trees\_\allowbreak lift.v}) depends
on MathComp. The independent Z3/cvc5 SMT verification certifies a single finite instance ($T = 3$);
all-horizon schedule dominance rests on Theorem~\ref{thm:greedy}'s Rocq proof, and varying-cap
optima rest on Theorem~\ref{thm:varying}(i)'s finite candidate check. In the released library
(\texttt{v1.3.1}), \texttt{capped\_exploration\_policy} enforces strictly positive budgets and caps
as an implementation precondition, whereas Theorem~\ref{thm:varying}(i) also covers the degenerate
$C_{T} = 0$ boundary mathematically.

\begin{table}[!ht]
  \centering
  \footnotesize
  \setlength{\tabcolsep}{4pt}
  \caption{Verification boundary: machine-checked Rocq~9.3 components vs.\ analytic proofs or cited inputs.}
  \label{tab:rocq}
  \begin{tabular}{@{}>{\raggedright\arraybackslash}p{3.2cm}>{\raggedright\arraybackslash}p{5.8cm}>{\raggedright\arraybackslash}p{5.8cm}@{}}
    \toprule
    Result & Machine-checked in Rocq~9.3 (zero \texttt{Admitted}) & Analytic proof or cited input \\
    \midrule
    Thm.~\ref{thm:floor} (local floor) & AM--GM bound, $\cc$ scaling and $\eta^{-1/2}$ monotonicity (\texttt{Stdlib.Reals}) & Van Trees inequality for the history law and trajectory additivity (Lemmas~\ref{lem:additivity}--\ref{lem:vantrees}, proved in Appendix~\ref{app:vantrees}; cf.\ \citealp{gill1995}, \citealp[App.~C]{ziemann2021}) \\
    Prop.~\ref{prop:finiteH}, Cor.~\ref{cor:capthreshold} (threshold) & Non-negativity for $\Lambda \le \Lambda_{0,T,\tau}$; shrunk MSE \& strict gain for $\Lambda > \Lambda_{0,T,\tau}$ (\texttt{anc/p3\_extensions.v}) & Two-point KL chain rule \& log--arithmetic inequality (self-contained proof in text) \\
    Cor.~\ref{cor:nonlinear} ($C^{1}$ attainment) & Projection onto an interval does not increase the distance to its points \& $T^{-1/2}$ upper-bound algebra (\texttt{anc/p3\_extensions.v}) & Mean-value theorem; the limit and the lower bound (proof in text) \\
    Props.~\ref{prop:dither}(c),~\ref{prop:bayes_vs_freq}(b) & Cubic AM--GM $T^{2/3}$ optimality; capped local-ETC $O_{\Lambda,\kappa}(1)$ algebra (\texttt{anc/p3\_extensions.v}) & Bounds and asymptotics of the posterior variance integral $V(M)$ (proof in text; $V$ cross-checked in Maxima) \& Student-$t$ tails \\
    Thm.~\ref{thm:greedy} (greedy fill, all $T$) & Prefix-sum dominance at every fixed total mass and every horizon, without convexity (16 lemmas, \texttt{Stdlib.Reals}) & Strict case with single strictly decreasing $\phi_{t}$; $T = 3$ non-convex grid \& Z3/cvc5 \\
    Thms.~\ref{thm:cap},~\ref{thm:overstate},~\ref{thm:trace}, \eqref{eq:alignment} & Zero-mass boundary $\rho_{T} \in [0, 1]$ \& the affine map from the fraction $q/d \in [0, 1]$ to the alignment factor in $[1, k]$ (\texttt{anc/p3\_extensions.v}); MathComp PSD trace lift & Digamma expansion (Thm.~\ref{thm:cap}); the bound $q \le d$ and general correlated-$G$ Sherman--Morrison (Maxima) \\
    \bottomrule
  \end{tabular}
\end{table}

\subsection{Empirical generalisation and testbench scope}\label{scope:plant}

Tables~\ref{tab:schedules}, \ref{tab:etc}, and~\ref{tab:cap}--\ref{tab:mass} (together with the
baseline of Table~\ref{tab:misspec}) share the single scalar benchmark plant of \S\ref{sec:setup}
($b_{0} = 1, r = 0.5, x = 1, \sigma = 0.7, \eta = 0.6, I_{0} = 1$). Section~\ref{sec:action} and
the three panels of Table~\ref{tab:matrix} use their own explicitly documented scalar and
$2 \times 2$ testbenches ($\sigma = 0.5, \eta = 1, n = 4000$, prior width $0.25$).
Section~\ref{sec:misspec} probes seven synthetic departures (including online linear ridge
confounder estimation) at $T = 200$, $\kappa = 0.03$, plus horizon robustness across
$T \in \{100, 200, 500\}$. Finally, the BOPTEST study (\S\ref{sec:boptest},
Appendix~\ref{app:boptest}) evaluates one emulator, one zone, one setpoint, and a
certainty-equivalent controller measured against the same controller told $\theta_{\mathrm{ref}}$,
across seven fixed $24$-day heating-season windows that overlap by $16$ days, so its bootstrap
uncertainty conditions on those fixed overlapping windows rather than independent winter seasons.
Its sample size ($168$ pairs) was constrained by single-worker compute rather than power
($n_{80} \approx 2\,431$), and post-hoc diagnostics were chosen after inspecting interim pairs.
These synthetic and emulator studies map specific departures and do not establish universal
robustness guarantees.

\section{Related work}\label{sec:related}

Table~\ref{tab:lit_compare} situates our results alongside the closest lines of work in online
control, dynamic pricing, and experiment-design surrogates.

\begin{table}[!ht]
  \centering
  \footnotesize
  \setlength{\tabcolsep}{4pt}
  \caption{Comparison with closely related work on uninformative policies, dynamic pricing, and experiment-design surrogates.}
  \label{tab:lit_compare}
  \begin{tabular}{@{}>{\raggedright\arraybackslash}p{2.8cm}>{\raggedright\arraybackslash}p{2.9cm}>{\raggedright\arraybackslash}p{3.2cm}>{\raggedright\arraybackslash}p{2.1cm}>{\raggedright\arraybackslash}p{3.4cm}@{}}
    \toprule
    Work & Setting & Regret / design guarantee & Sharp leading constant? & Caps, causal efficiency, \& shape \\
    \midrule
    \citet{simchowitz2020} & Online LQR (state-evolving) & $\widetilde{\Theta}(\sqrt{T})$ regret & No (up to logs) & Uncapped; Gaussian exploration \\
    \citet{ziemann2021,ziemann2025} & Adaptive LQR / LQG & Local-minimax $\Omega(\sqrt{T})$ via van Trees & Lower bound only & Uncapped; system-theoretic factors \\
    \citet{broder2012,keskin2014} & Dynamic pricing & $\Theta(\sqrt{T})$ \citep{broder2012}; $\Omega(\sqrt{T})$ via van Trees and $O(\sqrt{T}\log T)$ \citep{keskin2014} & Rate only & Uncapped; MLE-based \citep{broder2012}, iterated least squares \citep{keskin2014} \\
    \citet{colin2023,wang2024} & Experiment-design surrogates & Immediate-or-lazy surrogate optimum & Surrogate only (efficient est.) & Uncapped (pulse amplitude flagged by \citet{colin2023}, \S7) \\
    \textbf{This paper} & Scalar repeated decision (oracle-residualised) & Sharp minimax floor, ETC attainment, exact finite-$T$ Bayes & \textbf{Yes} ($\cc$); exact $\Lambda_{0,T}$; design ratios ($\sqrt{2}$, dither) & Variance caps ($\ln T$), Rocq greedy fill, alignment in $[1, k]$ \\
    \bottomrule
  \end{tabular}
\end{table}

\paragraph{Uninformative optimal policies and $\sqrt{T}$ regret.} \citet{simchowitz2020} prove that
optimal online LQR regret scales as $\sqrt{T}$ up to logarithmic factors and is attained by
certainty-equivalent control with injected exploratory noise. \citet{mania2019} bound the excess
cost of certainty-equivalent LQR by a constant times the squared parameter error.
\citet{cassel2020} show that, with an unknown input matrix, logarithmic regret requires a
non-degenerate optimal policy and that $\sqrt{T}$ regret is unavoidable without it.
\citet{ziemann2021} isolate uninformative optimal policies in adaptive LQR and derive local-minimax
$\sqrt{T}$ lower bounds on $T^{-1/4}$ neighbourhoods via van Trees, extended to LQG systems with
system-theoretic constants in \citet{ziemann2025}; for a memoryless plant,
\citet{ziemann2021memoryless} derive a $\sqrt{T}$ bound from rank-deficient Fisher information via
Cram\'er--Rao. \citet{lee2023} bound offline LQR excess cost under energy-bounded exploration via van
Trees, while \citet{wagenmaker2021} and \citet{bombois2006} weight identification experiments by the
control task they serve; these are the closest relatives of our decision-weighted alignment
price. \citet{liu2026} characterises three local-minimax regimes in structured adaptive LQR on
$T^{-1/4}$ neighbourhoods via van Trees (bounded regret when the gain derivative vanishes,
$\Theta(\log T)$ under controller identifiability, and $\Theta(\sqrt{T})$ otherwise), without
matching leading upper and lower constants. In dynamic pricing, \citet{broder2012} establish
$\Omega(\sqrt{T})$ worst-case regret (and $\Theta(\log T)$ under a well-separated condition);
\citet{keskin2014} bound the revenue loss of every policy below by $c\sqrt{T}$ through the van Trees
inequality and the Fisher information of the price history (their Theorem~1), and show that
variants of greedy iterated least squares attain $C\sqrt{T}\log T$ (their Theorem~2); neither
constant is sharp.
\citet{denboer2014} maintain identifiability with a shrinking taboo interval. \citet{wangjanson2021} obtain the exact
asymptotic constant of a specific decaying-noise adaptive LQR algorithm rather than a lower bound
over all policies. On the causal side, \citet{ai2025} study dynamic pricing under confounded demand;
\citet{nambiar2019} add random shocks to greedy prices and use them as instruments when a
misspecified model makes the price endogenous, the mechanism of this paper's probe, with regret
$O((1 + m)\sqrt{T})$ in $m$ features and no constant; and \citet{hammar2026} expand safe regions from observational causal priors via intervention.

\paragraph{Finite-horizon exploration as experiment design.} \citet{colin2023} formulate finite-horizon
regret in adaptive minimum-variance and LQ control through an experiment-design surrogate
$\sum_{t}\tr(WI_{t}^{-1}) + \tr(Z^{-1}L_{w,t})$ in the tradition of \citet{bombois2006}, relax
$L_{w,t}$ to a free positive semidefinite matrix, and prove that the optimum excites at the first
instant (``immediate'') or never (``lazy''). In the appendix of their arXiv version, when baseline
information is absent and $Z = I$, the scalar uninformative optimum coincides with $M^{*} =
\sqrt{KT/(Ac)}$ and $\cc\sqrt{T}$; in their numerical LQ example (\S6.2), a single pulse is applied
on the first step of a three-step open-loop phase, and \S7 explicitly flags the excessive pulse
amplitude. \citet{wang2024} apply a second-order delta-method surrogate to a static scalar nonlinear
problem assuming an unbiased efficient estimator; multiplied by $A$, their upper bound on the approximate regret (eq.~(15) of the arXiv version)
matches~\eqref{eq:reduced} when information is linear in probe variance and zero without probing.
In their Table~I simulation ($T = 50$, $\theta_{0} = -0.4$, with each design's parameters tuned
separately), an immediate binary probe outperforms a Gaussian probe ($7.070$ versus $9.408$),
leaving the mechanism open; Proposition~\ref{prop:dither} isolates the exact equal-budget mechanism
(random realised probe energy) in the affine model, while noting that their quadratic-in-input
plant differs in key respects (planned action informative, initial information present).
\citet{colin2025} design excitation spectra interval by interval via semidefinite programming for
adaptive LQR, show that only the first interval is excited, and note in the conclusion of their
extended version that power constraints alter the applicability of their main theorems.

Relative to these works, the present paper (i) proves that the surrogate's optimum $\cc\sqrt{T}$ is a double-limit local-minimax floor, sharp under the Gaussian channel, over \emph{all} adaptive policies without assuming an
efficient estimator (and establishes the exact finite-$T$ if-and-only-if exploration threshold $\Lambda_{0,T}$);
(ii) proves exact attainment in the affine model by fixed-magnitude ETC and derives the exact asymptotic $\sqrt{2}$ Bayes taper penalty and $(n - 1)/(n - 2)$ equal-budget dither penalty (plus the Student-$t_{n}$ rate loss at $n \le 2$ on the one-step LQ plant); (iii) elevates~\eqref{eq:reduced} under per-round caps to
the \emph{exact} finite-$T$ Bayes regret over all adaptive policies in the affine Gaussian model,
machine-checks greedy fill without convexity, and derives the $(K/(2c\kappa))\ln T + O(1)$ cap price and discrete stopping-mass gap $K/(2Ac\kappa)$; and (iv) interprets the multivariate
weighted trace $\tr(WG^{-1})$ as an alignment-priced floor for every estimator, closed-form under
rank-one confounding.

\paragraph{Explore-then-commit, lower-bound machinery, design, and identification.}
\citet{garivier2016} prove that explore-then-commit is suboptimal by a factor of~$2$ in two-armed
Gaussian bandits: a fully sequential strategy keeps revising its choice from the rewards of the arm
it exploits. Here, exploitation carries no identifying information, and the local constant is uniform on the neighbourhood, leaving nothing for adaptive stopping to buy in the leading constant. Our lower-bound tools rest on \citet{vantrees1968}, the multivariate
Bayesian Cram\'er--Rao inequality of \citet{gill1995}, its quadratic-mean-differentiable formulation
in \citet{gassiat2024}, and the local asymptotic minimax and Hodges superefficiency framework of
\citet{hajek1972} and \citet{vandervaart1998}. Deterministic designs outperforming random ones of the
same second moment follow from Jensen's inequality in optimal experimental design
\citep{pukelsheim2006,chaloner1995}; our contribution is quantifying the exact finite-round constant
and one-round rate collapse under least-squares plug-in. Finally, the partialling-out motivation for
uninformative planned actions draws on \citet{robinson1988} and double machine learning
\citep{chernozhukov2018}.

\section{Conclusion}\label{sec:conclusion}

When the planned action carries no identifying information about a scalar causal effect under an
oracle-residualised channel, exploration has a double-limit local-minimax constant, sharp under the Gaussian channel,
$\cc = 2A|du^{*}/d\theta|\,\sigma/\sqrt{\eta}$ on $\Lambda T^{-1/4}$ neighbourhoods ($T \to \infty$ before
$\Lambda \to \infty$), together with an exact finite-horizon phase transition in the affine Gaussian model
($I_{0} = 0$) at $\Lambda_{0,T} = (A/(Kc))^{1/4}(T/(T - 1))^{1/4}$ ($T \ge 2$), extending under arbitrary
probe-variance caps opening at round $\tau$ to $\Lambda_{0,T,\tau} = \Lambda_{0}(T/(T - \tau))^{1/4}$ independently
of the cap magnitude $\kappa_{\tau} > 0$: never probing is exact finite-$T$ minimax if and only if
$\Lambda \le \Lambda_{0,T,\tau}$. One-round fixed-magnitude explore-then-commit attains the sharp leading
constant $\cc$ in the affine model and, with projection, for every $C^{1}$ nonlinear oracle action.
Each canonical departure analysed here carries an explicit price: a $1/\sqrt{t}$ taper costs
$\sqrt{2}$ asymptotically, equal-budget Gaussian dither pays $(n - 1)/(n - 2)$ over $n > 2$ rounds
(or $\sqrt{n/(n - 2)}$ when re-optimised)
and loses the $\sqrt{T}$ rate at $n = 1$ (trapped at $\Theta(T^{2/3})$ even under exact Gaussian
Bayes estimation), and a constant probe-variance cap $\kappa$ adds $(K/(2c\kappa))\ln T + O(1)$ to fixed-prior Bayes regret (versus $O_{\Lambda,\kappa}(1)$ for capped local-frequentist ETC) while leaving front-loading
at the cap exact finite-$T$ Bayes optimal (and, in the reduced objective, optimal for every non-increasing estimation term,
without convexity); exact optimality under physical hard action bounds $u_{\min} \le u_{t} \le
u_{\max}$ is not proved here. Under varying probe-variance caps, the interior stopping condition contains no cap level, while under a constant
cap the classical formula overstates the exact stopping mass by $K/(2Ac\kappa) + O(T^{-1/2})$. In
several dimensions, rank-one confounding multiplies the per-round regret floor by an alignment factor in $[1, k]$, not by a variance ratio alone; attainment and the sequential problem remain open. Controlled misspecification experiments empirically characterise where front-loading survives
(correlated noise, estimate-dependent caps, nonlinear curvature, state carryover, and the tested
online linear ridge nuisance models) and where the empirical ordering reverses (parameter drift and
early-round excess noise), aligning with post-hoc diagnostics from the inconclusive live BOPTEST
heat-pump test (Appendix~\ref{app:boptest}). Three natural directions remain open: (i)~decision-weighted
sequential exploration in multiple dimensions, (ii)~semiparametric adaptive control with online
estimation of unknown nuisance functions, and (iii)~extending the trade-off to dynamical state-evolving
systems (MPC and multi-step LQR) where probing also shifts future states.

\section*{Reproducibility}

All code and formal artefacts are publicly available under the Apache-2.0 licence:
\begin{itemize}
  \item \emph{Core library and formal proofs} (\texttt{causal-hybrid-control}, release
    \texttt{v1.3.1} for all tables in this paper, \citealp{chc131}; version DOI
    \texttt{10.5281/zenodo.24363013}, concept DOI \texttt{10.5281/zenodo.21737789}):\\
    GitHub \url{https://github.com/causaldyn/causal-hybrid-control};\\
    PyPI \url{https://pypi.org/project/causal-hybrid-control/}.
  \item \emph{Benchmark suite} (\texttt{causaldyn-bench}, commit \texttt{6997ff2}):\\
    GitHub \url{https://github.com/causaldyn/causaldyn-bench}.
  \item \emph{Downstream applied engine} (\texttt{mixdyn}, built on \texttt{causal-hybrid-control}
    for media-mix modelling and decision-weighted experiment pricing):\\
    GitHub \url{https://github.com/causaldyn/mixdyn};\\
    PyPI \url{https://pypi.org/project/mixdyn/}.
\end{itemize}
Model tables (Tables~\ref{tab:schedules}, \ref{tab:matrix}, and~\ref{tab:cap}--\ref{tab:mass},
corresponding to benchmark Tables~1--5, plus benchmark Table~6's $200\,000$-replication Monte Carlo
cross-check of Table~\ref{tab:etc} at seed \texttt{20260926}), live BOPTEST results
(Table~\ref{tab:real}), and ancillary verification artefacts are regenerated directly by the
following commands:
\begin{itemize}
  \item \emph{Benchmark tables} (\texttt{causaldyn-bench}, shorthand \texttt{just paper-3}):\\
    {\footnotesize\texttt{uv run python -u -m causaldyn\_bench.paper\_three -{}-seeds 11 12 13 14 15 \textbackslash}}\\
    {\footnotesize\texttt{\quad -{}-out results/paper3}}
  \item \emph{Live BOPTEST test and post-hoc diagnostics} (\texttt{causaldyn-bench}, double precision;
    SSH-signed pre-registration commit \texttt{15d1d59}, scored results \texttt{ac2705d}, post-hoc
    \texttt{86b0a6e}; \texttt{just} targets \texttt{paper-3-live}, \texttt{paper-3-live-posthoc}):\\
    {\footnotesize\texttt{JAX\_ENABLE\_X64=1 uv run python -u -m causaldyn\_bench.boptest\_capped \textbackslash}}\\
    {\footnotesize\texttt{\quad -{}-url http://127.0.0.1:8000 -{}-out results/boptest\_capped}}\\
    {\footnotesize\texttt{JAX\_ENABLE\_X64=1 uv run python -u \textbackslash}}\\
    {\footnotesize\texttt{\quad -m causaldyn\_bench.boptest\_capped\_posthoc -{}-url http://127.0.0.1:8000}}
  \item \emph{Ancillary numerical, symbolic, and formal checks} (run from \texttt{anc/}; full list in \texttt{anc/README.txt}):\\
    {\footnotesize\texttt{python3 misspec\_check.py}} (base seeds \texttt{20261122}--\texttt{20261124}, the last offset by $T$ in the horizon sweep:
    Proposition~\ref{prop:dither}(c)'s $V(M)$ and $T^{2/3}$ ladder, Corollary~\ref{cor:nonlinear}'s
    projected vs.\ unprojected ETC grid, Corollary~\ref{cor:capthreshold}'s capped threshold sweep,
    Table~\ref{tab:misspec}, Figure~\ref{fig:misspec}, online ridge nuisance, and horizon
    robustness);\\
    {\footnotesize\texttt{rocq compile -noglob p3\_extensions.v}};\\
    {\footnotesize\texttt{gp -q -f}} on {\footnotesize\texttt{run\_checks.gp}}, {\footnotesize\texttt{run\_new.gp}}, {\footnotesize\texttt{run\_varying.gp}}, {\footnotesize\texttt{run\_brute.gp}}, {\footnotesize\texttt{table2\_exact.gp}};\\
    {\footnotesize\texttt{maxima -{}-very-quiet -Q -b}} on {\footnotesize\texttt{proof\_checks.mac}} and {\footnotesize\texttt{table2\_cross.mac}}.
\end{itemize}
Exact quadrature values for \S\ref{sec:action} and Table~\ref{tab:matrix}(c), the finite-radius
bounds of Proposition~\ref{prop:finiteH} and Corollary~\ref{cor:capthreshold}, and the Cauchy
$n = 1$ constant were cross-verified in Python/SciPy and Maxima. Symbolic identities are checked in Maxima (all residuals
strictly $0$), high-precision ladders run in PARI/GP at $77$ digits, the $T = 3$ instance is decided
by both Z3 and cvc5, and the non-convex $T = 3$ grid runs in \texttt{greedy\_fill\_grid}. The seven core Rocq files in \texttt{causal-hybrid-control} and the eighth ancillary Rocq file
\texttt{anc/p3\_extensions.v} compile without errors under Rocq~9.3 using only \texttt{Stdlib.Reals} (zero
\texttt{Admitted}, no custom axioms, verified by \texttt{Print Assumptions}), and the
arbitrary-dimension matrix lift compiles with MathComp. Ancillary Rocq, PARI/GP, Maxima, and Python
verification artefacts accompany this preprint with an indexed \texttt{README.txt}. No reported number is a wall-clock timing.

\paragraph{Generative AI use.} Generative AI tools were used for research ideation, derivations and
proofs, code and experiments, writing and editing, and literature search. The author assumes
responsibility for all content.

\bibliographystyle{plainnat}
\bibliography{refs}

\clearpage
\appendix

\section{Proofs}\label{app:proofs}

This appendix proves Lemmas~\ref{lem:additivity} and~\ref{lem:vantrees}, which
Theorem~\ref{thm:floor} uses, and Theorems~\ref{thm:greedy}, \ref{thm:varying}, \ref{thm:overstate}
and~\ref{thm:cap}, in that order: the proof of Theorem~\ref{thm:cap} uses
Theorem~\ref{thm:overstate}(b), which uses only Theorem~\ref{thm:varying}(i).
Appendix~\ref{app:vmap} records which steps are also machine-checked in Rocq or checked
symbolically in Maxima, and Appendix~\ref{app:checks} holds the numerical checks.

\subsection{The van Trees inequality for an adaptive history}\label{app:vantrees}

\begin{proof}[Proof of Lemma~\ref{lem:additivity}]
  Fix $\theta \in \Theta$. By~\eqref{eq:histdens} and (R), $\theta \mapsto p_{\theta}(h_{t-1})$ is
  positive and continuously differentiable, and its score is the sum
  \[
    L_{\theta}(h_{t-1}) = \ell^{0}_{\theta}(z_{0}) + \sum_{s=1}^{t-1}\ell^{s}_{\theta}(y_{s} \mid
    w_{s}), \qquad
    \ell^{0}_{\theta} = \partial_{\theta}\ln p^{0}_{\theta}, \quad
    \ell^{s}_{\theta} = \partial_{\theta}\ln f_{s,\theta},
  \]
  where $w_{s} = (h_{s-1}, x_{s}, u_{s})$. The kernels $R_{s}$ and $Q_{s}$ enter the dominating
  measure $\mu_{t-1}$, not the density, so they do not appear. By the domination in (R),
  differentiation under the integral sign in $\int f_{s,\theta}(y \mid w)\,\mu_{y}(dy) = 1$ gives
  $\int \partial_{\theta}f_{s,\theta}(y \mid w)\,\mu_{y}(dy) = 0$,
  that is, $\E_{\theta}[\ell^{s}_{\theta} \mid w_{s}] = 0$; in the same way
  $\E_{\theta}[\ell^{0}_{\theta}] = 0$. The conditional second moments are
  $\E_{\theta}[(\ell^{s}_{\theta})^{2} \mid w_{s}] = i_{s}(\theta; w_{s})$ and
  $\E_{\theta}[(\ell^{0}_{\theta})^{2}] = I^{0}(\theta)$, and they have finite expectations by (R).
  Hence each term of the score is square integrable, and the terms are orthogonal. Indeed, for
  $s' < s$ the term $\ell^{s'}_{\theta}$ is a function of $w_{s}$, so
  $\E_{\theta}[\ell^{s'}_{\theta}\ell^{s}_{\theta}] =
  \E_{\theta}[\ell^{s'}_{\theta}\,\E_{\theta}[\ell^{s}_{\theta} \mid w_{s}]] = 0$, and the same
  argument applies to $\ell^{0}_{\theta}$. Therefore $\E_{\theta}[L_{\theta}] = 0$ and
  $\E_{\theta}[L_{\theta}^{2}] = I^{0}(\theta) + \sum_{s<t}\E_{\theta}[i_{s}(\theta; w_{s})]$.
  Under Level~A, $I^{0}(\theta) \le I_{0}$ and, by the tower property,
  $\E_{\theta}[i_{s}(\theta; w_{s})] = \E_{\theta}[\E_{\theta}[i_{s} \mid \F_{s-1}]] =
  c\,\E_{\theta}[v_{s}]$, which gives $J_{t-1}(\theta) \le I_{0} + c\,\E_{\theta}[S_{t-1}]$.
\end{proof}

\begin{proof}[Proof of Lemma~\ref{lem:vantrees}]
  We follow \citet[Section~2]{gill1995}. Let $\mu = \mu_{t-1}$ be the dominating measure of the
  history, which is $\sigma$-finite, so that Fubini's theorem applies below, write
  $p = p_{\theta}(h)$ for $h = h_{t-1}$, and let $\Theta^{\circ}$ be the interior of $\Theta$. Put
  \[
    \mathcal{R} = \int_{\Theta}\!\int (\hat{\psi}(h) - \psi(\theta))^{2}\,p_{\theta}(h)\lambda(\theta)
      \,d\mu(h)\,d\theta, \qquad
    \mathcal{J} = \int_{\Theta}J_{t-1}(\theta)\lambda(\theta)\,d\theta .
  \]
  If $\mathcal{R} = \infty$ or $\mathcal{J} = \infty$ there is nothing to prove, so let both be
  finite. On $\Theta^{\circ}$ define $G_{\theta}(h) = L_{\theta}(h) + \lambda'(\theta)/\lambda(\theta)$,
  so that $\partial_{\theta}(p_{\theta}(h)\lambda(\theta)) = G_{\theta}(h)p_{\theta}(h)\lambda(\theta)$
  for almost every $\theta$.

  \emph{Step 1: $G$ is square integrable.} Since $(a + b)^{2} \le 2a^{2} + 2b^{2}$,
  \[
    \int_{\Theta}\!\int G_{\theta}^{2}\,p_{\theta}\lambda\,d\mu\,d\theta
    \le 2\mathcal{J} + 2I(\lambda) < \infty .
  \]
  The integrand is therefore integrable, and expanding the square is legitimate. The cross term is
  $2\int_{\Theta}\lambda'(\theta)\,\E_{\theta}[L_{\theta}]\,d\theta = 0$ by
  Lemma~\ref{lem:additivity}, so
  $\int_{\Theta}\!\int G_{\theta}^{2}p_{\theta}\lambda\,d\mu\,d\theta = \mathcal{J} + I(\lambda)$.

  \emph{Step 2: integration by parts.} By the Cauchy--Schwarz inequality and Step~1, the function
  $(\hat{\psi}(h) - \psi(\theta))\,\partial_{\theta}(p_{\theta}(h)\lambda(\theta))$ is integrable
  over $\Theta \times$ histories, so Fubini's theorem applies. Fix $h$. The function
  $\theta \mapsto p_{\theta}(h)\lambda(\theta)$ is absolutely continuous on $\Theta$ as the product
  of a continuously differentiable function and an absolutely continuous one, and it vanishes at
  both endpoints because $\lambda$ does. Hence
  $\int_{\Theta}\hat{\psi}(h)\,\partial_{\theta}(p_{\theta}(h)\lambda(\theta))\,d\theta = 0$, and,
  integrating by parts,
  $-\int_{\Theta}\psi(\theta)\,\partial_{\theta}(p_{\theta}(h)\lambda(\theta))\,d\theta =
  \int_{\Theta}\psi'(\theta)p_{\theta}(h)\lambda(\theta)\,d\theta$. Integrating over $h$ and using
  $\int p_{\theta}\,d\mu = 1$ gives
  \[
    \int_{\Theta}\!\int (\hat{\psi}(h) - \psi(\theta))\,G_{\theta}(h)\,p_{\theta}(h)\lambda(\theta)
      \,d\mu(h)\,d\theta
    = \int_{\Theta}\psi'(\theta)\lambda(\theta)\,d\theta .
  \]

  \emph{Step 3: Cauchy--Schwarz.} Squaring Step~2 and applying the Cauchy--Schwarz inequality with
  the weight $p_{\theta}\lambda$ gives
  $(\int_{\Theta}\psi'\lambda)^{2} \le \mathcal{R}\,(\mathcal{J} + I(\lambda))$, which is the claim.
\end{proof}

\subsection{Proof of Theorem~\ref{thm:greedy} (greedy fill)}

Let $v$ be feasible, $0 \le v_{t} \le \kappa_{t}$, with total mass $M = \sum_{t} v_{t}$, and write
$S_{t}(v) = v_{1} + \dots + v_{t}$.

\emph{Step 1: a bound on every prefix sum.} Since $v_{s} \le \kappa_{s}$, $S_{t}(v) \le C_{t}$; since
$v_{s} \ge 0$, $S_{t}(v) \le S_{T}(v) = M$. Hence $S_{t}(v) \le \min(M, C_{t})$ for every $t$.

\emph{Step 2: the greedy fill attains the bound.} Let $\Gfill = \Gfill(M)$ with
$\Gfill_{t} = \max(0, \min(\kappa_{t}, M - C_{t-1}))$. We show by induction that
$S_{t}(\Gfill) = \min(M, C_{t})$; at $t = 0$ both sides are $0$. Suppose it holds for $t - 1$. If
$C_{t-1} \le M$, then $S_{t-1}(\Gfill) = C_{t-1}$ and $\Gfill_{t} = \min(\kappa_{t}, M - C_{t-1})$,
so $S_{t}(\Gfill) = \min(C_{t}, M)$. If $C_{t-1} > M$, then $S_{t-1}(\Gfill) = M$ and
$\Gfill_{t} = 0$, so $S_{t}(\Gfill) = M = \min(M, C_{t})$ because $C_{t} \ge C_{t-1} > M$. In both
cases $0 \le \Gfill_{t} \le \kappa_{t}$, so $\Gfill$ is feasible. Since $v$ is feasible,
$M \le C_{T}$, and therefore $S_{T}(\Gfill) = M$: the greedy fill spends exactly $M$.

\emph{Step 3: comparison.} Both schedules have the same probe cost $AM$. By Steps~1 and~2,
$S_{t-1}(v) \le S_{t-1}(\Gfill)$ for every $t$, and each $\phi_{t}$ is non-increasing, so
\[
  F(v) - F(\Gfill) = \sum_{t=1}^{T}\bigl[\phi_{t}(S_{t-1}(v)) - \phi_{t}(S_{t-1}(\Gfill))\bigr] \ge 0 .
\]
If some round $t$ has $S_{t-1}(v) < S_{t-1}(\Gfill)$ and a strictly decreasing $\phi_{t}$, the term
of that round is positive and the others are non-negative, so the inequality is strict. No
convexity was used. \hfill$\square$

\subsection{Proof of Theorem~\ref{thm:varying} (varying caps)}

By Theorem~\ref{thm:greedy}, for every mass $M \in [0, C_{T}]$ the greedy fill is optimal among the
schedules of mass $M$, so the capped problem reduces to minimising
\[
  F_{T}(M) := F(\Gfill(M)) = AM + \sum_{t=1}^{T}\frac{K}{I_{0} + c\min(M, C_{t-1})}, \qquad
  M \in [0, C_{T}],
\]
where Step~2 of the previous proof gives the prefix sums. If $C_{T} = 0$, the only feasible mass is
$0$, so $S^{*} = 0$ and $n^{*} = 0$. Assume from now on that $C_{T} > 0$.

\emph{Step 1: convexity.} For each $t$, $M \mapsto \min(M, C_{t-1})$ is concave and non-decreasing,
and $x \mapsto K/(I_{0} + cx)$ is convex and non-increasing on $[0, \infty)$. The composition of a
convex non-increasing function with a concave function is convex, so every term of $F_{T}$, and
$F_{T}$ itself, is convex and continuous on $[0, C_{T}]$.

\emph{Step 2: one-sided derivatives.} The term of round $t$ has derivative
$-Kc/(I_{0} + cM)^{2}$ where $M < C_{t-1}$ and derivative $0$ where $M > C_{t-1}$. At $M = C_{t-1}$
its left derivative is $-Kc/(I_{0} + cM)^{2}$ and its right derivative is $0$. Summing over $t$,
\[
  F_{T}'(M^{+}) = A - \frac{Kc\,N_{>}(M)}{(I_{0} + cM)^{2}}, \qquad
  F_{T}'(M^{-}) = A - \frac{Kc\,N_{\ge}(M)}{(I_{0} + cM)^{2}},
\]
where $N_{>}(M) = \#\{t \le T : C_{t-1} > M\}$ and $N_{\ge}(M) = \#\{t \le T : C_{t-1} \ge M\}$.
Inside an active interval, $C_{n-1} < M < C_{n}$ with $\kappa_{n} > 0$, the rounds with
$C_{t-1} > M$ are $t = n + 1, \dots, T$, so both counts equal $T - n$ and
$F_{T}'(M) = A - Kc(T - n)/(I_{0} + cM)^{2}$, with
$F_{T}''(M) = 2Kc^{2}(T - n)/(I_{0} + cM)^{3}$. At a breakpoint $C > 0$ with plateau indices
$n_{-} = \min\{k \ge 1 : C_{k} = C\}$ and $n_{+} = \max\{k \le T : C_{k} = C\}$, the rounds with
$C_{t-1} > C$ are $t = n_{+} + 2, \dots, T$ and those with $C_{t-1} \ge C$ are
$t = n_{-} + 1, \dots, T$. Hence
\[
  F_{T}'(C^{+}) = A - \frac{Kc(T - n_{+} - 1)}{(I_{0} + cC)^{2}} \quad (n_{+} < T), \qquad
  F_{T}'(C^{-}) = A - \frac{Kc(T - n_{-})}{(I_{0} + cC)^{2}},
\]
and the slope jumps up by $(n_{+} - n_{-} + 1)Kc/(I_{0} + cC)^{2} > 0$ at $C$. At $M = 0$, with
$n_{1} = \min\{k : \kappa_{k} > 0\}$, the rounds with $C_{t-1} > 0$ are $t = n_{1} + 1, \dots, T$,
so $F_{T}'(0^{+}) = A - Kc(T - n_{1})/I_{0}^{2}$.

\emph{Step 3: the minimiser is unique.} The right derivative $F_{T}'(M^{+})$ is non-decreasing. It
increases strictly on every active interval with $n < T$, where $F_{T}'' > 0$; it equals $A > 0$ on
an active interval with $n = T$; and it jumps up at every breakpoint. Hence it is zero at no more
than one point, and since the set of minimisers of a convex function is an interval on whose
interior the derivative vanishes, the convex function $F_{T}$ has a unique minimiser $S^{*}$ on
$[0, C_{T}]$. It is characterised by $0$ lying between
the one-sided derivatives: $S^{*} = 0$ if and only if $F_{T}'(0^{+}) \ge 0$, that is,
$AI_{0}^{2} \ge Kc(T - n_{1})$; $S^{*}$ lies inside an active interval $(C_{n-1}, C_{n})$ if and
only if $F_{T}'(S^{*}) = 0$, that is, $A(I_{0} + cS^{*})^{2} = Kc(T - n)$; and $S^{*} = C > 0$ is a
breakpoint if and only if $F_{T}'(C^{-}) \le 0 \le F_{T}'(C^{+})$, which is the displayed pair of
inequalities. At $C = C_{T}$ only the left condition applies. When all caps are positive,
$n_{-} = n_{+} = n$. This proves the first part of~(i).

\emph{Step 4: a budget.} By convexity and uniqueness, $F_{T}$ is strictly decreasing on
$[0, S^{*}]$ and non-decreasing on $[S^{*}, C_{T}]$. Under the budget $M \le \bar{M}$ the minimiser
over $[0, \min(\bar{M}, C_{T})]$ is therefore $\min(\bar{M}, S^{*})$. The greedy fill delivers
this mass and finishes in the first round $n^{*}$ with $C_{n^{*}} \ge \min(\bar{M}, S^{*})$. This
completes~(i).

\emph{Step 5: the idle prefix (ii).} If $\kappa_{t} = 0$ for $t \le m$, every feasible schedule has
$v_{1} = \dots = v_{m} = 0$, so $S_{t-1} = 0$ for $t \le m + 1$. The first $m$ estimation terms each
equal $K/I_{0}$, and the remaining $T - m$ rounds form the problem with horizon $T - m$ and caps
$(\kappa_{m+1}, \dots, \kappa_{T})$:
$F(v) = mK/I_{0} + F_{T-m}(v_{m+1}, \dots, v_{T})$ for every feasible $v$. The two problems
therefore have the same minimisers, shifted by $m$ rounds.

\emph{Step 6: the flat tail (iii).} Let $n(M)$ be the round in which the greedy fill reaches $M$.
For $t > n(M)$, $\min(M, C_{t-1}) = M$. Hence, for every $n' \in \{n(M), \dots, T\}$,
\[
  F_{T}(M) = AM + \sum_{t=1}^{n'}\frac{K}{I_{0} + c\min(M, C_{t-1})} + \frac{K(T - n')}{I_{0} + cM},
\]
so moving a round without probing from the exploitation phase into the exploring block does not
change the cost. The stopping round is therefore well defined only as the first round $n(M)$ in
which the fill reaches $M$, which is how $n^{*}$ is defined in~(i). \hfill$\square$

\subsection{Proof of Theorem~\ref{thm:overstate} (stopping mass)}

Let the cap be constant, $\kappa_{t} = \kappa > 0$, and $AI_{0}^{2} \le KcT$. For $\tau \ge 0$ let
$I_{c}(\tau)$ be the positive root of
\[
  q_{\tau}(I) := AI^{2} + \frac{K}{\kappa}I - Kc\tau - \frac{KI_{0}}{\kappa} = 0 .
\]
The root exists and is unique because $q_{\tau}(0) < 0$ and $q_{\tau}$ is a convex quadratic with
positive leading coefficient; it increases strictly with $\tau$, since $q_{\tau}$ decreases in
$\tau$ and increases in $I > 0$. We write $I_{c} = I_{c}(T)$ and $S_{c} = (I_{c} - I_{0})/c$.

\emph{(a)} Since $q_{T}(I_{0}) = AI_{0}^{2} - KcT \le 0$, the root satisfies $I_{c} \ge I_{0}$, that
is, $S_{c} \ge 0$. Subtracting the classical balance $AI_{\mathrm{cls}}^{2} = KcT$ from
$q_{T}(I_{c}) = 0$ and using $I_{c} - I_{0} = cS_{c}$ gives
$A(I_{\mathrm{cls}}^{2} - I_{c}^{2}) = KcS_{c}/\kappa \ge 0$, so $I_{c} \le I_{\mathrm{cls}}$ and
$I_{\mathrm{cls}} - I_{c} = KcS_{c}/(A\kappa(I_{\mathrm{cls}} + I_{c}))$. Since
$I_{\mathrm{cls}} + I_{c} \ge 2I_{c}$ and $cS_{c} = I_{c} - I_{0} \le I_{c}$,
\[
  S_{0} - S_{c} = \frac{I_{\mathrm{cls}} - I_{c}}{c}
  = \frac{KS_{c}}{A\kappa(I_{\mathrm{cls}} + I_{c})}
  \le \frac{KI_{c}}{2Ac\kappa I_{c}} = \frac{K}{2Ac\kappa},
\]
at every horizon. The positive root is
\[
  I_{c}
  = \frac{-K/\kappa + \sqrt{(K/\kappa)^{2} + 4A(KcT + KI_{0}/\kappa)}}{2A}
  = \sqrt{\frac{KcT}{A}}\,\sqrt{1 + \frac{K + 4AI_{0}\kappa}{4Ac\kappa^{2}T}} - \frac{K}{2A\kappa}.
\]
With $u = (K + 4AI_{0}\kappa)/(4Ac\kappa^{2}T)$, Taylor's theorem gives
$\sqrt{1 + u} = 1 + u/2 + O(u^{2})$, and $S_{c} = (I_{c} - I_{0})/c$ becomes
\[
  S_{c} = \sqrt{\frac{KT}{Ac}} - \frac{I_{0}}{c} - \frac{K}{2Ac\kappa}
    + \sqrt{\frac{KT}{Ac}}\cdot\frac{K + 4AI_{0}\kappa}{8Ac\kappa^{2}T} + O(T^{-3/2}),
\]
whose $T^{-1/2}$ coefficient is $B_{\kappa}$.

\emph{(b)} Let $S_{d}$ be the unique minimiser of Theorem~\ref{thm:varying}(i) with all caps equal
to $\kappa$, so $C_{n} = n\kappa$, every plateau is a single round, and $I_{d} = I_{0} + cS_{d}$.
Theorem~\ref{thm:varying}(i) leaves three cases.
\begin{itemize}
  \item $S_{d} = 0$, and then $AI_{0}^{2} \ge Kc(T - 1)$. Together with $AI_{0}^{2} \le KcT$ this
    puts $\rho_{T} := T - AI_{0}^{2}/(Kc)$ in $[0, 1]$.
  \item $S_{d}$ lies inside $((n - 1)\kappa, n\kappa)$ and $AI_{d}^{2} = Kc(T - n)$. Put
    $\rho_{T} := n - S_{d}/\kappa \in (0, 1)$.
  \item $S_{d} = n\kappa > 0$ and $Kc(T - n - 1) \le AI_{d}^{2} \le Kc(T - n)$. Put
    $\rho_{T} := T - n - AI_{d}^{2}/(Kc) \in [0, 1]$.
\end{itemize}
In every case $\rho_{T} = T - S_{d}/\kappa - AI_{d}^{2}/(Kc)$, which rearranges to
$q_{T - \rho_{T}}(I_{d}) = 0$. In the second case $\rho_{T} = \lceil S_{d}/\kappa\rceil -
S_{d}/\kappa$. Since $I_{d} \ge I_{0} > 0$, $I_{d}$ is the positive root, $I_{d} = I_{c}(T -
\rho_{T})$. Extend the smooth mass to all $\tau \ge 0$ by $S_{c}|_{\tau} := \max(0, (I_{c}(\tau) -
I_{0})/c)$. This function is continuous and non-decreasing in $\tau$, and it is $0$ exactly when
$Kc\tau \le AI_{0}^{2}$, because $q_{\tau}(I_{0}) = AI_{0}^{2} - Kc\tau$. Hence
$S_{d} = S_{c}|_{T - \rho_{T}}$ and, as $\rho_{T} \in [0, 1]$,
$S_{c}|_{T - 1} \le S_{d} \le S_{c}|_{T}$.

Subtracting $q_{T}(I_{c}) = 0$ from $q_{T - \rho_{T}}(I_{d}) = 0$ gives
$(I_{c} - I_{d})(A(I_{c} + I_{d}) + K/\kappa) = Kc\rho_{T}$, so
\[
  0 \le S_{c} - S_{d} = \frac{I_{c} - I_{d}}{c} = \frac{K\rho_{T}}{A(I_{c} + I_{d}) + K/\kappa}
  \le \kappa\rho_{T} \le \kappa ,
\]
where the inequality $\le \kappa\rho_{T}$ is an equality only when $\rho_{T} = 0$. Hence
$S_{c} - S_{d} < \kappa$ in every case.
Since $S_{d} = S_{c}|_{T - \rho_{T}}$, the expansion of (a) at the horizon $T - \rho_{T}$ applies.
Because $\rho_{T} \in [0, 1]$, $\sqrt{T - \rho_{T}} = \sqrt{T} - \rho_{T}/(2\sqrt{T}) + O(T^{-3/2})$
and $(T - \rho_{T})^{-1/2} = T^{-1/2} + O(T^{-3/2})$ uniformly in $\rho_{T}$, so only the
$T^{-1/2}$ coefficient changes, to $B_{\kappa} - \rho_{T}\sqrt{K/(Ac)}/2$.

Finally, compare with the classical mass. From $q_{T - \rho_{T}}(I_{d}) = 0$ and
$AI_{\mathrm{cls}}^{2} = KcT$, $A(I_{\mathrm{cls}}^{2} - I_{d}^{2}) = Kc(S_{d}/\kappa + \rho_{T})
\ge 0$, so $I_{\mathrm{cls}} \ge I_{d}$ and
\[
  \frac{K}{2Ac\kappa} - (S_{0} - S_{d})
  = \frac{K\bigl[I_{0} + (I_{\mathrm{cls}} - I_{d})/2 - c\kappa\rho_{T}\bigr]}
    {Ac\kappa(I_{\mathrm{cls}} + I_{d})} .
\]
The left side is non-negative if and only if the bracket is, which is the stated condition. Since
$I_{\mathrm{cls}} \ge I_{d}$ and $\rho_{T} \le 1$, the condition holds whenever $c\kappa \le I_{0}$.
\hfill$\square$

\subsection{Proof of Theorem~\ref{thm:cap} (constant cap)}

Let $\kappa_{t} = \kappa > 0$ and $I_{0} > 0$, and let $T$ be large enough that
$AI_{0}^{2} + (K/\kappa)I_{0} \le KcT$. Put $\nu = I_{0}/(c\kappa)$.

\emph{Step 1: the cost of a mass.} By Theorem~\ref{thm:greedy} and $C_{t} = \kappa t$, the optimal
schedule of mass $M > 0$ probes at the cap for $n = \lceil M/\kappa\rceil$ rounds, the last one
possibly partially, and its cost is
\[
  F_{T}(M) = AM + K\sum_{t=1}^{n}\frac{1}{I_{0} + c\kappa(t - 1)} + \frac{K(T - n)}{I_{0} + cM}.
\]
The recurrence $\psi(z + 1) - \psi(z) = 1/z$ of the digamma function telescopes the sum to
$(c\kappa)^{-1}[\psi(n + \nu) - \psi(\nu)]$.

\emph{Step 2: a smooth part and a bounded remainder.} Put $I = I_{0} + cM$, $x = I/(c\kappa)$ and
$\rho = n - M/\kappa \in [0, 1)$, so that $n + \nu = x + \rho$ and $n = x - \nu + \rho$. Since
$Kx/I = K/(c\kappa)$, substitution gives $F_{T}(M) = \widetilde{F}(I) + r(I, \rho)$ with
\[
  \widetilde{F}(I) := \frac{A(I - I_{0})}{c} + \frac{KT}{I}
    + \frac{K}{c\kappa}\!\left[\ln\frac{I}{c\kappa} - \psi(\nu) - 1\right], \qquad
  r(I, \rho) := \frac{K}{c\kappa}\bigl[\psi(x + \rho) - \ln x\bigr] + \frac{K(\nu - \rho)}{I}.
\]
The digamma bracket $\ln z - 1/z < \psi(z) < \ln z - 1/(2z)$ for $z > 0$, at $z = x + \rho$,
together with $0 \le \ln(x + \rho) - \ln x \le \rho/x$, gives
$-1/x < \psi(x + \rho) - \ln x < 1/x$. Since $(K/(c\kappa))(1/x) = K/I$ and
$|\nu - \rho| \le \nu + 1$,
\begin{equation}\label{eq:rbound}
  |r(I, \rho)| \;\le\; \frac{2K + KI_{0}/(c\kappa)}{I}
  \qquad \text{for all } I > 0,\ \rho \in [0, 1].
\end{equation}

\emph{Step 3: the minimum of the smooth part.} The derivative is
$\widetilde{F}'(I) = (AI^{2} + (K/\kappa)I - KcT)/(cI^{2})$. Its numerator is a convex quadratic
that is negative at $I = 0$, so $\widetilde{F}$ decreases and then increases on $(0, \infty)$ and
has the unique minimiser $I_{\mathrm{sm}}$, the positive root of
$AI^{2} + (K/\kappa)I = KcT$. At this root $KT/I_{\mathrm{sm}} = (AI_{\mathrm{sm}} + K/\kappa)/c$,
so
\[
  \frac{AI_{\mathrm{sm}}}{c} + \frac{KT}{I_{\mathrm{sm}}}
  = \frac{2AI_{\mathrm{sm}} + K/\kappa}{c}
  = \frac{1}{c}\sqrt{\frac{K^{2}}{\kappa^{2}} + 4AKcT}
  = \cc\sqrt{T} + O(T^{-1/2}).
\]
Write $I_{\mathrm{sm}} = \sqrt{KcT/A} + d_{T}$ with $d_{T} = -K/(2A\kappa) + O(T^{-1/2})$. Then
$I_{\mathrm{sm}}/(c\kappa) = \sqrt{T}\,\sqrt{K/(Ac)}/\kappa\,(1 + d_{T}\sqrt{A/(KcT)})$ and
\[
  \ln\frac{I_{\mathrm{sm}}}{c\kappa} = \frac{1}{2}\ln T + \ln\frac{\sqrt{K/(Ac)}}{\kappa}
  + O(T^{-1/2}).
\]
Collecting terms,
$\widetilde{F}(I_{\mathrm{sm}}) = \cc\sqrt{T} + (K/(2c\kappa))\ln T + C_{\kappa} + O(T^{-1/2})$
with $C_{\kappa}$ as stated.

\emph{Step 4: the bracket.} Let $S_{\mathrm{sm}} = (I_{\mathrm{sm}} - I_{0})/c$. The choice of $T$
gives $I_{\mathrm{sm}} \ge I_{0}$, and $S_{\mathrm{sm}} \le \kappa T$ for large $T$ because
$S_{\mathrm{sm}} = O(\sqrt{T})$, so $S_{\mathrm{sm}}$ is feasible. With~\eqref{eq:rbound},
\[
  F_{T}^{*} \le F_{T}(S_{\mathrm{sm}}) \le \widetilde{F}(I_{\mathrm{sm}})
    + \frac{2K + KI_{0}/(c\kappa)}{I_{\mathrm{sm}}}
  = \widetilde{F}(I_{\mathrm{sm}}) + O(T^{-1/2}).
\]
For the lower bound, let $S_{d}$ be the exact minimiser. By Theorem~\ref{thm:overstate}(b),
$S_{d} \ge S_{c}|_{T - 1}$, and by Theorem~\ref{thm:overstate}(a),
$I_{0} + cS_{c}|_{T-1} = \sqrt{KcT/A} + O(1)$; hence $I_{d} = I_{0} + cS_{d}$ is at least of order
$\sqrt{T}$. Since $I_{\mathrm{sm}}$ minimises $\widetilde{F}$,
\[
  F_{T}^{*} = \widetilde{F}(I_{d}) + r(I_{d}, \rho_{d}) \ge \widetilde{F}(I_{\mathrm{sm}})
    - \frac{2K + KI_{0}/(c\kappa)}{I_{d}} = \widetilde{F}(I_{\mathrm{sm}}) - O(T^{-1/2}),
\]
where $\rho_{d} = \lceil S_{d}/\kappa\rceil - S_{d}/\kappa$. Together with Step~3 this proves the
expansion of $F_{T}^{*}$. The block length is
$n^{*} = \lceil S_{d}/\kappa\rceil = (I_{d} - I_{0})/(c\kappa) + O(1)$, and
$I_{c}|_{T-1} \le I_{d} \le I_{c}|_{T}$ with $I_{c}|_{\tau} = \sqrt{Kc\tau/A} + O(1)$ gives
$n^{*} = \sqrt{KT/(Ac)}/\kappa + O(1)$. \hfill$\square$

\paragraph{The next term.} The expansion can be carried one order further. Expanding the square root
in Step~3 to second order and the logarithm to first order gives
$\widetilde{F}(I_{\mathrm{sm}}) = \cc\sqrt{T} + (K/(2c\kappa))\ln T + C_{\kappa} -
(K^{2}/(4Ac\kappa^{2}))\sqrt{A/(Kc)}\,T^{-1/2} + O(T^{-1})$. Moreover,
$\widetilde{F}''(I) = 2KT/I^{3} - K/(c\kappa I^{2})$ is of order $T^{-1/2}$ near $I_{\mathrm{sm}}$,
and $I_{d} - I_{\mathrm{sm}} = O(T^{-1/2})$: the proof of Theorem~\ref{thm:overstate}(b) gives
$0 \le I_{c} - I_{d} = cK\rho_{T}/(A(I_{c} + I_{d}) + K/\kappa)$, and subtracting
$AI_{\mathrm{sm}}^{2} + (K/\kappa)I_{\mathrm{sm}} = KcT$ from $q_{T}(I_{c}) = 0$ gives
$I_{c} - I_{\mathrm{sm}} = (KI_{0}/\kappa)/(A(I_{c} + I_{\mathrm{sm}}) + K/\kappa)$. Hence
$\widetilde{F}(I_{d}) - \widetilde{F}(I_{\mathrm{sm}}) = O(T^{-3/2})$ by Taylor's theorem. The
asymptotic expansion $\psi(x + \rho) = \ln x + (\rho - 1/2)/x + O(x^{-2})$ shows that $\rho_{d}$
cancels from $r(I_{d}, \rho_{d})$ at order $1/I_{d}$, so
$r(I_{d}, \rho_{d}) = K(\nu - 1/2)/I_{d} + O(T^{-1})$. The $T^{-1/2}$ coefficient of $F_{T}^{*}$ is
therefore $(KI_{0}/(c\kappa) - K/2 - K^{2}/(4Ac\kappa^{2}))\sqrt{A/(Kc)}$; Appendix~\ref{app:checks}
confirms it numerically at the benchmark plant.

\section{Extended numerical verification tables, solver checks, and verification map}\label{app:checks}

\renewcommand{\thetable}{B.\arabic{table}}
\renewcommand{\theHtable}{B.\arabic{table}}
\setcounter{table}{0}

This appendix collects the extended benchmark tables and independent numerical/solver checks
supporting Sections~\ref{sec:cap}--\ref{sec:varying} (all regenerated by \texttt{causaldyn-bench}
and the ancillary verification scripts documented in \texttt{anc/README.txt}).
Appendix~\ref{app:vmap} maps the steps of the proofs in Appendix~\ref{app:proofs} to their formal
and symbolic checks.

\subsection{Capped greedy-fill solver checks and constant-cap table (Section~\ref{sec:cap})}

\paragraph{Rocq structure and non-convex grid check (Theorem~\ref{thm:greedy}).}
Theorem~\ref{thm:greedy} (the comparison at every fixed total mass) is machine-checked in Rocq~9.3 at every finite horizon (schedules as maps
$\N \to \R$, prefix sums by recursion) in sixteen lemmas resting solely on \texttt{Stdlib.Reals}
(the strict case is formal when every $\phi_{t}$ is strictly decreasing, and follows by the same
one-term argument when only one $\phi_{t}$ is). Bypassing convexity is verified independently on an
exhaustive grid of $395\,954$ feasible schedules at $T = 3$ with random non-convex step functions
$\phi_{t}$ (\texttt{greedy\_fill\_grid}): zero schedules are cheaper than $\Gfill(M)$.

\paragraph{Hessian, projected gradient, and per-decade increments (Theorem~\ref{thm:cap}).}
The Hessian of~\eqref{eq:reduced} is a sum of rank-one positive semidefinite terms: at $T = 3$, its
leading $(v_{1}, v_{2})$ minor has determinant $4K^{2}c^{4}/((I_{0} + cv_{1})^{3}(I_{0} +
c(v_{1}+v_{2}))^{3})$, while the full $3 \times 3$ Hessian is singular because $v_{3}$ appears only
linearly. Direct projected-gradient minimisation matches the greedy block to seven decimals.

Table~\ref{tab:cap} reports the full constant-cap grid underlying Figure~\ref{fig:fig3}. Per decade
of $T$, the excess $F^{*}_{T} - (\cc\sqrt{T} - AI_{0}/c)$ converges to $K\ln 10/(2c\kappa)$:
at $\kappa = 0.1$, decade increments are $0.651, 0.683, 0.692$ (limit $0.6965$);
at $\kappa = 0.03$, $2.197, 2.287, 2.311$ (limit $2.3215$); and
at $\kappa = 0.01$, $6.853, 6.982, 6.975$ (limit $6.9646$, a non-monotone approach caused by the
negative $T^{-1/2}$ coefficient $-5.9211$; Appendix~\ref{app:proofs}).

\paragraph{Constant-cap expansion at the benchmark plant (Theorem~\ref{thm:cap}).} In PARI/GP at
$77$ digits, $C_{\kappa} = -2.640763, -6.032919, -15.723437$ at $\kappa = 0.1, 0.03, 0.01$. The
exact optimum minus the three leading terms of Theorem~\ref{thm:cap} equals $0.020286, 0.049435,
-0.033778$ at $T = 10^{4}$ and $(2.006, 4.678, -5.897) \cdot 10^{-4}$ at $T = 10^{8}$; times
$\sqrt{T}$, it converges to the exact $T^{-1/2}$ coefficients $2.005734, 4.675019, -5.921131$ given
at the end of the proof in Appendix~\ref{app:proofs}.

\begin{table}[htbp]
  \centering
  \small
  \caption{Constant actuator cap $\kappa$ on the benchmark plant (supporting \S\ref{sec:cap} and
    Figure~\ref{fig:fig3}): optimal cost divided by the uncapped floor $\cc\sqrt{T} - AI_{0}/c$
    (left), and optimal block length $n^{*}$ in rounds (right). Every row on the left decreases
    toward $1$ because the cap adds only $(K/(2c\kappa))\ln T$, while the block length scales as
    $\sqrt{T}/\kappa$.}
  \label{tab:cap}
  \begin{tabular}{rcccc@{\hspace{18pt}}cccc}
    \toprule
    & \multicolumn{4}{c}{$F^{*}_{T} / \text{floor}$} & \multicolumn{4}{c}{block length $n^{*}$ (rounds)} \\
    \cmidrule(lr){2-5}\cmidrule(lr){6-9}
    $\kappa$ & $10^{3}$ & $10^{4}$ & $10^{5}$ & $10^{6}$ & $10^{3}$ & $10^{4}$ & $10^{5}$ & $10^{6}$ \\
    \midrule
    0.1  & 1.0415 & 1.0236 & 1.0110 & 1.0046 & 54  & 191   & 625   & 1\,999 \\
    0.03 & 1.1308 & 1.0767 & 1.0360 & 1.0152 & 166 & 622   & 2\,068 & 6\,645 \\
    0.01 & 1.3631 & 1.2258 & 1.1073 & 1.0454 & 407 & 1\,744 & 6\,073 & 19\,801 \\
    \bottomrule
  \end{tabular}
\end{table}

\subsection{Varying-cap table, box-constrained check, and threshold sweep (Section~\ref{sec:varying})}

Table~\ref{tab:varying} tabulates the five varying-cap schedules plotted in Figure~\ref{fig:fig4}(a).

\begin{table}[htbp]
  \centering
  \small
  \caption{Varying actuator caps at $T = 4000$ on the benchmark plant (supporting \S\ref{sec:varying}
    and Figure~\ref{fig:fig4}(a)): every exact optimum matches the cap-free stopping condition on
    its stopping round, while both duration and total delivered mass adapt to the schedule. ``Last
    round'' is $n^{*}$; ``active rounds'' counts rounds $t \le n^{*}$ with $v^{*}_{t} > 0$; ``fixed
    point'' is the root of $A(I_{0} + cS)^{2} = Kc(T - n^{*})$; ``gap'' is
    $|S^{*} - S_{\mathrm{fp}}|/\kappa_{n^{*}}$.}
  \label{tab:varying}
  \setlength{\tabcolsep}{4pt}
  \begin{tabular}{lrrrrrr}
    \toprule
    schedule & last round & active rounds & delivered $S^{*}$ & fixed point & gap (caps) & $S_{0} / S^{*}$ \\
    \midrule
    constant $0.03$            &    376 & 376 & 11.2727 & 11.2727 & 0.000 & 1.054 \\
    ramp up $0.01 \to 0.05$    &    767 & 767 & 10.6019 & 10.6019 & 0.000 & 1.121 \\
    ramp down $0.05 \to 0.01$  &    236 & 236 & 11.5040 & 11.5040 & 0.000 & 1.033 \\
    dead first third           & 1\,632 & 299 &  8.9557 &  8.9557 & 0.000 & 1.327 \\
    uniform noise $U(0, 0.06)$ &    353 & 353 & 11.3110 & 11.3110 & 0.000 & 1.051 \\
    \bottomrule
  \end{tabular}
\end{table}

\paragraph{Slope jump at a plateau (Theorem~\ref{thm:varying}).} At $T = 4$ with
$\kappa = (1, 0, 1, 1)$, $A = c = I_{0} = 1$, and $K = 4$, the breakpoint $C = 1$ has plateau
indices $n_{-} = 1$ and $n_{+} = 2$. The one-sided slopes are $F_{T}'(1^{-}) = -2$ and
$F_{T}'(1^{+}) = 0$, a jump of $2 = (n_{+} - n_{-} + 1)Kc/(I_{0} + cC)^{2}$.

\paragraph{Direct box-constrained check (Theorem~\ref{thm:varying}).}
On $240$ random instances ($T = 2, \dots, 6$, three plants, caps in $[0, 100]$; \texttt{anc/brute.py}
and \texttt{anc/run\_brute.gp}), a multi-start bound-constrained L-BFGS-B search over the full
$T$-dimensional box (augmented by an exhaustive grid at $T \le 3$) never finds a schedule cheaper
than Theorem~\ref{thm:varying}(i)'s candidate check and matches it to $5.8 \cdot 10^{-16}$.

\paragraph{Capped finite-$T$ threshold sweep (Corollary~\ref{cor:capthreshold}).}
Numerically on the benchmark plant at $T = 100$ ($I_{0} = 0$, \texttt{anc/misspec\_check.py}),
across opening rounds $\tau \in \{1, 20, 50\}$ ($\Lambda_{0,T,\tau} = 2.0217, 2.1323, 2.3981$) and caps
spanning four orders of magnitude $\kappa_{\tau} \in \{0.001, 0.03, 10.0\}$, the regret difference
$R_{\mathrm{probe}} - R_{\mathrm{never}}$ is identically $0$ for $\Lambda/\Lambda_{0,T,\tau} \le 1.00$ and turns
strictly negative immediately at $\Lambda/\Lambda_{0,T,\tau} = 1.05$ ($-0.000322$ even at $\kappa_{\tau} =
0.001$, $-0.008807$ at $0.03$, and $-0.028562$ at $10.0$ for $\tau = 1$), confirming exact threshold
invariance to $\kappa_{\tau}$.

\subsection{High-precision stopping-mass verification and SMT checks (Section~\ref{sec:varying})}

Table~\ref{tab:mass} reports the $77$-digit PARI/GP stopping-mass ladder at $\kappa = 0.03$
supporting Theorem~\ref{thm:overstate} and Figure~\ref{fig:fig4}(b). At the displayed decade
horizons $T = 10^{5}, \dots, 10^{8}$ the exact scaled residual lies inside the asymptotic oscillation
band $[-3.8583, -3.7578]$, though $O(1/T)$ terms can nudge individual intermediate integer horizons
slightly above the upper edge (e.g.\ $-3.7575$ at $T = 108\,921$). Similarly, at $\kappa = 0.01$ a
$77$-digit PARI/GP ladder matches the smooth limit $-18.3239159489860587\ldots$ to ten digits at
$T = 10^{12}$ (next term $-835.98\,T^{-3/2}$), while the exact residual sits in $[-18.290, -18.246]$
across $T = 10^{5}, \dots, 10^{9}$ against the asymptotic band $[-18.3239, -18.2235]$ (and
$-18.146$ at $T = 10^{4}$).

\begin{table}[htbp]
  \centering
  \small
  \setlength{\tabcolsep}{5pt}
  \caption{Constant-cap stopping mass at $\kappa = 0.03$ on the benchmark plant (supporting
    Theorem~\ref{thm:overstate} and Figure~\ref{fig:fig4}(b); ceiling $K/(2Ac\kappa) = 0.672154$,
    PARI/GP at $77$ digits): smooth mass $S_{c}$, discrete lag $S_{c} - S_{d}$, fractional rounding
    $\rho_{T}$, ratio $(S_{0} - S)/(K/(2Ac\kappa))$ (``gap / ceiling''), and scaled residual
    $(S_{0} - S - K/(2Ac\kappa))\sqrt{T}$ (tending to $-B_{\kappa} = -3.8583$ for $S_{c}$ and
    asymptotically oscillating inside $[-3.8583, -3.7578]$ for $S_{d}$).}
  \label{tab:mass}
  \begin{tabular}{rrrrrrrr}
    \toprule
    & & & & \multicolumn{2}{c}{gap / ceiling} & \multicolumn{2}{c}{residual $\times\sqrt{T}$} \\
    \cmidrule(lr){5-6}\cmidrule(lr){7-8}
    $T$ & $S_{c}$ & $S_{c} - S_{d}$ & $\rho_{T}$ & smooth & exact & smooth & exact \\
    \midrule
    $10^{4}$ & 18.6319   & $9.7\cdot10^{-4}$ & 0.970 & 0.942654 & 0.944100 & $-3.8546$ & $-3.7573$ \\
    $10^{5}$ & 62.0287   & $1.2\cdot10^{-4}$ & 0.382 & 0.981850 & 0.982030 & $-3.8579$ & $-3.8196$ \\
    $10^{6}$ & 199.3364  & $4.6\cdot10^{-5}$ & 0.455 & 0.994260 & 0.994328 & $-3.8582$ & $-3.8125$ \\
    $10^{7}$ & 633.5653  & $5.0\cdot10^{-6}$ & 0.157 & 0.998185 & 0.998192 & $-3.8583$ & $-3.8425$ \\
    $10^{8}$ & 2006.7252 & $1.6\cdot10^{-6}$ & 0.162 & 0.999426 & 0.999428 & $-3.8583$ & $-3.8420$ \\
    \bottomrule
  \end{tabular}
\end{table}

\paragraph{Where the constant matters, and where the ceiling fails.}
At $T = 4000$, the classical mass $S_{0}$ overstates $S_{d}$ by $0.51\%$ at $\kappa = 0.316$,
$1.60\%$ at $0.1$, $5.15\%$ at $0.0316$, $17.05\%$ at $0.01$, $61.03\%$ at $0.00316$, and $236.6\%$
at $0.001$ (where $S_{d}$ sits on a cap boundary; $S_{c}$ is within $0.03$ percentage points
throughout). Conversely, the sufficient condition $c\kappa \le I_{0}$ in
Theorem~\ref{thm:overstate}(b) is not vacuous: at $T = 3$, $A = c = I_{0} = 1$, $K = 4$,
$\kappa = 100$ (so $c\kappa = 100 I_{0}$), $S_{d} = \sqrt{8} - 1 = 1.8284$, $S_{c} = 2.4499$, and
$S_{0} = \sqrt{12} - 1 = 2.4641$, so $S_{0} - S_{d} = 0.6357$ exceeds $K/(2Ac\kappa) = 0.02$.

\paragraph{Ceiling and smooth-mass identity (Theorem~\ref{thm:overstate}).} On a grid of three
values each of $A$, $K$, $c$, $I_{0}$, $\kappa$, and $T$ (\texttt{anc/proof\_checks.mac}), the
$624$ of $729$ points with $S_{c} \ge 0$ give a largest ratio $(S_{0} - S_{c})/(K/(2Ac\kappa))$ of
$0.99983$, inside the ceiling of part~(a). In PARI/GP at $77$ digits, $\rho_{T} \in [0, 1]$ and
$S_{d} = S_{c}|_{T - \rho_{T}}$ hold to $2 \cdot 10^{-73}$ on $2\,556$ plant instances ($214$ on cap
boundaries) and without exception across $3\,995$ random plants (all $1\,190$ instances exceeding
$K/(2Ac\kappa)$ having $c\kappa > I_{0}$).

\paragraph{Independent SMT check.}
At $T = 3$, $A = c = I_{0} = 1$, $K = 4$, $\kappa = 4/5$, the exact optimum is the saturated prefix
$(4/5, 1/5, 0)$ with cost $F^{*} = 83/9$. Z3 and cvc5 decide five quantifier-free nonlinear real
arithmetic queries identically. Four are \texttt{unsat}: no feasible schedule beats $83/9$, round
$1$ is saturated, round $3$ carries zero mass, and no equal-total exchange improves the cost. The
fifth, the witness query $9F \le 83$, is \texttt{sat} and returns $(4/5, 1/5, 0)$. Here $S_{d} = 1$, $\rho_{3} = 3/4$, and $S_{c}|_{9/4} = 1$ exactly, while
$S_{c}|_{3} = 1.3218$.

\subsection{Verification map for the proofs of Appendix~\ref{app:proofs}}\label{app:vmap}

Appendix~\ref{app:proofs} proves every step analytically. Some steps are also \emph{formal}, a
machine-checked lemma in the seven core Rocq files or \texttt{anc/p3\_extensions.v} over
\texttt{Stdlib.Reals}, or \emph{symbolic}, a Maxima residual reading $0$ in
\texttt{anc/proof\_checks.mac} or \texttt{anc/v3\_proof\_checks.mac} (a check at sample points
where the step is numeric), or \emph{numeric}, a check at $80$ digits in
\texttt{anc/v3\_proof\_checks.gp}:
\begin{itemize}
  \item \emph{Theorem~\ref{thm:floor} and Lemmas~\ref{lem:additivity}--\ref{lem:vantrees}:} the
    lemmas are analytic only. The mass and the Fisher information $\pi^{2}/\delta^{2}$ of the
    cosine-squared prior, the arithmetic--geometric mean step, the closed form of $\cc$ and the
    curve of Figure~\ref{fig:fig1}(a) are symbolic; the AM--GM step and the monotonicity in $\eta$
    are also formal.
  \item \emph{Proposition~\ref{prop:dither}(c):} the closed form of $V(M)$ is checked against
    quadrature, and the two bounds on $V(M)$ from the proof at sample points; the derivative of
    $\gamma(a) = e^{a^{2}}\operatorname{erfc}(a)$, the correction term $1/(cM)$, $V'(0)$, the minimum $3AM_{T}$ and the scaling
    $A M_{T}(s + 2s^{-1/2})$ are symbolic; the bounds on $\gamma$ are numeric on a grid of
    $[0, 10]$. The minimisation of $AM + C_{0}T/\sqrt{M}$ is also formal.
  \item \emph{Theorem~\ref{thm:greedy}:} steps (a)--(c) are formal at every finite horizon, with
    schedules represented as maps $\N \to \R$ and prefix sums defined recursively. The strict case
    is formal when every $\phi_{t}$ is strictly decreasing; when only one is, it rests on the same
    one-term step.
  \item \emph{Theorem~\ref{thm:cap}:} the digamma form of the block sum in Step~1 is symbolic at
    sample points. The decomposition $F_{T} = \widetilde{F} + r$ and $\widetilde{F}'$ of Steps~2--3,
    the closed form at $I_{\mathrm{sm}}$, the expansion of $\widetilde{F}(I_{\mathrm{sm}})$ to
    $O(T^{-1})$ and the $T^{-1/2}$ coefficient of the next-term paragraph are symbolic; the
    decomposition against the direct sum and the remainder bound~\eqref{eq:rbound} are also
    numeric, on $1200$ random masses at four caps (largest ratio of $|r|$ to the bound $0.997$).
    The leading term, the AM--GM floor, is formal. The bracketing of $F_{T}^{*}$ and the block
    length $n^{*}$ are analytic only.
  \item \emph{Theorem~\ref{thm:varying}:} the reduction to $M \in [0, C_{T}]$ is formal, and the
    sign $F_{T}'(M) < 0$ below the root is formal on a single active interval. The one-sided
    derivatives of Step~2, including the counts $N_{>}$ and $N_{\ge}$ at plateaus, are numeric
    against difference quotients on $400$ random cap sequences with zero caps ($6411$ points,
    largest error $4 \cdot 10^{-40}$ at step $10^{-40}$). The slope jump at a breakpoint is
    symbolic for $T \le 6$ with symbolic caps. Parts (ii) and (iii) are both formal and symbolic.
  \item \emph{Theorem~\ref{thm:overstate}:} in (a), the subtracted balances, $I_{c} \le
    I_{\mathrm{cls}}$, the formula for $I_{\mathrm{cls}} - I_{c}$, and the ceiling
    $S_{0} - S_{c} \le K/(2Ac\kappa)$ are formal, while the quadratic, the root and the expansion
    with $B_{\kappa}$ are symbolic. In (b), the identity that defines $\rho_{T}$ in each of the
    three cases, the lag identity, the shifted $T^{-1/2}$ coefficient, and the comparison formula
    behind the necessary and sufficient condition are symbolic; the arithmetic of the zero-mass
    case is formal (\texttt{thm\_overstate\_boundary\_zero}, below); the bracketing
    $S_{c}|_{T - 1} \le S_{d} \le S_{c}|_{T}$ is analytic only.
\end{itemize}

\paragraph{Extension theorems machine-checked in \texttt{anc/p3\_extensions.v}.}
Compiled under Rocq~9.3 over \texttt{Stdlib.Reals} only (zero \texttt{Admitted}, zero custom axioms,
audited via \texttt{Print Assumptions}), \texttt{anc/p3\_extensions.v} proves ten theorems and five lemmas
covering the algebraic and optimality cores of the paper's extensions:
\begin{itemize}
  \item \emph{Proposition~\ref{prop:finiteH} and Corollary~\ref{cor:capthreshold}}:
    \texttt{cor\_capthreshold\_if} (non-negativity of the probe coefficient when
    $Kc\delta^{4}(T - \tau)_{+} \le A$), \texttt{shrunk\_mse\_exact} and
    \texttt{shrunk\_mse\_optimal} (exact optimality of linear shrinkage),
    \texttt{cor\_\allowbreak capthreshold\_\allowbreak gain\_\allowbreak identity} and
    \texttt{cor\_\allowbreak capthreshold\_\allowbreak only\_\allowbreak if} (strict
    positivity of the feasible shrunk probe $m = \min(\kappa_{\tau}, M_{\tau}^{*})$ whenever
    $\Lambda > \Lambda_{0,T,\tau}$), and \texttt{uncapped\_exact\_gain\_identity} (Proposition~\ref{prop:finiteH}(b)'s
    exact $Ac\delta^{2}(M_{\tau}^{*})^{2}$ gain).
  \item \emph{Corollary~\ref{cor:nonlinear}}: \texttt{proj\_in\_interval},
    \texttt{proj\_nonexpansive} (projection onto an interval does not increase the distance to any
    point of the interval), and
    \texttt{cor\_nonlinear\_upper\_bound} (the sharp $T^{-1/2}$-normalised upper-bound inequality).
  \item \emph{Proposition~\ref{prop:dither}(c)}: \texttt{cubic\_amgm} and
    \texttt{prop\_bayes\_dither\_t23\_opt} (global minimisation of $AM + C_{0}T/\sqrt{M}$ at
    $M^{*} = (C_{0}T/(2A))^{2/3}$ with value $3AM^{*}$).
  \item \emph{Proposition~\ref{prop:bayes_vs_freq}(b)}: \texttt{prop\_capped\_etc\_local\_bound}
    (the $O_{\Lambda,\kappa}(1)$ additive cap term in the local-frequentist capped ETC bound).
  \item \emph{Theorem~\ref{thm:overstate}(b) boundary and Equation~\eqref{eq:alignment}}:
    \texttt{thm\_overstate\_boundary\_zero} ($\rho_{T} \in [0, 1]$ and smooth-balance identity on
    $Kc(T - 1) \le AI_{0}^{2} \le KcT$) and \texttt{alignment\_factor\_bracket} ($1 \le 1 +
    (k - 1)(q/d) \le k$ for $0 \le q \le d$, with equality at~$1$ iff $q = 0$; the bound
    $q \le d$ itself is proved in the text, not in Rocq).
\end{itemize}

\section{Pre-registered heat-pump emulator test: protocol and diagnostics}\label{app:boptest}

\renewcommand{\thetable}{C.\arabic{table}}
\renewcommand{\theHtable}{C.\arabic{table}}
\setcounter{table}{0}
\renewcommand{\thefigure}{C.\arabic{figure}}
\renewcommand{\theHfigure}{C.\arabic{figure}}
\setcounter{figure}{0}

A physical heat pump has bounded modulation $u \in [0, 1]$, imposing a real actuator cap on a
nonlinear dynamical plant that our model did not generate. We therefore ran one pre-registered test
comparing front-loaded (block) and tapered probing on the live BOPTEST building emulator
\citep{blum2021}, committing the protocol, primary metric, sample size, and decision rule in an
SSH-signed repository commit (\texttt{causaldyn-bench} commit \texttt{15d1d59}, in the docstring
of \texttt{src/causaldyn\_bench/boptest\_capped.py}; no external third-party registry was used)
before any scored episode ran (scored results committed in \texttt{ac2705d}, post-hoc diagnostics
in \texttt{86b0a6e}; all computations in double precision).
\emph{The primary test was inconclusive}: the $95\%$ confidence interval for the mean paired regret
difference $D = R_{\mathrm{taper}} - R_{\mathrm{block}}$ spanned both zero and the model's
prediction ($D = -0.3084\ \mathrm{K}^{2}$, $95\%$ CI $[-1.4956, 0.8974]\ \mathrm{K}^{2}$). Validity
check V1 passed: never probing, which acts throughout on the initial estimate, cost more than the
upper $95\%$ bound of the block's mean regret. Post-hoc diagnostics revealed
concrete departures of the coupled controller--emulator system from Theorem~\ref{thm:greedy}'s
static assumptions.

\paragraph{Emulator, controller, and cap.} We test on the BOPTEST hydronic heat-pump emulator
(\texttt{bestest\_hydronic\_heat\_pump}). Every two hours, a certainty-equivalent controller chooses
heat-pump modulation $u \in [0, 1]$ to track a $21.5\,^{\circ}\mathrm{C}$ setpoint and incurs loss
$(\zeta_{\mathrm{next}} - 21.5)^{2}$ [$\mathrm{K}^{2}$], where $\zeta$ is the zone temperature. Its
working model is $(\zeta_{\mathrm{next}} - \zeta)/dt = \mathrm{drift}(\zeta, \mathrm{weather}) +
\theta u + \mathrm{noise}$, with drift fitted once on a randomised calibration log. The heating rate
$\theta$ [K/h] is learned online solely from the injected probe $e_{t}$ regressed against
$\mathrm{obs}_{t} - \hat{\theta}_{t-1}u_{0,t}$, with the acting estimate floored at $\theta_{0}/4$.
For a \emph{symmetric} fair-sign probe $\pm\sqrt{v_{t}}$ around the planned action $u_{0,t}$ to stay
inside $[0, 1]$, its variance must satisfy $v_{t} \le \min(u_{0,t}, 1 - u_{0,t})^{2}$. (An
asymmetric distribution supported on $\{0, 1\}$ with mean $u_{0,t}$ could reach variance
$u_{0,t}(1 - u_{0,t})$, but the symmetric-probe cap matches our $\pm\sqrt{v_{t}}$ design.) Because
$u_{0,t}$ depends on both weather and the current estimate $\hat{\theta}_{t-1}$, the cap moves with
both the state (\S\ref{sec:varying}) and the estimate itself; the latter dependence lies outside
Theorem~\ref{thm:greedy}.

\paragraph{Pre-registered protocol.} A $900$-round reference run probing at the cap identified
$\theta_{\mathrm{ref}} = 0.6387\ \mathrm{K/h}$ with residual standard deviation $s = 0.1723$
(first/second halves $0.6434$ and $0.6327$; one-step lag response $0.0198$, confirming near-static
two-hour dynamics). Combined with one oracle episode per window (the same controller given
$\theta_{\mathrm{ref}}$ with no probing), the capped-exploration policy fixed the planned budget
$M^{*} = 1.3613$ before any scored episode, yielding predicted regrets $5.1715\ \mathrm{K}^{2}$ (block)
and $5.7395\ \mathrm{K}^{2}$ (taper), a predicted gap of $+0.5680\ \mathrm{K}^{2}$. The test spans
seven fixed $24$-day heating-season weather windows ($288$ two-hour rounds each, shifted by $8$ days so adjacent windows overlap
by $16$ days) and $24$ seeds per window ($168$ pairs total). Each seed starts one prior standard
deviation off, $\theta_{0} = \theta_{\mathrm{ref}}(1 \pm 0.5)$ (balanced $12$ high / $12$ low per
window), and shares one sign sequence across both controllers. To compare schedules at equal total
energy as in Theorem~\ref{thm:greedy}, the taper $v_{t} = \min(\alpha_{\mathrm{taper}}/\sqrt{t},
\mathrm{cap}_{t})$ runs first (until $M^{*}$ is spent or the episode ends), and the block $v_{t} =
\mathrm{cap}_{t}$ then runs with the taper's realised spend as its budget. (Thus the paired block
uses the taper's total spend for equal-energy comparison rather than acting as a standalone online
stopping rule.) The prespecified decision rule evaluates $D = R_{\mathrm{taper}} - R_{\mathrm{block}}$
via a window-stratified percentile bootstrap ($20\,000$ resamples, holding the seven weather windows
and $\theta_{\mathrm{ref}}$ fixed): confirmed if the $95\%$ CI lies strictly above $0$, refuted if
strictly below $0$, inconclusive otherwise, and valid only if never probing exceeds the block's
upper $95\%$ CI bound (check V1) and the block matches the taper's budget within tolerance (check V2).
Two design choices (controlling zone temperature rather than the nearly static heat-pump loop, and
choosing two-hour steps to avoid half-hour lag peaks) were set on an unscored pilot and documented
in the pre-registration.

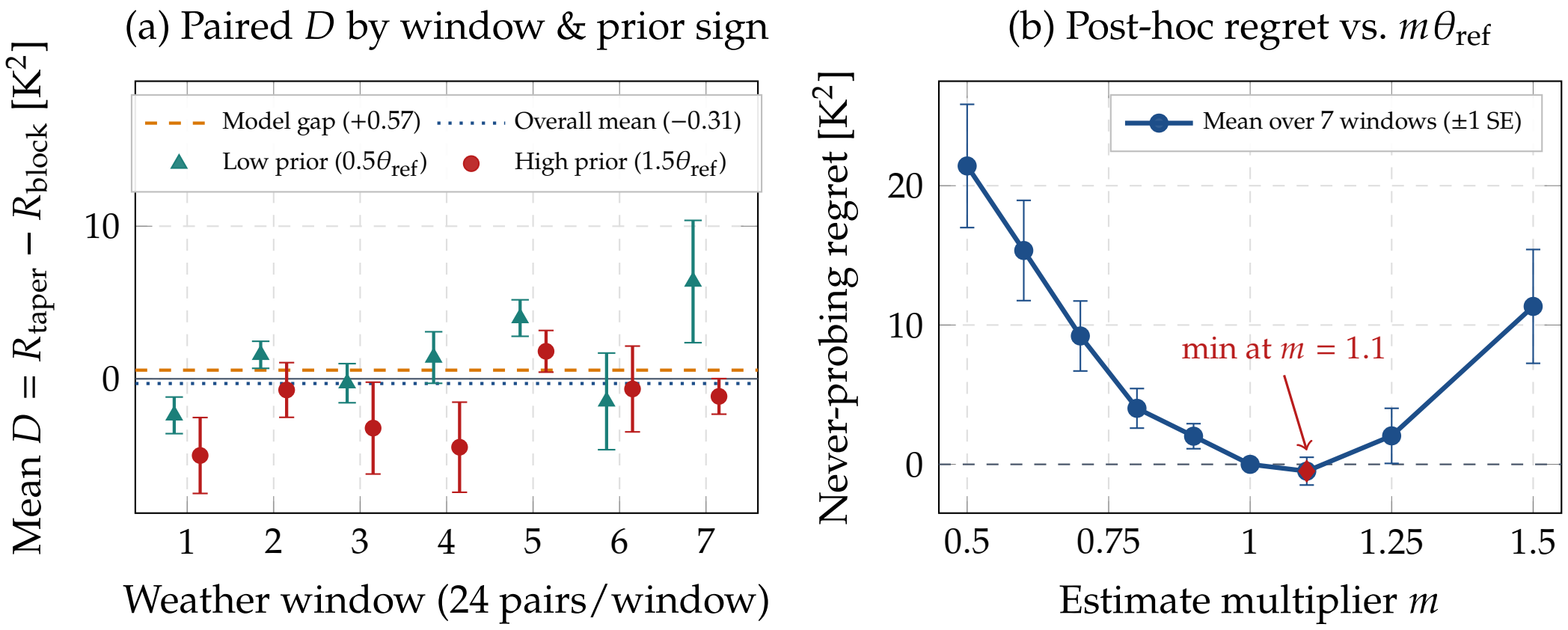
\begin{figure}[H]
  \centering
  \begin{tikzpicture}
    \begin{axis}[
      name=ax6,
      width=0.45\textwidth,
      height=5.4cm,
      xlabel={Weather window ($24$ pairs/window)},
      ylabel={Mean $D = R_{\mathrm{taper}} - R_{\mathrm{block}}$ [$\mathrm{K}^{2}$]},
      xmin=0.4, xmax=7.6,
      ymin=-8.8, ymax=19.5,
      xtick={1,2,3,4,5,6,7},
      grid=major,
      grid style={dashed, gray!25},
      tick label style={font=\footnotesize},
      label style={font=\small},
      title={\small (a) Paired $D$ by window \& prior sign},
      title style={font=\small, yshift=-2pt},
      legend style={font=\tiny, legend columns=2, at={(0.5,0.97)}, anchor=north, fill=white, fill opacity=0.92, text opacity=1, draw=gray!50, cells={anchor=west}},
    ]
      \addplot[plotslate, solid, domain=0.4:7.6, forget plot] {0};
      \addplot[plotamber, dashed, thick, domain=0.4:7.6] {0.5680};
      \addlegendentry{Model gap ($+0.57$)}
      \addplot[plotnavy, dotted, thick, domain=0.4:7.6] {-0.3084};
      \addlegendentry{Overall mean ($-0.31$)}
      \addplot[plotteal, only marks, mark=triangle*, mark size=2.2pt,
        error bars/.cd, y dir=both, y explicit, error bar style={thick}] coordinates {
        (0.85,-2.393) +- (0,1.199)
        (1.85,1.573)  +- (0,0.886)
        (2.85,-0.287) +- (0,1.282)
        (3.85,1.394)  +- (0,1.688)
        (4.85,3.981)  +- (0,1.196)
        (5.85,-1.478) +- (0,3.166)
        (6.85,6.374)  +- (0,4.006)
      };
      \addlegendentry{Low prior ($0.5\theta_{\mathrm{ref}}$)}
      \addplot[plotcrimson, only marks, mark=*, mark size=1.9pt,
        error bars/.cd, y dir=both, y explicit, error bar style={thick}] coordinates {
        (1.15,-5.024) +- (0,2.487)
        (2.15,-0.731) +- (0,1.792)
        (3.15,-3.230) +- (0,3.009)
        (4.15,-4.482) +- (0,2.952)
        (5.15,1.802)  +- (0,1.365)
        (6.15,-0.666) +- (0,2.811)
        (7.15,-1.151) +- (0,1.166)
      };
      \addlegendentry{High prior ($1.5\theta_{\mathrm{ref}}$)}
    \end{axis}

    \begin{axis}[
      at={(ax6.south east)},
      xshift=1.60cm,
      width=0.45\textwidth,
      height=5.4cm,
      xlabel={Estimate multiplier $m$},
      ylabel={Never-probing regret [$\mathrm{K}^{2}$]},
      xmin=0.45, xmax=1.55,
      ymin=-3.5, ymax=27.5,
      xtick={0.5,0.75,1.0,1.25,1.5},
      grid=major,
      grid style={dashed, gray!25},
      tick label style={font=\footnotesize},
      label style={font=\small},
      title={\small (b) Post-hoc regret vs.\ $m\theta_{\mathrm{ref}}$},
      title style={font=\small, yshift=-2pt},
      legend style={font=\tiny, at={(0.97,0.97)}, anchor=north east, fill=white, fill opacity=0.92, text opacity=1, draw=gray!50, cells={anchor=west}},
    ]
      \addplot[plotslate, dashed, domain=0.45:1.55, forget plot] {0};
      \addplot[plotnavy, very thick, mark=*, mark size=1.8pt,
        error bars/.cd, y dir=both, y explicit] coordinates {
        (0.50,21.4155) +- (0,4.423)
        (0.60,15.3491) +- (0,3.597)
        (0.70,9.2132)  +- (0,2.512)
        (0.80,4.0209)  +- (0,1.421)
        (0.90,2.0209)  +- (0,0.899)
        (1.00,0.0000)  +- (0,0.000)
        (1.10,-0.4880) +- (0,0.996)
        (1.25,2.0452)  +- (0,1.978)
        (1.50,11.3358) +- (0,4.085)
      };
      \addlegendentry{Mean over $7$ windows ($\pm 1$ SE)}
      \addplot[only marks, mark=diamond*, mark size=2.6pt, plotcrimson, forget plot] coordinates {(1.10,-0.4880)};
      \draw[->, plotcrimson, semithick] (axis cs:1.06,6.4) -- (axis cs:1.10,1.0);
      \node[font=\scriptsize, anchor=south, plotcrimson] at (axis cs:1.06,6.5) {min at $m=1.1$};
    \end{axis}
  \end{tikzpicture}
  \caption{Live BOPTEST heat-pump diagnostics ($168$ paired episodes, Table~\ref{tab:real}):
    (a) window-by-window mean paired differences $D = R_{\mathrm{taper}} - R_{\mathrm{block}}$
    split by initial prior side (error bars $\pm 1$ SE), showing the sign flip between high and low
    prior starts;
    (b) post-hoc mean never-probing regret on a nine-point multiplier grid $m\theta_{\mathrm{ref}}$,
    illustrating strong asymmetry and a minimum at $m = 1.1$ rather than $m = 1$.}
  \label{fig:fig6}
\end{figure}

\paragraph{Primary result (inconclusive) and power.} Both validity checks passed: never probing
incurred $16.3757\ \mathrm{K}^{2}$ against $12.0575\ \mathrm{K}^{2}$ (the upper $95\%$ CI bound of
the block's mean regret), and both arms spent an average energy of $1.3413$ (mean shortfall
$0.0000$). The primary contrast was $D = -0.3084\ \mathrm{K}^{2}$ with $95\%$ bootstrap CI
$[-1.4956, 0.8974]\ \mathrm{K}^{2}$ (the taper cost less in $86/168$ pairs; Figure~\ref{fig:fig6}(a)).
The interval contains zero and also contains the model's $+0.5680\ \mathrm{K}^{2}$ prediction. This
lack of separation was anticipated by the pre-registered surrogate power routine, run before any
scored pair: a $280$-pair
surrogate simulation around constant $\theta_{\mathrm{ref}}$ gave mean gap $1.1617\ \mathrm{K}^{2}$
with pair SD $20.4544\ \mathrm{K}^{2}$. The pre-registered routine gives normal-approximation
power $\Phi(\sqrt{168}\cdot 1.1617/20.4544 - 1.96) = 0.111$ for a two-sided $5\%$ test, counting
rejection in the predicted direction only ($0.114$ with both tails), and
$n_{80} = (2.8 \cdot 20.4544/1.1617)^{2} \approx 2\,431$ pairs for $80\%$ power ($2\,433$ with exact
normal quantiles), nearly $15\times$ what one single-worker emulator run affords.

\begin{table}[H]
  \centering
  \small
  \caption{Live BOPTEST heat-pump test ($168$ paired episodes across $7$ fixed weather windows, plus $14$
    never-probing episodes). ``Half'' and ``last'' are medians of the rounds reaching $50\%$ and
    $100\%$ of probe spend (exact median $21.5$ for block's last round). Final-estimate RMS error,
    nominal $95\%$ coverage, and population variance $\mathrm{var}\,z$ (\texttt{ddof=0}) are measured
    against the estimated calibration reference $\theta_{\mathrm{ref}} = 0.6387\ \mathrm{K/h}$.
    Discomfort [K\,h] and energy [kWh/m$^{2}$] are BOPTEST's native KPIs.}
  \label{tab:real}
  \setlength{\tabcolsep}{4pt}
  \begin{tabular}{lccccccccc}
    \toprule
    & \multicolumn{2}{c}{regret [$\mathrm{K}^{2}$]} & \multicolumn{2}{c}{probe round}
      & \multicolumn{3}{c}{final estimate} & \multicolumn{2}{c}{BOPTEST KPIs} \\
    \cmidrule(lr){2-3}\cmidrule(lr){4-5}\cmidrule(lr){6-8}\cmidrule(lr){9-10}
    controller & realised & predicted & half & last & RMS error & coverage & var $z$ & discomfort
      & energy \\
    \midrule
    block        &  9.7191 & 5.1715 & 10 & 21.5 & 0.1824 & 0.893 & 1.683 & 3.457 & 5.758 \\
    taper        &  9.4107 & 5.7395 & 58 & 185  & 0.1390 & 0.958 & 0.939 & 2.351 & 5.719 \\
    never probes & 16.3757 & ---    & --- & --- & ---    & ---   & ---   & 5.300 & 5.773 \\
    \bottomrule
  \end{tabular}
\end{table}

\paragraph{Equal energy, unequal estimates, and post-hoc diagnostics.} Table~\ref{tab:real} shows a
striking diagnostic even before post-hoc reruns: at equal total energy ($1.3413$) and identical sign
sequences, the taper's final estimate matches its nominal precision ($\mathrm{var}\,z = 0.939$,
RMS error $0.1390\ \mathrm{K/h}$), whereas the block's is substantially noisier ($\mathrm{var}\,z =
1.683$, RMS error $0.1824\ \mathrm{K/h}$), and both arms incur well above the predicted regret
($1.9\times$ for the block, $1.6\times$ for the taper).
One contributing mechanism is algebraic: regressing $\mathrm{obs} - \hat{\theta}_{t-1}u_{0,t}$ on
$e_{t}$ injects extra estimation noise $(\theta - \hat{\theta}_{t-1})^{2}u_{0,t}^{2}v_{t}$ that the
nominal variance formula ignores, and that error is largest in the early rounds where the block
concentrates its probes. Three post-hoc checks (selected after inspecting interim pairs, anchored
deterministically to the scored oracle/never-probing episodes) examine the coupled system further:
\begin{itemize}
  \item \emph{Final estimates differ in mean as well as spread.} At equal energy and signs, the mean
    difference in final estimate (taper minus block) is $-0.0266\ \mathrm{K/h}$ ($95\%$ CI
    $[-0.0433, -0.0099]$; taper lower in $92/168$ pairs).
  \item \emph{Regret is not minimised at $\theta_{\mathrm{ref}}$ (Figure~\ref{fig:fig6}(b)).}
    Evaluating the never-probing controller on a nine-point grid $m\,\theta_{\mathrm{ref}}$ shows
    mean regret minimised at $m = 1.1$ ($-0.488\ \mathrm{K}^{2}$ below $m = 1$), with the window-wise
    minimiser drifting from $m = 0.8$ in window $1$ to $m = 1.25$ in window $7$, and strong asymmetry
    ($21.42\ \mathrm{K}^{2}$ at $m = 0.5$ versus $11.34\ \mathrm{K}^{2}$ at $m = 1.5$). Because
    $\theta_{\mathrm{ref}}$ is not the regret-minimising parameter for this certainty-equivalent
    controller, learning $\theta_{\mathrm{ref}}$ more accurately need not decrease regret
    monotonically.
  \item \emph{Probe cost depends on the estimate.} With learning frozen at $m\,\theta_{\mathrm{ref}}$,
    mean realised probe cost per unit energy was $1.950$ (block) and $2.575$ (taper) at $m = 1$,
    rising to $3.246$--$3.509$ at $m \in \{0.5, 1.5\}$, all above the working model's constant
    $A = 1.632$ (with no consistent ordering between shapes: block dearer in $8$, $7$, and $8$ of
    $14$ episodes).
\end{itemize}
Most visibly, the observed ordering flips with the sign of the initial prior error
(Figure~\ref{fig:fig6}(a)): when $\theta_{0} = 1.5\theta_{\mathrm{ref}}$, taper beats block in
$53/84$ pairs ($D = -1.9258$, post-hoc window-stratified $95\%$ bootstrap CI $[-3.6290, -0.3322]$,
seed \texttt{20261121}); when $\theta_{0} = 0.5\theta_{\mathrm{ref}}$, block leads in $51/84$ pairs
($D = +1.3091$, CI $[-0.1348, 2.9903]$, same procedure). These two intervals are not produced by
the benchmark's post-hoc routine; with the registered seed \texttt{20260927} they are
$[-3.6341, -0.3292]$ and $[-0.1450, 2.9469]$. The aggregate $D = -0.3084$ averages two opposing regimes whose causal origin
this single-season test was not designed to isolate.

\paragraph{Experimental design limitations.} Beyond low statistical power ($0.111$ at $168$ pairs),
four structural aspects of this test limit how strongly it speaks to Theorem~\ref{thm:greedy}:
(i)~\emph{overlapping weather windows} (adjacent $24$-day windows overlap by $16$ days, so the
bootstrap conditions on the seven fixed windows rather than independent weather seasons);
(ii)~\emph{estimate-dependent caps} (the symmetric margin $\min(u_{0,t}, 1 - u_{0,t})^{2}$ moves
with $\hat{\theta}_{t-1}$ through $u_{0,t}$, departing from exogenous $\kappa_{t}$);
(iii)~\emph{an estimated reference rather than a known true optimum} (regret is evaluated against
$\theta_{\mathrm{ref}}$, which the post-hoc grid shows is not the regret minimiser); and
(iv)~\emph{an equal-energy paired protocol rather than two standalone online policies} (the block
matches the taper's realised spend so that schedules are compared at identical total energy).
Simply enlarging the sample size without first closing these model--emulator gaps (in particular,
accounting for the extra early-round regression noise and state-dependent cost curvature) would not
provide a cleaner test of the static theory.

\end{document}